\documentclass[journal]{IEEEtran}

\usepackage[utf8]{inputenc}
\usepackage[T1]{fontenc}
\usepackage{csquotes}
\usepackage{balance}

\usepackage{mathtools} 
\usepackage{amssymb}   
\usepackage{amsthm}    

\newtheorem{theorem}{Theorem}
\newtheorem{lemma}{Lemma}
\newtheorem{proposition}{Proposition}
\newtheorem{remark}{Remark}

\usepackage{graphicx}
\graphicspath{{FigureRoot/}}
\usepackage{subcaption}
\usepackage{tikz}
\usetikzlibrary{positioning, fit, backgrounds, shapes.geometric}

\usepackage{booktabs}
\usepackage{tabularx}

\usepackage{algorithm}
\usepackage{algpseudocode} 

\usepackage{cite}
\usepackage[hidelinks]{hyperref}

\IEEEaftertitletext{\vspace{-2\baselineskip}}
\begin{document}
\title{3D Beamforming in Space: Stacked Flexible Intelligent Metasurface for Satellite Communications}
\author{
  Hosein Zarini and Seyed Mohsen Kazemi
  \thanks{
  H. Zarini and S. M. Kazemi are with the Department of Computer Engineering, Sharif University of Technology, Tehran, Iran (e-mail: hosein.zarini68@sharif.edu; smohsen.kazemi84@sharif.edu).}
}
\maketitle

\begin{abstract}
Multi-antenna payloads expand the throughput and coverage of low Earth orbit (LEO) satellite networks, but conventional fully-digital arrays require a dedicated radio-frequency chain per element, imposing heavy power, mass, and thermal loads. Stacked flexible intelligent metasurfaces (SFIMs) offer a low-power alternative by combining multi-layer wave-domain processing with mechanical surface morphing, eliminating bulky digital precoders while shaping the aperture in three dimensions. We study a downlink multi-user Ka-band LEO satellite equipped with an SFIM under directional beam roll-off, Shadowed-Rician fading, joint channel estimation errors and Doppler-induced channel aging, user mobility, and hardware impairments. To balance user fairness against strict onboard power limits, we maximize the minimum per-user energy efficiency (MM-EE) by jointly optimizing downlink transmit power, multi-layer SFIM phase shifts, and terminal-layer morphing. To solve this non-convex fractional problem, we develop a hybrid offline--online framework. Offline, a two-tier generalized Dinkelbach and block coordinate descent solver computes provably convergent solutions at ground gateways to build an expert dataset. Online, this dataset trains an off-policy meta-softmax deep double deterministic policy gradients agent that adapts rapidly to unseen orbital passes for real-time onboard control. Simulations under imperfect and aged channels, high-speed mobility, and hardware impairments show that our method closely tracks the offline solver with sub-millisecond inference latency, outperforms model-free reinforcement learning baselines, and achieves higher MM-EE and lower communication power than rigid stacked metasurface, single-layer flexible metasurface, and beamspace designs.
\end{abstract}

\IEEEpeerreviewmaketitle

\section{Introduction}
\subsection{Background and Motivation}
Low Earth orbit (LEO) satellite constellations have become an important part of global wireless connectivity, providing low-latency broadband service to remote, maritime, and underserved areas. Deploying large multi-antenna arrays on LEO satellites improves link budgets, spatial multiplexing, and coverage~\cite{leo_cov,leo_cap}. However, conventional fully-digital multi-beam payloads~\cite{leo_fd1,leo_fd2,leo_fd3} require a separate radio-frequency (RF) front-end and high-speed digital-to-analog converter (DAC) for each radiating element, which leads to high power consumption, mass, and heat dissipation on power-limited satellites. To reduce this hardware load, researchers have studied hybrid analog-digital precoding~\cite{leo_hybrid} and lens-based beamspace arrays~\cite{leo_beamspace}. Although these designs use fewer RF chains, they still rely on lossy RF switching networks, power-hungry active phase shifters, and baseband circuits whose overhead grows with array size. Building compact, low-power beamforming payloads therefore remains a central challenge for LEO satellite communications.

\subsection{Prior Art and Research Gap}
Recent progress in reconfigurable metamaterials~\cite{metasurface1,metasurface2} has led to two hardware-efficient wave-domain beamforming architectures: flexible intelligent metasurfaces (FIMs) and stacked intelligent metasurfaces (SIMs). An FIM adjusts its physical surface profile along the propagation axis~\cite{miani,miani2}, forming an adaptable three-dimensional (3D) radiating aperture that improves signal alignment with low circuit overhead. Recent work in~\cite{multireceiver2} shows that FIM-assisted multi-user transmitters reduce transmit power noticeably compared to rigid planar arrays. In parallel, SIMs stack multiple transmissive metasurface layers to perform multi-user precoding directly in the electromagnetic wave domain, removing digital baseband precoding chains~\cite{multireceiver1}.

Combining these two ideas, stacked flexible intelligent metasurfaces (SFIMs) merge multi-layer wave-domain processing with mechanical surface morphing~\cite{magbool2025stacked,FILM}. By pairing fast multi-layer phase control with 3D geometric reconfigurability, SFIMs achieve strong interference suppression and power savings while scaling RF chains only with the number of user streams. These properties fit energy-constrained LEO satellites well, since wide footprints and steep beam-edge roll-off call for flexible 3D wavefront control. Nevertheless, \textit{to the best of our knowledge, SFIM architectures have not yet been studied for downlink LEO satellite communications, especially under realistic orbital channel aging, estimation errors, terminal mobility, and hardware impairments.}

\subsection{Research Challenges and Novelties}
To fill this gap, we study an SFIM-enabled LEO satellite serving multiple ground users in the downlink under joint channel estimation errors, Doppler-induced channel aging, user mobility, and transceiver impairments. Operating this payload efficiently requires joint control of downlink transmit power, multi-layer SFIM phase shifts, and terminal-layer mechanical displacements. Because beam-edge users face stronger antenna roll-off, higher path loss, and uneven channel aging compared to beam-center users, simply maximizing sum performance leaves edge users with poor service. At the same time, transmitting at full power under imperfect and aged channel state information (CSI) pushes the link into an interference-limited region and wastes onboard energy. Delivering fair and energy-efficient service over a dynamic satellite pass thus calls for a resource allocation policy that is both accurate and fast enough for real-time onboard execution.

\par Conventional model-based methods, such as iterative fractional and convex optimization solvers, offer solid convergence guarantees and accurate solutions, but their nested conic solves are too slow for millisecond-scale LEO coherence intervals and limited onboard processors. Model-free deep reinforcement learning (DRL) enables fast inference through lightweight neural forward passes, yet learning purely by trial and error in high-dimensional, constrained SFIM action spaces, such as with standard deep deterministic policy gradient (DDPG)~\cite{DDPG}, often leads to value estimation bias, slow convergence, constraint violations, and poor generalization when orbital geometry, user speeds, rain fades, or payload impairments change.

\par To address both limitations, we develop a two-stage offline--online framework that pairs model-based accuracy with fast online adaptation. In the offline stage, a structured convex-approximation solver runs at ground gateways to generate near-optimal resource allocations across varied orbital, fading, and aging scenarios, forming an expert dataset. In the online stage, this dataset guides an off-policy meta-DRL agent built on softmax deep double deterministic policy gradients (SD3)~\cite{SD3}, denoted Meta-SD3, which combines twin actor--critic networks, a Boltzmann softmax Bellman operator, and behavioral cloning to reduce value bias, speed up training, and adapt quickly to unseen passes. Once deployed onboard, the adapted policy makes control decisions in under a millisecond while closely tracking the offline solver even under high user mobility and hardware degradations.

\par The main contributions of this paper are summarized as follows:
\begin{itemize}
\item \textit{Realistic SFIM-LEO Modeling and Fair Energy-Efficient Formulation:} To the best of our knowledge, this is the first study to place an SFIM on a downlink multi-user LEO satellite for energy-efficient wave-domain beamforming. Moving beyond ideal channel assumptions, we jointly capture Ka-band Shadowed-Rician fading, directional beam roll-off, atmospheric attenuation, minimum mean-square error (MMSE) channel estimation errors, and Gauss--Markov Doppler-induced channel aging, along with exact satellite power conservation across streams. We formulate a max-min energy efficiency (MM-EE) problem that protects beam-edge and heavily aged users while avoiding interference-limited power waste.
\item \textit{Provably Convergent, Low-Complexity Offline GD--BCD Solver:} We design a two-tier generalized Dinkelbach--block coordinate descent (GD--BCD) solver with provable monotonic convergence. Specifically, we derive an exact M-matrix (Perron--Frobenius) feasibility condition and an explicit aging-induced signal-to-interference-plus-noise ratio (SINR) ceiling, optimize transmit power via difference-of-concave (D.C.) successive convex approximation (SCA), update multi-layer phases via layer-wise quadratic transform and majorization--minimization (QT--MM) using a closed-form phase-space curvature majorizer and a single-cone reformulation (avoiding $\mathcal{O}(M^{4.5})$ matrix-lifted semidefinite relaxation (SDR) and rank-one randomization loss), and optimize terminal-layer morphing via adaptive-curvature proximal SCA with exact Rayleigh--Sommerfeld gradients.
\item \textit{Impairment-Resilient Online Meta-SD3 Control and Benchmarking:} For real-time onboard control across orbital passes, we cast sequential resource allocation as a Markov decision process (MDP) with structural hardware-bound satisfaction and build an expert-guided Meta-SD3 agent that combines phase-wrapped behavioral cloning with bi-level meta-learning. Numerical results show that Meta-SD3 reduces execution time by orders of magnitude to sub-millisecond inference while closely matching the offline GD--BCD solver and maintaining strong performance under high-speed Gauss--Markov mobility, severe channel aging, and lumped hardware/pointing impairments (outperforming model-free DRL baselines~\cite{DDPG,TD3}). Furthermore, the SFIM payload delivers higher MM-EE and lower communication power than rigid SIM~\cite{multireceiver1}, single-layer FIM~\cite{multireceiver2}, and beamspace~\cite{leo_beamspace} benchmarks.
\end{itemize}

\par The rest of this paper is organized as follows. Section~\ref{sec:system_model} presents the orbital geometry, SFIM architecture, imperfect LEO channel model, problem formulation, and convexity analysis. Section~\ref{sec:proposed_solution} develops the offline GD--BCD solver along with its convergence and complexity analyses. Section~\ref{sec:DRL} introduces the online Meta-SD3 DRL stage. Section~\ref{sec:Validation} reports numerical results and comparisons, and Section~\ref{sec:Conclusion} concludes the paper.

\section{System Setup}
\label{sec:system_model}

\subsection{Network Architecture and Orbital Geometry}
\label{subsec:network_arch}
We consider a downlink multi-user LEO satellite system serving $K$ single-antenna ground users, indexed by $\mathcal{K} \triangleq \{1, 2, \dots, K\}$. Conventional fully-digital multi-beam payloads need one RF chain and one high-speed DAC per radiating element, resulting in high power draw and hardware complexity under tight spacecraft mass, thermal, and battery limits. To avoid this bottleneck, the satellite places an SFIM directly in front of $K$ feed antennas. Each feed antenna radiates one user's modulated data stream onto the SFIM input layer, moving spatial multiplexing and 3D beamforming from the digital baseband into the electromagnetic wave domain.

The satellite moves along a circular orbit at altitude $H^{\textrm{SAT}}$ with Keplerian angular velocity
\begin{equation}\label{eq:angular_vel}
    \omega^{\textrm{SAT}} = \sqrt{\frac{G^{\textrm{grav}} M^{\textrm{Earth}}}{\left(R^{\textrm{Earth}} + H^{\textrm{SAT}}\right)^3}},
\end{equation}
where $G^{\textrm{grav}}$, $M^{\textrm{Earth}}$, and $R^{\textrm{Earth}}$ are the universal gravitational constant, Earth mass, and mean Earth radius, giving a linear orbital speed of $v^{\textrm{SAT}} = \omega^{\textrm{SAT}} (R^{\textrm{Earth}} + H^{\textrm{SAT}})$. We study short-term resource allocation over one quasi-static downlink coherence block within the visibility window. Because of the high orbital speed $v^{\textrm{SAT}}$ and large slant range $d_k^{\textrm{SAT}}$ to each user $k \in \mathcal{K}$, the downlink suffers noticeable propagation delay and Doppler shift, which are modeled in Section~\ref{subsec:imperfect_csi}.


\subsection{Onboard SFIM Architecture and Wave-Domain Beamforming}
\label{subsec:sfim_arch}
We define a local 3D Cartesian coordinate frame $(x, y, z)$ centered on the satellite, where the $x\text{--}y$ plane lies parallel to the radiating aperture and the $+z$-axis points along the nadir boresight toward Earth. The SFIM consists of $L$ parallel transmissive metasurface layers, indexed by $\mathcal{L} \triangleq \{1, 2, \dots, L\}$, stacked along the $+z$-axis. Each layer $l \in \mathcal{L}$ is an identical uniform planar array (UPA) of $M \triangleq M_x^{\textrm{SFIM}} M_y^{\textrm{SFIM}}$ programmable meta-atoms ($K \le M$), indexed by $\mathcal{M} \triangleq \{1, 2, \dots, M\}$, with $M_x^{\textrm{SFIM}}$ and $M_y^{\textrm{SFIM}}$ elements along the $x$- and $y$-axes.

Taking the first meta-atom on each layer as the planar origin, the fixed $(x,y)$ coordinates of meta-atom $m$ on layer $l \in \mathcal{L}$ are
\begin{align}\label{eq:planar_coords}
    x_m^l &= \hat{d}_x^{\textrm{SFIM}} \cdot \operatorname{mod}\!\left(m - 1, M_x^{\textrm{SFIM}}\right), \quad \forall m \in \mathcal{M}, \\
    y_m^l &= \hat{d}_y^{\textrm{SFIM}} \cdot \left\lfloor \frac{m - 1}{M_x^{\textrm{SFIM}}} \right\rfloor, \quad \forall m \in \mathcal{M},
\end{align}
where $\hat{d}_x^{\textrm{SFIM}}$ and $\hat{d}_y^{\textrm{SFIM}}$ are the inter-element spacings along the $x$- and $y$-axes, and $\operatorname{mod}(\cdot,\cdot)$ and $\lfloor \cdot \rfloor$ denote the modulo and floor operators. Unlike a rigid SIM, the SFIM adds mechanical surface-morphing capability by shifting meta-atoms along the $z$-axis with low-power, space-qualified piezoelectric or micro-electromechanical actuators. Because final wavefront shaping, sidelobe control, and far-field beam alignment depend mainly on the outer radiating aperture (layer $L$), we keep the internal layers $l \in \{1, \dots, L-1\}$ fixed at nominal planes $z_{\textrm{nom}}^1 < z_{\textrm{nom}}^2 < \dots < z_{\textrm{nom}}^{L-1}$ and let only layer $L$ morph along the $z$-axis within reversible elastic substrate limits:
\begin{equation}\label{eq:morph_bound}
    z_{\textrm{nom}}^L - z^{\max} \le z_m^L \le z_{\textrm{nom}}^L + z^{\max}, \quad \forall m \in \mathcal{M},
\end{equation}
where $z_{\textrm{nom}}^L > z_{\textrm{nom}}^{L-1}$ is the nominal position of layer $L$ and $0 < z^{\max} < z_{\textrm{nom}}^L - z_{\textrm{nom}}^{L-1}$ sets the maximum displacement amplitude so that layer $L$ never contacts layer $L-1$. Let $\mathbf{z}^L \triangleq [z_1^L, z_2^L, \dots, z_M^L]^{\mathsf{T}} \in \mathbb{R}^{M \times 1}$ hold the layer-$L$ longitudinal coordinates. Meta-atom $m$ on layer $l \in \mathcal{L}$ is located at $\mathbf{r}_m^l = [x_m^l, y_m^l, z_m^l]^{\mathsf{T}} \in \mathbb{R}^{3 \times 1}$ (with $z_m^l = z_{\textrm{nom}}^l$ for $l < L$), while feed antenna $\tilde{m} \in \mathcal{K}$ on the feed plane $l = 0$ sits at $\mathbf{r}_{\tilde{m}}^0 = [x_{\tilde{m}}^0, y_{\tilde{m}}^0, z_{\textrm{nom}}^0]^{\mathsf{T}}$ ($z_{\textrm{nom}}^0 < z_{\textrm{nom}}^1$).

Each meta-atom $(l, m)$ also applies a controllable phase shift $\theta_m^l \in [0, 2\pi)$, giving the unit-modulus transmission coefficient $\phi_m^l = e^{j\theta_m^l}$ ($j = \sqrt{-1}$). Defining $\boldsymbol{\phi}^l \triangleq [\phi_1^l, \dots, \phi_M^l]^{\mathsf{T}} \in \mathbb{C}^{M \times 1}$ and $\boldsymbol{\theta}^l \triangleq [\theta_1^l, \dots, \theta_M^l]^{\mathsf{T}}$, the diagonal transmission matrix of layer $l \in \mathcal{L}$ is
\begin{equation}\label{eq:phi_matrix}
    \boldsymbol{\Phi}^l = \mathrm{diag}\!\left(\boldsymbol{\phi}^l\right) = \mathrm{diag}\!\left(e^{j\theta_1^l}, e^{j\theta_2^l}, \dots, e^{j\theta_M^l}\right) \in \mathbb{C}^{M \times M},
\end{equation}
and we collect all layer phase vectors into $\boldsymbol{\Theta} \triangleq \{\boldsymbol{\theta}^1, \dots, \boldsymbol{\theta}^L\}$.

Wave propagation between adjacent SFIM layers follows Rayleigh--Sommerfeld diffraction theory. Let $\mathbf{W}^1 \in \mathbb{C}^{M \times K}$ be the diffraction matrix from the $K$ feed antennas ($l = 0$) to layer $1$, and let $\mathbf{W}^l \in \mathbb{C}^{M \times M}$ be the diffraction matrix from layer $l - 1$ to layer $l \in \{2, \dots, L\}$, whose $(m, \tilde{m})$-th entry is
\begin{equation}\label{eq:rs_diffraction}
    w_{m,\tilde{m}}^l = \frac{A^{\textrm{meta}} \cos\!\left(\psi_{m,\tilde{m}}^l\right)}{d_{m,\tilde{m}}^l} \left(\frac{1}{2\pi d_{m,\tilde{m}}^l} - j\frac{1}{\lambda^{\textrm{wl}}}\right) e^{j \frac{2\pi}{\lambda^{\textrm{wl}}} d_{m,\tilde{m}}^l},
\end{equation}
where $\lambda^{\textrm{wl}} = c^{\textrm{light}}/f^{\textrm{car}}$ is the carrier wavelength ($c^{\textrm{light}}$ is the speed of light and $f^{\textrm{car}}$ is the carrier frequency), $A^{\textrm{meta}}$ is the meta-atom area, and $d_{m,\tilde{m}}^l = \left\|\mathbf{r}_m^l - \mathbf{r}_{\tilde{m}}^{l-1}\right\|_2$ is the Euclidean distance between element $\tilde{m}$ on layer $l-1$ and meta-atom $m$ on layer $l$. In \eqref{eq:rs_diffraction}, the factor $\left(\frac{1}{2\pi d_{m,\tilde{m}}^l} - j\frac{1}{\lambda^{\textrm{wl}}}\right)$ accounts for both reactive near-field and radiative diffraction across closely spaced layers, while $\psi_{m,\tilde{m}}^l$ is the propagation angle relative to the $+z$ normal, giving the obliquity factor
\begin{equation}\label{eq:obliquity}
    \cos\!\left(\psi_{m,\tilde{m}}^l\right) = \frac{z_m^l - z_{\tilde{m}}^{l-1}}{d_{m,\tilde{m}}^l} > 0.
\end{equation}
Because the feed array and internal layers $1, \dots, L-1$ are rigid, $\mathbf{W}^1, \dots, \mathbf{W}^{L-1}$ are fixed constants. In contrast, morphing layer $L$ changes $d_{m,\tilde{m}}^L$ and $\cos(\psi_{m,\tilde{m}}^L)$, making $\mathbf{W}^L(\mathbf{z}^L)$ a nonlinear function of $\mathbf{z}^L$. Cascading all $L$ layers produces the end-to-end SFIM wave-domain beamforming matrix $\boldsymbol{\Omega}^{\textrm{SFIM}}(\boldsymbol{\Theta}, \mathbf{z}^L) \in \mathbb{C}^{M \times K}$:
\begin{equation}\label{eq:sfim_cascade}
    \boldsymbol{\Omega}^{\textrm{SFIM}}\!\left(\boldsymbol{\Theta}, \mathbf{z}^L\right) = \boldsymbol{\Phi}^L \mathbf{W}^L\!\left(\mathbf{z}^L\right) \boldsymbol{\Phi}^{L-1} \mathbf{W}^{L-1} \cdots \boldsymbol{\Phi}^2 \mathbf{W}^2 \boldsymbol{\Phi}^1 \mathbf{W}^1.
\end{equation}
Each column of $\boldsymbol{\Omega}^{\textrm{SFIM}}(\boldsymbol{\Theta}, \mathbf{z}^L)$ acts as an analog wave-domain beamformer for its corresponding feed antenna, shaped jointly by $\boldsymbol{\Theta}$ and $\mathbf{z}^L$.

\subsection{LEO Satellite-to-Ground Channel Model}
\label{subsec:channel_model}
Since the orbital slant range is far larger than the SFIM aperture ($d_k^{\textrm{SAT}} \gg \max\{M_x^{\textrm{SFIM}}\hat{d}_x^{\textrm{SFIM}}, M_y^{\textrm{SFIM}}\hat{d}_y^{\textrm{SFIM}}, z^{\max}\}$), downlink propagation from layer $L$ to every user $k \in \mathcal{K}$ operates in the far field. All $M$ output meta-atoms therefore share the same large-scale path loss, small-scale fading envelope, and angles of departure (AoDs) toward user $k$.

The large-scale channel power gain $\beta_k^{\textrm{LS}}$ combines free-space path loss, antenna gains, and atmospheric attenuation as
\begin{equation}\label{eq:large_scale}
    \beta_k^{\textrm{LS}} = G_k^{\textrm{tx}} G_k^{\textrm{rx}} \zeta_k^{\textrm{atm}} \left(\frac{\lambda^{\textrm{wl}}}{4\pi d_k^{\textrm{SAT}}}\right)^2, \quad \forall k \in \mathcal{K},
\end{equation}
where $G_k^{\textrm{rx}}$ is user $k$'s receive antenna gain, $\zeta_k^{\textrm{atm}} \in (0, 1]$ captures atmospheric and rain attenuation, and $G_k^{\textrm{tx}}$ models the satellite directional gain via the standard beam pattern:
\begin{equation}\label{eq:sat_tx_gain}
    G_k^{\textrm{tx}} = G^{\max} \left(\frac{J_1\!\left(\kappa_k^{\textrm{beam}}\right)}{2\kappa_k^{\textrm{beam}}} + 36 \frac{J_3\!\left(\kappa_k^{\textrm{beam}}\right)}{\left(\kappa_k^{\textrm{beam}}\right)^3}\right)^2, \quad \forall k \in \mathcal{K},
\end{equation}
with maximum boresight gain $G^{\max}$, first-kind Bessel functions $J_1(\cdot)$ and $J_3(\cdot)$ of orders $1$ and $3$, and $\kappa_k^{\textrm{beam}} = 2.07123 \sin(\theta_k^{\textrm{off}})/\sin(\theta^{\textrm{3dB}})$, where $\theta_k^{\textrm{off}}$ is user $k$'s off-boresight angle and $\theta^{\textrm{3dB}}$ is the one-sided $3\text{-dB}$ beamwidth.

To model dominant line-of-sight (LoS) links together with local ground scattering, small-scale fading for user $k$ follows a Shadowed-Rician coefficient $g_k^{\textrm{SR}} \in \mathbb{C}$ parameterized by $(b_k^{\textrm{SR}}, m_k^{\textrm{SR}}, \Omega_k^{\textrm{SR}})$, where $2b_k^{\textrm{SR}}$ is the average scattered non-line-of-sight power, $m_k^{\textrm{SR}} \ge 0$ is the Nakagami-$m$ LoS shadowing parameter, and $\Omega_k^{\textrm{SR}}$ is the average LoS power. Thus $\mathbb{E}\{|g_k^{\textrm{SR}}|^2\} = 2b_k^{\textrm{SR}} + \Omega_k^{\textrm{SR}}$, and the average per-element channel power is $\sigma_{k,\textrm{ch}}^2 \triangleq \beta_k^{\textrm{LS}}(2b_k^{\textrm{SR}} + \Omega_k^{\textrm{SR}})$.

Let $\vartheta_k^{\textrm{el}} \in [0, \pi/2)$ and $\varphi_k^{\textrm{az}} \in [0, 2\pi)$ denote the off-nadir (elevation) and azimuth AoDs toward user $k$. Including both the planar $x\text{--}y$ UPA layout and longitudinal morphing $\mathbf{z}^L$, the 3D array steering vector $\mathbf{a}^{\textrm{SFIM}}(\mathbf{z}^L, \vartheta_k^{\textrm{el}}, \varphi_k^{\textrm{az}}) \in \mathbb{C}^{M \times 1}$ of layer $L$ separates via Kronecker ($\otimes$) and Hadamard ($\odot$) products as
\begin{align}
    \mathbf{a}^{\textrm{SFIM}}(\mathbf{z}^L, \vartheta_k^{\textrm{el}}, \varphi_k^{\textrm{az}}) &= \underbrace{\big(\mathbf{a}_y^{\textrm{SFIM}}(\vartheta_k^{\textrm{el}}, \varphi_k^{\textrm{az}}) \otimes \mathbf{a}_x^{\textrm{SFIM}}(\vartheta_k^{\textrm{el}}, \varphi_k^{\textrm{az}})\big)}_{\triangleq\, \mathbf{a}_{xy}^{\textrm{SFIM}}(\vartheta_k^{\textrm{el}}, \varphi_k^{\textrm{az}})} \nonumber\\
    &\quad \odot\, \mathbf{a}_z^{\textrm{SFIM}}(\mathbf{z}^L, \vartheta_k^{\textrm{el}}), \label{eq:steering_vec}
\end{align}
where the planar response vectors $\mathbf{a}_x^{\textrm{SFIM}} \in \mathbb{C}^{M_x^{\textrm{SFIM}} \times 1}$, $\mathbf{a}_y^{\textrm{SFIM}} \in \mathbb{C}^{M_y^{\textrm{SFIM}} \times 1}$ and the morphing phase vector $\mathbf{a}_z^{\textrm{SFIM}}(\mathbf{z}^L, \vartheta_k^{\textrm{el}}) \in \mathbb{C}^{M \times 1}$ have entries
\begin{align}\label{eq:steering_entries}
    \left[\mathbf{a}_x^{\textrm{SFIM}}\!\left(\vartheta_k^{\textrm{el}}, \varphi_k^{\textrm{az}}\right)\right]_{m_x} &= e^{-j \frac{2\pi}{\lambda^{\textrm{wl}}} \hat{d}_x^{\textrm{SFIM}} (m_x - 1) \sin\vartheta_k^{\textrm{el}} \cos\varphi_k^{\textrm{az}}}, \nonumber\\
    \left[\mathbf{a}_y^{\textrm{SFIM}}\!\left(\vartheta_k^{\textrm{el}}, \varphi_k^{\textrm{az}}\right)\right]_{m_y} &= e^{-j \frac{2\pi}{\lambda^{\textrm{wl}}} \hat{d}_y^{\textrm{SFIM}} (m_y - 1) \sin\vartheta_k^{\textrm{el}} \sin\varphi_k^{\textrm{az}}}, \nonumber\\
    \left[\mathbf{a}_z^{\textrm{SFIM}}\!\left(\mathbf{z}^L, \vartheta_k^{\textrm{el}}\right)\right]_m &= e^{-j \frac{2\pi}{\lambda^{\textrm{wl}}} \left(z_m^L - z_{\textrm{nom}}^L\right) \cos\vartheta_k^{\textrm{el}}},
\end{align}
for $m_x \in \{1, \dots, M_x^{\textrm{SFIM}}\}$, $m_y \in \{1, \dots, M_y^{\textrm{SFIM}}\}$, and $m \in \mathcal{M}$. Referencing longitudinal shifts to $z_{\textrm{nom}}^L$ absorbs any constant carrier phase offset into receiver synchronization and gives $\mathbf{a}_z^{\textrm{SFIM}}(\mathbf{z}^L, \vartheta_k^{\textrm{el}}) = \mathbf{1}_M$ when $z_m^L = z_{\textrm{nom}}^L$ ($\forall m \in \mathcal{M}$), directly recovering the rigid SIM case.

Introducing the unitary diagonal morphing matrix
\begin{equation}\label{eq:morph_diag}
    \boldsymbol{\Lambda}_k^{\textrm{morph}}\!\left(\mathbf{z}^L\right) \triangleq \mathrm{diag}\!\left(\mathbf{a}_z^{\textrm{SFIM}}\!\left(\mathbf{z}^L, \vartheta_k^{\textrm{el}}\right)\right) \in \mathbb{C}^{M \times M},
\end{equation}
which satisfies $\boldsymbol{\Lambda}_k^{\textrm{morph}}(\mathbf{z}^L) \left(\boldsymbol{\Lambda}_k^{\textrm{morph}}(\mathbf{z}^L)\right)^H = \mathbf{I}_M$, the downlink baseband channel $\mathbf{h}_k(\mathbf{z}^L) \in \mathbb{C}^{M \times 1}$ to user $k$ factorizes as
\begin{equation}\label{eq:channel_factorization}
    \mathbf{h}_k\!\left(\mathbf{z}^L\right) = \boldsymbol{\Lambda}_k^{\textrm{morph}}\!\left(\mathbf{z}^L\right) \mathbf{h}_k^{\textrm{nom}}, \quad \forall k \in \mathcal{K},
\end{equation}
where the nominal (unmorphed) channel vector $\mathbf{h}_k^{\textrm{nom}} \in \mathbb{C}^{M \times 1}$ at $z_{\textrm{nom}}^L$ is
\begin{equation}\label{eq:nominal_channel}
    \mathbf{h}_k^{\textrm{nom}} = \sqrt{\beta_k^{\textrm{LS}}}\, g_k^{\textrm{SR}}\, \mathbf{a}_{xy}^{\textrm{SFIM}}\!\left(\vartheta_k^{\textrm{el}}, \varphi_k^{\textrm{az}}\right).
\end{equation}
Equation~\eqref{eq:channel_factorization} highlights the two roles of surface morphing $\mathbf{z}^L$: it reshapes the internal diffraction matrix $\mathbf{W}^L(\mathbf{z}^L)$ in \eqref{eq:sfim_cascade} and applies a direction-dependent aperture phase profile $\boldsymbol{\Lambda}_k^{\textrm{morph}}(\mathbf{z}^L)$ toward each user $k$.

\subsection{Imperfect CSI: Joint Channel Estimation Error and Channel Aging}
\label{subsec:imperfect_csi}
Obtaining exact instantaneous CSI at a LEO satellite is impractical for two reasons: (i) \emph{channel aging} caused by long propagation and feedback delays combined with fast orbital motion, and (ii) \emph{channel estimation error} due to limited pilot overhead, low uplink signal-to-noise ratio, and hardware imperfections.

Let $\tau_k^{\textrm{age}} > 0$ be user $k$'s total CSI aging delay, including two-way propagation, signaling, and processing latency. Since the satellite displacement $v^{\textrm{SAT}} \tau_k^{\textrm{age}}$ over $\tau_k^{\textrm{age}}$ is tiny relative to $d_k^{\textrm{SAT}}$, the large-scale geometry $(\vartheta_k^{\textrm{el}}, \varphi_k^{\textrm{az}})$ and $\beta_k^{\textrm{LS}}$ remains nearly constant and predictable from satellite ephemeris and user position. By contrast, wavelength-scale carrier phases and small-scale fading decorrelate over $\tau_k^{\textrm{age}}$: even after coarse ephemeris-based Doppler pre-compensation, residual Doppler shifts from orbital perturbations, oscillator drift, and user movement cause temporal channel aging.

Suppose CSI is estimated at instant $t - \tau_k^{\textrm{age}}$ under the nominal geometry ($z_m^L = z_{\textrm{nom}}^L$) and used for downlink transmission at instant $t$. Under a first-order Gauss--Markov autoregressive model, the true nominal channel $\mathbf{h}_k^{\textrm{nom}}[t]$ evolves from $\mathbf{h}_k^{\textrm{nom}}[t - \tau_k^{\textrm{age}}]$ as
\begin{equation}\label{eq:channel_aging}
    \mathbf{h}_k^{\textrm{nom}}[t] = \rho_k^{\textrm{age}}\, \mathbf{h}_k^{\textrm{nom}}[t - \tau_k^{\textrm{age}}] + \sqrt{1 - \left(\rho_k^{\textrm{age}}\right)^2}\, \mathbf{e}_k^{\textrm{age}}[t], \quad \forall k \in \mathcal{K},
\end{equation}
where $\mathbf{e}_k^{\textrm{age}}[t] \sim \mathcal{CN}\!\left(\mathbf{0}, \mathbf{R}_k^{\textrm{ch}}\right)$ is the independent temporal innovation with nominal spatial covariance $\mathbf{R}_k^{\textrm{ch}} \in \mathbb{C}^{M \times M}$ ($\mathrm{tr}(\mathbf{R}_k^{\textrm{ch}}) = M \sigma_{k,\textrm{ch}}^2$), and $\rho_k^{\textrm{age}} \in [0, 1]$ is Jakes' temporal correlation coefficient:
\begin{equation}\label{eq:jakes_corr}
    \rho_k^{\textrm{age}} = J_0\!\left(2\pi f_k^{\textrm{Dop}} \tau_k^{\textrm{age}}\right), \quad \forall k \in \mathcal{K},
\end{equation}
with zeroth-order first-kind Bessel function $J_0(\cdot)$ and maximum residual Doppler shift $f_k^{\textrm{Dop}}$ ($\rho_k^{\textrm{age}} \to 1$ means minimal aging, while smaller values mean stronger decorrelation).

At instant $t - \tau_k^{\textrm{age}}$, the satellite obtains an imperfect MMSE estimate $\hat{\mathbf{h}}_k^{\textrm{nom}}[t - \tau_k^{\textrm{age}}]$. By MMSE orthogonality,
\begin{equation}\label{eq:est_error}
    \mathbf{h}_k^{\textrm{nom}}[t - \tau_k^{\textrm{age}}] = \hat{\mathbf{h}}_k^{\textrm{nom}}[t - \tau_k^{\textrm{age}}] + \mathbf{e}_k^{\textrm{est}}[t - \tau_k^{\textrm{age}}], \quad \forall k \in \mathcal{K},
\end{equation}
where the estimation error $\mathbf{e}_k^{\textrm{est}}[t - \tau_k^{\textrm{age}}] \sim \mathcal{CN}(\mathbf{0}, \mathbf{C}_k^{\textrm{est}})$ is independent of both $\hat{\mathbf{h}}_k^{\textrm{nom}}[t - \tau_k^{\textrm{age}}]$ and $\mathbf{e}_k^{\textrm{age}}[t]$. Under isotropic pilot noise, $\mathbf{C}_k^{\textrm{est}} = \sigma_{k,\textrm{est}}^2 \mathbf{I}_M$ with $\sigma_{k,\textrm{est}}^2 = \delta_k^{\textrm{est}} \sigma_{k,\textrm{ch}}^2$ and normalized error variance $\delta_k^{\textrm{est}} \in [0, 1)$.

Plugging \eqref{eq:est_error} into \eqref{eq:channel_aging} and dropping the time index $[t]$ in our single-slot model (writing the outdated estimate simply as $\hat{\mathbf{h}}_k^{\textrm{nom}}$) gives
\begin{equation}\label{eq:unified_nominal_csi}
    \mathbf{h}_k^{\textrm{nom}} = \rho_k^{\textrm{age}}\, \hat{\mathbf{h}}_k^{\textrm{nom}} + \mathbf{e}_k^{\textrm{tot}}, \quad \forall k \in \mathcal{K},
\end{equation}
where the composite CSI error $\mathbf{e}_k^{\textrm{tot}} \in \mathbb{C}^{M \times 1}$ is
\begin{equation}\label{eq:composite_error}
    \mathbf{e}_k^{\textrm{tot}} \triangleq \rho_k^{\textrm{age}}\, \mathbf{e}_k^{\textrm{est}} + \sqrt{1 - \left(\rho_k^{\textrm{age}}\right)^2}\, \mathbf{e}_k^{\textrm{age}}.
\end{equation}
Since $\mathbf{e}_k^{\textrm{est}}$ and $\mathbf{e}_k^{\textrm{age}}$ are independent, $\mathbf{e}_k^{\textrm{tot}} \sim \mathcal{CN}(\mathbf{0}, \mathbf{C}_k^{\textrm{tot}})$ with covariance
\begin{equation}\label{eq:composite_cov}
    \mathbf{C}_k^{\textrm{tot}} = \left(\rho_k^{\textrm{age}}\right)^2 \mathbf{C}_k^{\textrm{est}} + \left(1 - \left(\rho_k^{\textrm{age}}\right)^2\right) \mathbf{R}_k^{\textrm{ch}}.
\end{equation}
In the isotropic case ($\mathbf{C}_k^{\textrm{est}} = \delta_k^{\textrm{est}} \sigma_{k,\textrm{ch}}^2 \mathbf{I}_M$ and $\mathbf{R}_k^{\textrm{ch}} = \sigma_{k,\textrm{ch}}^2 \mathbf{I}_M$), \eqref{eq:composite_cov} simplifies to $\mathbf{C}_k^{\textrm{tot}} = \sigma_{k,\textrm{tot}}^2 \mathbf{I}_M$, where
\begin{equation}\label{eq:iso_error_var}
    \sigma_{k,\textrm{tot}}^2 = \left[1 - \left(\rho_k^{\textrm{age}}\right)^2 \left(1 - \delta_k^{\textrm{est}}\right)\right] \sigma_{k,\textrm{ch}}^2.
\end{equation}
Equation~\eqref{eq:iso_error_var} covers perfect CSI ($\rho_k^{\textrm{age}} = 1, \delta_k^{\textrm{est}} = 0 \Rightarrow \sigma_{k,\textrm{tot}}^2 = 0$), pure estimation error ($\rho_k^{\textrm{age}} = 1$), pure aging ($\delta_k^{\textrm{est}} = 0$), and full decorrelation ($\rho_k^{\textrm{age}} = 0 \Rightarrow \sigma_{k,\textrm{tot}}^2 = \sigma_{k,\textrm{ch}}^2$). Combining \eqref{eq:channel_factorization} and \eqref{eq:unified_nominal_csi}, the actual morphed downlink channel to user $k$ is
\begin{equation}\label{eq:actual_morphed_channel}
    \mathbf{h}_k\!\left(\mathbf{z}^L\right) = \rho_k^{\textrm{age}}\, \boldsymbol{\Lambda}_k^{\textrm{morph}}\!\left(\mathbf{z}^L\right) \hat{\mathbf{h}}_k^{\textrm{nom}} + \boldsymbol{\Lambda}_k^{\textrm{morph}}\!\left(\mathbf{z}^L\right) \mathbf{e}_k^{\textrm{tot}}, \quad \forall k \in \mathcal{K}.
\end{equation}

\subsection{Downlink Wave-Domain Signal Model and Satellite Power Consumption}
\label{subsec:signal_power_model}
In the downlink, the satellite sends $K$ independent unit-power symbols $\mathbf{s}^{\textrm{tx}} \triangleq [s_1^{\textrm{tx}}, s_2^{\textrm{tx}}, \dots, s_K^{\textrm{tx}}]^{\mathsf{T}} \in \mathbb{C}^{K \times 1}$ with $\mathbb{E}\{\mathbf{s}^{\textrm{tx}} (\mathbf{s}^{\textrm{tx}})^H\} = \mathbf{I}_K$. Because spatial precoding happens in the wave domain, each symbol $s_k^{\textrm{tx}}$ is scaled by $\sqrt{p_k^{\textrm{tx}}}$ ($p_k^{\textrm{tx}} \ge 0$) and sent directly to feed antenna $k$, where $\mathbf{p}^{\textrm{tx}} \triangleq [p_1^{\textrm{tx}}, \dots, p_K^{\textrm{tx}}]^{\mathsf{T}} \in \mathbb{R}_{+}^{K \times 1}$ obeys the total RF power budget $\sum_{k=1}^{K} p_k^{\textrm{tx}} \le P^{\max}$.

Letting $\mathbf{e}_i^{\textrm{sel}} \in \{0, 1\}^{K \times 1}$ denote the $i$-th canonical basis vector, the effective wave-domain precoding vector for stream $i \in \mathcal{K}$ is
\begin{equation}\label{eq:eff_beamformer}
    \mathbf{f}_i^{\textrm{SFIM}}\!\left(\boldsymbol{\Theta}, \mathbf{z}^L\right) \triangleq \boldsymbol{\Omega}^{\textrm{SFIM}}\!\left(\boldsymbol{\Theta}, \mathbf{z}^L\right) \mathbf{e}_i^{\textrm{sel}} \in \mathbb{C}^{M \times 1}, \quad \forall i \in \mathcal{K}.
\end{equation}
The signal radiated from layer $L$ is $\mathbf{x}^{\textrm{rad}} = \sum_{i=1}^{K} \mathbf{f}_i^{\textrm{SFIM}}(\boldsymbol{\Theta}, \mathbf{z}^L) \sqrt{p_i^{\textrm{tx}}}\, s_i^{\textrm{tx}} \in \mathbb{C}^{M \times 1}$. Using \eqref{eq:actual_morphed_channel}, the baseband signal received at user $k \in \mathcal{K}$ is
\begin{align}\label{eq:rx_signal}
    y_k^{\textrm{rx}} &= \mathbf{h}_k^H\!\left(\mathbf{z}^L\right) \sum_{i=1}^{K} \mathbf{f}_i^{\textrm{SFIM}}\!\left(\boldsymbol{\Theta}, \mathbf{z}^L\right) \sqrt{p_i^{\textrm{tx}}}\, s_i^{\textrm{tx}} + n_k^{\textrm{rx}} \nonumber\\
    &= \underbrace{\rho_k^{\textrm{age}} \left(\hat{\mathbf{h}}_k^{\textrm{nom}}\right)^H \left(\boldsymbol{\Lambda}_k^{\textrm{morph}}\!\left(\mathbf{z}^L\right)\right)^H \mathbf{f}_k^{\textrm{SFIM}}\!\left(\boldsymbol{\Theta}, \mathbf{z}^L\right) \sqrt{p_k^{\textrm{tx}}}\, s_k^{\textrm{tx}}}_{\text{desired signal (aged estimated CSI)}} \nonumber\\
    &\quad + \underbrace{\sum_{\substack{i=1 \\ i \ne k}}^{K} \rho_k^{\textrm{age}} \left(\hat{\mathbf{h}}_k^{\textrm{nom}}\right)^H \left(\boldsymbol{\Lambda}_k^{\textrm{morph}}\!\left(\mathbf{z}^L\right)\right)^H \mathbf{f}_i^{\textrm{SFIM}}\!\left(\boldsymbol{\Theta}, \mathbf{z}^L\right) \sqrt{p_i^{\textrm{tx}}}\, s_i^{\textrm{tx}}}_{\text{known inter-user interference}} \nonumber\\
    &\quad + \underbrace{\sum_{i=1}^{K} \left(\mathbf{e}_k^{\textrm{tot}}\right)^H \left(\boldsymbol{\Lambda}_k^{\textrm{morph}}\!\left(\mathbf{z}^L\right)\right)^H \mathbf{f}_i^{\textrm{SFIM}}\!\left(\boldsymbol{\Theta}, \mathbf{z}^L\right) \sqrt{p_i^{\textrm{tx}}}\, s_i^{\textrm{tx}}}_{\text{CSI-error-induced interference (estimation error + aging)}} + n_k^{\textrm{rx}},
\end{align}
where $n_k^{\textrm{rx}} \sim \mathcal{CN}(0, \sigma_{k,\textrm{noise}}^2)$ is additive white Gaussian noise with power $\sigma_{k,\textrm{noise}}^2 = k^{\textrm{Boltz}} T_k^{\textrm{sys}} B^{\textrm{sys}}$, determined by Boltzmann's constant $k^{\textrm{Boltz}}$, receiver noise temperature $T_k^{\textrm{sys}}$, and downlink bandwidth $B^{\textrm{sys}}$.

Because the satellite knows only $\hat{\mathbf{h}}_k^{\textrm{nom}}$ and the statistics of $\mathbf{e}_k^{\textrm{tot}}$, applying the worst-case uncorrelated Gaussian noise bound (treating the third term in \eqref{eq:rx_signal} as uncorrelated Gaussian noise given $\hat{\mathbf{h}}_k^{\textrm{nom}}$) yields the CSI-error interference variance
\begin{equation}\label{eq:csi_err_power}
    I_k^{\textrm{CSI}}\!\left(\mathbf{p}^{\textrm{tx}}, \boldsymbol{\Theta}, \mathbf{z}^L\right) = \sum_{i=1}^{K} p_i^{\textrm{tx}} \left(\mathbf{f}_i^{\textrm{SFIM}}\right)^H \tilde{\mathbf{C}}_k^{\textrm{tot}}\!\left(\mathbf{z}^L\right) \mathbf{f}_i^{\textrm{SFIM}},
\end{equation}
where $\tilde{\mathbf{C}}_k^{\textrm{tot}}(\mathbf{z}^L) \triangleq \boldsymbol{\Lambda}_k^{\textrm{morph}}(\mathbf{z}^L) \mathbf{C}_k^{\textrm{tot}} (\boldsymbol{\Lambda}_k^{\textrm{morph}}(\mathbf{z}^L))^H$ (which simplifies to $I_k^{\textrm{CSI}} = \sigma_{k,\textrm{tot}}^2 \sum_{i=1}^{K} p_i^{\textrm{tx}} \|\mathbf{f}_i^{\textrm{SFIM}}\|_2^2$ under isotropic error $\mathbf{C}_k^{\textrm{tot}} = \sigma_{k,\textrm{tot}}^2 \mathbf{I}_M$ since $\boldsymbol{\Lambda}_k^{\textrm{morph}}(\mathbf{z}^L)$ is unitary). Defining the effective known channel $\tilde{\mathbf{h}}_k(\mathbf{z}^L) \triangleq \boldsymbol{\Lambda}_k^{\textrm{morph}}(\mathbf{z}^L) \hat{\mathbf{h}}_k^{\textrm{nom}}$, the effective SINR at user $k$ is

\begin{small}
\begin{equation}\label{eq:eff_sinr}
    \gamma_k^{\textrm{eff}}\!\left(\mathbf{p}^{\textrm{tx}}, \boldsymbol{\Theta}, \mathbf{z}^L\right) = \frac{\left(\rho_k^{\textrm{age}}\right)^2 p_k^{\textrm{tx}} \left|\tilde{\mathbf{h}}_k^H\!\left(\mathbf{z}^L\right) \mathbf{f}_k^{\textrm{SFIM}}\right|^2}{\displaystyle\sum_{\substack{i=1 \\ i \ne k}}^{K} \left(\rho_k^{\textrm{age}}\right)^2 p_i^{\textrm{tx}} \left|\tilde{\mathbf{h}}_k^H\!\left(\mathbf{z}^L\right) \mathbf{f}_i^{\textrm{SFIM}}\right|^2 + I_k^{\textrm{CSI}} + \sigma_{k,\textrm{noise}}^2},
\end{equation}
\end{small}
\!\!omitting explicit arguments of $\mathbf{f}_i^{\textrm{SFIM}}$ and $I_k^{\textrm{CSI}}$ for readability. The achievable downlink rate (in bits/s) is then
\begin{equation}\label{eq:achievable_rate}
    R_k^{\textrm{user}}\!\left(\mathbf{p}^{\textrm{tx}}, \boldsymbol{\Theta}, \mathbf{z}^L\right) = B^{\textrm{sys}} \log_2\!\left(1 + \gamma_k^{\textrm{eff}}\!\left(\mathbf{p}^{\textrm{tx}}, \boldsymbol{\Theta}, \mathbf{z}^L\right)\right).
\end{equation}

The total short-term communication power consumed by the SFIM-enabled LEO satellite is modeled as
\begin{equation}\label{eq:sat_power}
    P^{\textrm{SAT}}\!\left(\mathbf{p}^{\textrm{tx}}\right) = \frac{1}{\eta^{\textrm{PA}}} \sum_{k=1}^{K} p_k^{\textrm{tx}} + K P^{\textrm{RF}} + P^{\textrm{SFIM}} + P^{\textrm{static}},
\end{equation}
where $\eta^{\textrm{PA}} \in (0, 1]$ is the power amplifier (PA) drain efficiency, $P^{\textrm{RF}}$ is the circuit power per RF feed chain (up-converters, mixers, local oscillators, and DACs), $P^{\textrm{static}}$ covers fixed baseband control and payload bus power, and $P^{\textrm{SFIM}}$ is the SFIM reconfiguration power:
\begin{equation}\label{eq:sfim_power}
    P^{\textrm{SFIM}} = L M P^{\textrm{meta}}\!\left(B^{\textrm{bit}}\right) + M P^{\textrm{act}},
\end{equation}
where $P^{\textrm{meta}}(B^{\textrm{bit}})$ is the per-meta-atom phase-tuning power for high-resolution $B^{\textrm{bit}}$-bit phase shifters (modeled accurately by continuous phases in $[0, 2\pi)$) and $P^{\textrm{act}}$ is the quasi-static actuation power per morphable meta-atom on layer $L$. Unlike fully-digital arrays that require $M$ RF chains ($M P^{\textrm{RF}}$, $M \gg K$) and heavy baseband matrix-multiplication hardware, the SFIM scales RF overhead only with $K$, cutting total power draw while keeping high-dimensional beamforming gain.

\subsection{Problem Statement}
\label{subsec:problem_statement}
Downlink resource allocation for the SFIM-enabled LEO satellite must balance two competing goals: maintaining \emph{user fairness} across a wide coverage area and achieving high \emph{onboard energy efficiency} within tight spacecraft power budgets. Sum-based metrics such as sum-rate or global energy efficiency favor beam-center users ($\theta_k^{\textrm{off}} \approx 0$) with high directional gain $G_k^{\textrm{tx}}$ in \eqref{eq:sat_tx_gain} and shorter slant ranges $d_k^{\textrm{SAT}}$, leaving beam-edge and mobile users with poor service under steep antenna roll-off, stronger CSI aging ($\tau_k^{\textrm{age}}$, $\rho_k^{\textrm{age}}$), and uneven CSI-error interference $I_k^{\textrm{CSI}}$. On the other hand, even though SFIM uses much less RF power than fully-digital arrays ($K P^{\textrm{RF}}$ versus $M P^{\textrm{RF}}$), transmitting at full power $P^{\max}$ under imperfect and aged CSI boosts both inter-user and CSI-error interference in \eqref{eq:csi_err_power}--\eqref{eq:eff_sinr}, driving the SINR into saturation at high energy cost. We therefore adopt MM-EE as our objective to protect the weakest user while avoiding wasteful power draw.

To split the total satellite communication power $P^{\textrm{SAT}}(\mathbf{p}^{\textrm{tx}})$ in \eqref{eq:sat_power} across the $K$ streams, we define the power attributed to user $k \in \mathcal{K}$ as
\begin{equation}\label{eq:per_user_power}
    P_k^{\textrm{user}}\!\left(p_k^{\textrm{tx}}\right) \triangleq \frac{1}{\eta^{\textrm{PA}}} p_k^{\textrm{tx}} + P^{\textrm{RF}} + \frac{1}{K}\left(P^{\textrm{SFIM}} + P^{\textrm{static}}\right), \quad \forall k \in \mathcal{K}.
\end{equation}
This assigns dedicated PA and RF-chain power directly to user $k$ and splits the shared payload overhead equally, preserving exact power conservation $\sum_{k=1}^{K} P_k^{\textrm{user}}(p_k^{\textrm{tx}}) = P^{\textrm{SAT}}(\mathbf{p}^{\textrm{tx}})$. From \eqref{eq:achievable_rate} and \eqref{eq:per_user_power}, user $k$'s energy efficiency (in bits/Joule) is
\begin{equation}\label{eq:user_ee}
    \mathrm{EE}_k^{\textrm{user}}\!\left(\mathbf{p}^{\textrm{tx}}, \boldsymbol{\Phi}, \mathbf{z}^L\right) \triangleq \frac{R_k^{\textrm{user}}\!\left(\mathbf{p}^{\textrm{tx}}, \boldsymbol{\Phi}, \mathbf{z}^L\right)}{P_k^{\textrm{user}}\!\left(p_k^{\textrm{tx}}\right)}, \quad \forall k \in \mathcal{K},
\end{equation}
where $\boldsymbol{\Phi} \triangleq \{\boldsymbol{\phi}^1, \boldsymbol{\phi}^2, \dots, \boldsymbol{\phi}^L\}$ collects the $L$-layer complex transmission coefficients mapped one-to-one from $\boldsymbol{\Theta}$ via $\phi_m^l = e^{j\theta_m^l}$ in \eqref{eq:phi_matrix}.

We jointly optimize the transmit power vector $\mathbf{p}^{\textrm{tx}}$, multi-layer SFIM transmission coefficients $\boldsymbol{\Phi}$, and terminal surface-morphing vector $\mathbf{z}^L$ through the following short-term optimization problem:
\begin{subequations}\label{eq:opt_problem}
\begin{align}
    \mathcal{P}_1: \quad & \max_{\mathbf{p}^{\textrm{tx}},\, \boldsymbol{\Phi},\, \mathbf{z}^L} \ \min_{k \in \mathcal{K}} \ \mathrm{EE}_k^{\textrm{user}}\!\left(\mathbf{p}^{\textrm{tx}}, \boldsymbol{\Phi}, \mathbf{z}^L\right) \label{eq:obj_p1} \\
    \text{s.t.} \quad & \mathrm{C}_1: \sum_{k=1}^{K} p_k^{\textrm{tx}} \le P^{\max}, \label{eq:c1} \\
    & \mathrm{C}_2: p_k^{\textrm{tx}} \ge 0, \quad \forall k \in \mathcal{K}, \label{eq:c2} \\
    & \mathrm{C}_3: R_k^{\textrm{user}}\!\left(\mathbf{p}^{\textrm{tx}}, \boldsymbol{\Phi}, \mathbf{z}^L\right) \ge R_k^{\min}, \quad \forall k \in \mathcal{K}, \label{eq:c3} \\
    & \mathrm{C}_4: \left|\phi_m^l\right| = 1, \quad \forall m \in \mathcal{M},\; \forall l \in \mathcal{L}, \label{eq:c4} \\
    & \mathrm{C}_5: z_{\textrm{nom}}^L - z^{\max} \le z_m^L \le z_{\textrm{nom}}^L + z^{\max}, \quad \forall m \in \mathcal{M}, \label{eq:c5}
\end{align}
\end{subequations}
where $\mathrm{C}_1$ and $\mathrm{C}_2$ in \eqref{eq:c1}--\eqref{eq:c2} enforce the total RF power budget $P^{\max}$ and non-negative power allocations; $\mathrm{C}_3$ in \eqref{eq:c3} guarantees a minimum quality-of-service (QoS) rate $R_k^{\min} > 0$ per user to avoid trivial low-rate solutions; $\mathrm{C}_4$ in \eqref{eq:c4} enforces unit-modulus phase shifts on all passive SFIM meta-atoms; and $\mathrm{C}_5$ in \eqref{eq:c5} keeps terminal-layer displacements inside the reversible elastic range in \eqref{eq:morph_bound} so that layer $L$ does not collide with layer $L-1$.

\subsection{Convexity Analysis}
\label{subsec:convexity_analysis}
Problem $\mathcal{P}_1$ in \eqref{eq:opt_problem} is non-smooth and strongly \emph{non-convex} because of its coupled fractional objective and mixed constraints. Linear constraints $\mathrm{C}_1$--$\mathrm{C}_2$ and box bounds $\mathrm{C}_5$ restrict $\mathbf{p}^{\textrm{tx}} \in \mathbb{R}_{+}^{K \times 1}$ and $\mathbf{z}^L \in \mathbb{R}^{M \times 1}$ to a convex simplex and a convex hyperrectangle. In contrast, $\mathrm{C}_4$ restricts $\boldsymbol{\Phi}$ to the non-convex product of complex unit circles, forming the smooth Riemannian submanifold $\mathcal{S}^{LM} \triangleq \{\boldsymbol{\Phi} : |\phi_m^l| = 1, \forall m \in \mathcal{M}, \forall l \in \mathcal{L}\} \subset \mathbb{C}^{LM}$ (writing $\phi_m^l = e^{j\theta_m^l}$ with $\theta_m^l \in [0, 2\pi)$ simply moves this non-convexity into oscillatory exponential terms). Similarly, while the QoS constraint $\mathrm{C}_3$, equivalent to $\gamma_k^{\textrm{eff}}(\mathbf{p}^{\textrm{tx}}, \boldsymbol{\Phi}, \mathbf{z}^L) \ge 2^{R_k^{\min}/B^{\textrm{sys}}} - 1$, is linear in $\mathbf{p}^{\textrm{tx}}$ for fixed $(\boldsymbol{\Phi}, \mathbf{z}^L)$, it is non-convex in $\boldsymbol{\Phi}$, $\mathbf{z}^L$, and jointly in $(\mathbf{p}^{\textrm{tx}}, \boldsymbol{\Phi}, \mathbf{z}^L)$.

The objective $\min_{k \in \mathcal{K}} \mathrm{EE}_k^{\textrm{user}}$ in \eqref{eq:obj_p1} is also non-smooth due to the minimum operator and non-concave both in each block and jointly: (i) in $\mathbf{p}^{\textrm{tx}}$, inter-user interference and CSI-error power $I_k^{\textrm{CSI}}$ in \eqref{eq:csi_err_power}--\eqref{eq:eff_sinr} make $R_k^{\textrm{user}}(\mathbf{p}^{\textrm{tx}})$ non-concave, so its ratio to the affine power $P_k^{\textrm{user}}(p_k^{\textrm{tx}})$ is neither concave nor quasi-concave; (ii) in $\boldsymbol{\Phi}$, the $L$-layer cascade $\boldsymbol{\Omega}^{\textrm{SFIM}}$ in \eqref{eq:sfim_cascade} makes each column $\mathbf{f}_i^{\textrm{SFIM}}$ an $L$-th degree multilinear polynomial in $\{\boldsymbol{\phi}^1, \dots, \boldsymbol{\phi}^L\}$, creating high-order non-convex ratios in $|\tilde{\mathbf{h}}_k^H \mathbf{f}_i^{\textrm{SFIM}}|^2$ and $(\mathbf{f}_i^{\textrm{SFIM}})^H \tilde{\mathbf{C}}_k^{\textrm{tot}} \mathbf{f}_i^{\textrm{SFIM}}$; and (iii) in $\mathbf{z}^L$, oscillatory nonlinear terms enter $\gamma_k^{\textrm{eff}}$ through terminal diffraction $\mathbf{W}^L(\mathbf{z}^L)$ in \eqref{eq:rs_diffraction}--\eqref{eq:obliquity} (via $d_{m,\tilde{m}}^L$, $\cos(\psi_{m,\tilde{m}}^L)$, and $e^{j 2\pi d_{m,\tilde{m}}^L / \lambda^{\textrm{wl}}}$), far-field morphing $\boldsymbol{\Lambda}_k^{\textrm{morph}}(\mathbf{z}^L)$ in \eqref{eq:morph_diag}, and error covariance $\tilde{\mathbf{C}}_k^{\textrm{tot}}(\mathbf{z}^L)$ in \eqref{eq:csi_err_power}, while multiplicative coupling across $(\mathbf{p}^{\textrm{tx}}, \boldsymbol{\Phi}, \mathbf{z}^L)$ breaks joint convexity.

Standard convex solvers therefore cannot solve $\mathcal{P}_1$ directly. Meanwhile, an exhaustive grid search with $Q^{\textrm{grid}}$ quantization levels per variable over the $K + (L+1)M$ continuous dimensions requires $\mathcal{O}\!\left((Q^{\textrm{grid}})^{K + (L+1)M}\right)$ evaluations. Even for a modest payload ($K = 4$, $L = 3$, and $M = 16$, giving $68$ coupled variables), global search is far too slow for short LEO coherence intervals, motivating the structured decomposition method developed in Section~\ref{sec:proposed_solution}.

\section{Solution Approach: Offline Phase}
\label{sec:proposed_solution}

To solve the fractional, non-smooth, and coupled problem $\mathcal{P}_1$ in \eqref{eq:opt_problem}, we design a two-tier GD--BCD framework. The outer loop handles the max-min fractional objective with the generalized Dinkelbach transform, while the inner loop splits the resulting problem into three block coordinate descent (BCD) subproblems over $\mathbf{p}^{\textrm{tx}}$, $\boldsymbol{\Phi}$, and $\mathbf{z}^L$, solved alternately using exact reformulations, fractional programming, and SCA/QT--MM updates.

\subsection{Outer Layer: Generalized Dinkelbach Transform and Epigraph Reformulation}
\label{subsec:dinkelbach}
Let $\mathcal{F} \triangleq \{ \mathbf{X} \triangleq (\mathbf{p}^{\textrm{tx}}, \boldsymbol{\Phi}, \mathbf{z}^L) \mid \mathrm{C}_1\text{--}\mathrm{C}_5 \text{ in } \eqref{eq:opt_problem} \text{ hold} \}$ be the feasible set of $\mathcal{P}_1$, and introduce an auxiliary parameter $\lambda^{\textrm{EE}} \ge 0$. Applying the generalized Dinkelbach transform associates $\mathcal{P}_1$ with $F(\lambda^{\textrm{EE}}) \triangleq \max_{\mathbf{X} \in \mathcal{F}} \min_{k \in \mathcal{K}} \{ R_k^{\textrm{user}}(\mathbf{X}) - \lambda^{\textrm{EE}} P_k^{\textrm{user}}(p_k^{\textrm{tx}}) \}$. Since $P_k^{\textrm{user}}(p_k^{\textrm{tx}}) > 0$ on $\mathcal{F}$, the optimal value $\lambda^{\textrm{EE},\star}$ of $\mathcal{P}_1$ satisfies $F(\lambda^{\textrm{EE},\star}) = 0$. Starting from a feasible point $\mathbf{X}^{(0)} \in \mathcal{F}$ with $\lambda^{\textrm{EE},(0)} \triangleq \min_{k \in \mathcal{K}} \mathrm{EE}_k^{\textrm{user}}(\mathbf{X}^{(0)})$, outer iteration $q \ge 1$ fixes $\lambda^{\textrm{EE}} = \lambda^{\textrm{EE},(q-1)}$, solves the inner problem warm-started at $\mathbf{X}^{(q-1)}$ to get $\mathbf{X}^{(q)}$, and updates
\begin{equation}\label{eq:dinkelbach_update}
    \lambda^{\textrm{EE},(q)} = \min_{k \in \mathcal{K}} \frac{R_k^{\textrm{user}}\!\left(\mathbf{X}^{(q)}\right)}{P_k^{\textrm{user}}\!\left(p_k^{\textrm{tx},(q)}\right)}.
\end{equation}
Because $\min_{k \in \mathcal{K}} \{ R_k^{\textrm{user}}(\mathbf{X}^{(q-1)}) - \lambda^{\textrm{EE},(q-1)} P_k^{\textrm{user}}(p_k^{\textrm{tx},(q-1)}) \} = 0$ by \eqref{eq:dinkelbach_update}, any warm-started inner solver that reaches a non-negative subtractive value guarantees $\lambda^{\textrm{EE},(q)} \ge \lambda^{\textrm{EE},(q-1)}$ even when the inner problem is non-convex (as shown in Section~\ref{subsec:convergence_complexity}).

To remove the non-smooth operator $\min_{k \in \mathcal{K}}\{\cdot\}$, we introduce an epigraph variable $\eta^{\textrm{epi}} \in \mathbb{R}$ and write the inner problem at fixed $\lambda^{\textrm{EE}} = \lambda^{\textrm{EE},(q-1)}$ as
\begin{subequations}\label{eq:p2_epigraph}
\begin{align}
    \mathcal{P}_2\!\left(\lambda^{\textrm{EE}}\right): \quad & \max_{\mathbf{p}^{\textrm{tx}},\, \boldsymbol{\Phi},\, \mathbf{z}^L,\, \eta^{\textrm{epi}}} \quad \eta^{\textrm{epi}} \label{eq:p2_obj} \\
    \text{s.t.} \quad & \mathrm{C}_1\text{--}\mathrm{C}_5 \text{ in } \eqref{eq:opt_problem}, \nonumber \\
    & \mathrm{C}_6: R_k^{\textrm{user}}\!\left(\mathbf{p}^{\textrm{tx}}, \boldsymbol{\Phi}, \mathbf{z}^L\right) - \lambda^{\textrm{EE}} P_k^{\textrm{user}}\!\left(p_k^{\textrm{tx}}\right) \ge \eta^{\textrm{epi}}, \quad \forall k \in \mathcal{K}. \label{eq:p2_c6}
\end{align}
\end{subequations}
Here, \eqref{eq:p2_obj} is linear, while non-convexity and variable coupling remain in $\mathrm{C}_3$, $\mathrm{C}_4$, and $\mathrm{C}_6$. We decouple $(\mathbf{p}^{\textrm{tx}}, \boldsymbol{\Phi}, \mathbf{z}^L)$ using three-block BCD, optimizing one block at a time with the other two held fixed.

\subsection{Block 1: Downlink Transmit Power Optimization via D.C.-Based SCA}
\label{subsec:block1_power}
With $(\boldsymbol{\Phi}, \mathbf{z}^L)$ fixed, we optimize $(\mathbf{p}^{\textrm{tx}}, \eta^{\textrm{epi}})$ by defining the effective channel and CSI-error gains for all $k, i \in \mathcal{K}$:
\begin{align}\label{eq:power_coeffs}
    a_{k,i} &\triangleq \left(\rho_k^{\textrm{age}}\right)^2 \left|\tilde{\mathbf{h}}_k^H\!\left(\mathbf{z}^L\right) \mathbf{f}_i^{\textrm{SFIM}}\!\left(\boldsymbol{\Phi}, \mathbf{z}^L\right)\right|^2 \ge 0, \\
    c_{k,i} &\triangleq \left(\mathbf{f}_i^{\textrm{SFIM}}\!\left(\boldsymbol{\Phi}, \mathbf{z}^L\right)\right)^H \tilde{\mathbf{C}}_k^{\textrm{tot}}\!\left(\mathbf{z}^L\right) \mathbf{f}_i^{\textrm{SFIM}}\!\left(\boldsymbol{\Phi}, \mathbf{z}^L\right) \ge 0.
\end{align}
Letting $b_{k,k} \triangleq c_{k,k}$ and $b_{k,i} \triangleq a_{k,i} + c_{k,i}$ ($\forall i \ne k$), $\gamma_k^{\textrm{eff}}$ in \eqref{eq:eff_sinr} takes the linear-fractional form
\begin{equation}\label{eq:sinr_power}
    \gamma_k^{\textrm{eff}}\!\left(\mathbf{p}^{\textrm{tx}}\right) = \frac{a_{k,k} p_k^{\textrm{tx}}}{\sum_{i=1}^{K} b_{k,i} p_i^{\textrm{tx}} + \sigma_{k,\textrm{noise}}^2}, \quad \forall k \in \mathcal{K},
\end{equation}
where self-power $p_k^{\textrm{tx}}$ appears in the denominator through $b_{k,k} = c_{k,k}$ whenever CSI aging or estimation error is present ($\mathbf{C}_k^{\textrm{tot}} \ne \mathbf{0}$). Setting $\gamma_k^{\min} \triangleq 2^{R_k^{\min}/B^{\textrm{sys}}} - 1 > 0$, the QoS constraint $\mathrm{C}_3$ in \eqref{eq:c3} ($\gamma_k^{\textrm{eff}}(\mathbf{p}^{\textrm{tx}}) \ge \gamma_k^{\min}$) becomes linear in $\mathbf{p}^{\textrm{tx}}$:
\begin{equation}\label{eq:c3_linear_pow}
    \left(a_{k,k} - \gamma_k^{\min} c_{k,k}\right) p_k^{\textrm{tx}} - \gamma_k^{\min} \sum_{\substack{i=1 \\ i \ne k}}^{K} b_{k,i} p_i^{\textrm{tx}} \ge \gamma_k^{\min} \sigma_{k,\textrm{noise}}^2, \quad \forall k \in \mathcal{K}.
\end{equation}
This linear form leads directly to the aging-induced SINR ceiling and exact power feasibility condition below.

\begin{proposition}[Feasibility Condition and Aging-Induced SINR Ceiling]\label{prop:feasibility}
For fixed $(\boldsymbol{\Phi}, \mathbf{z}^L)$, if $c_{k,k} > 0$, user $k$'s effective SINR is strictly bounded by $\gamma_k^{\textrm{eff}}(\mathbf{p}^{\textrm{tx}}) < \gamma_k^{\textrm{ceil}} \triangleq a_{k,k}/c_{k,k}$ (with $\gamma_k^{\textrm{ceil}} \triangleq +\infty$ if $c_{k,k} = 0, a_{k,k} > 0$, and $\gamma_k^{\textrm{ceil}} \triangleq 0$ if $a_{k,k} = 0$). Whenever $a_{k,k} > \gamma_k^{\min} c_{k,k}$ ($\forall k \in \mathcal{K}$), define $\mathbf{M}^{\textrm{feas}} \in \mathbb{R}_+^{K \times K}$ with $[\mathbf{M}^{\textrm{feas}}]_{k,k} = 0$ and $[\mathbf{M}^{\textrm{feas}}]_{k,i} = \gamma_k^{\min} b_{k,i} / (a_{k,k} - \gamma_k^{\min} c_{k,k})$ ($i \ne k$), and $\mathbf{u}^{\textrm{feas}} \in \mathbb{R}_{++}^{K \times 1}$ with $[\mathbf{u}^{\textrm{feas}}]_k = \gamma_k^{\min} \sigma_{k,\textrm{noise}}^2 / (a_{k,k} - \gamma_k^{\min} c_{k,k})$. A vector $\mathbf{p}^{\textrm{tx}}$ satisfying $\mathrm{C}_1$--$\mathrm{C}_3$ exists if and only if: (i) $a_{k,k} > \gamma_k^{\min} c_{k,k}$ ($\gamma_k^{\min} < \gamma_k^{\textrm{ceil}}$), $\forall k \in \mathcal{K}$; (ii) $\varrho(\mathbf{M}^{\textrm{feas}}) < 1$; and (iii) $\mathbf{p}^{\min} \triangleq (\mathbf{I}_K - \mathbf{M}^{\textrm{feas}})^{-1}\mathbf{u}^{\textrm{feas}}$ satisfies $\mathbf{1}_K^{\mathsf{T}} \mathbf{p}^{\min} \le P^{\max}$.
\end{proposition}
\begin{proof}
Since $p_i^{\textrm{tx}}, b_{k,i} \ge 0$ and $\gamma_k^{\min}\sigma_{k,\textrm{noise}}^2 > 0$, \eqref{eq:c3_linear_pow} requires $a_{k,k} - \gamma_k^{\min} c_{k,k} > 0$, i.e., $\gamma_k^{\min} < \gamma_k^{\textrm{ceil}}$ (dividing \eqref{eq:sinr_power} by $p_k^{\textrm{tx}} > 0$ when $c_{k,k} > 0$ gives $\gamma_k^{\textrm{eff}} < a_{k,k}/c_{k,k}$). Dividing \eqref{eq:c3_linear_pow} by $a_{k,k} - \gamma_k^{\min} c_{k,k} > 0$ yields $(\mathbf{I}_K - \mathbf{M}^{\textrm{feas}})\mathbf{p}^{\textrm{tx}} \ge \mathbf{u}^{\textrm{feas}} > \mathbf{0}$. Because $\mathbf{M}^{\textrm{feas}} \ge \mathbf{0}$ and $\mathbf{u}^{\textrm{feas}} > \mathbf{0}$, nonsingular M-matrix (Perron--Frobenius) theory ensures that a solution $\mathbf{p}^{\textrm{tx}} \ge \mathbf{0}$ exists (even for reducible $\mathbf{M}^{\textrm{feas}}$) if and only if $\varrho(\mathbf{M}^{\textrm{feas}}) < 1$. In that case, $(\mathbf{I}_K - \mathbf{M}^{\textrm{feas}})^{-1} = \sum_{s=0}^{\infty} (\mathbf{M}^{\textrm{feas}})^s \ge \mathbf{0}$, so every feasible power vector satisfies $\mathbf{p}^{\textrm{tx}} \ge \mathbf{p}^{\min} > \mathbf{0}$. Hence $\mathrm{C}_1$ ($\mathbf{1}_K^{\mathsf{T}}\mathbf{p}^{\textrm{tx}} \le P^{\max}$) can be satisfied if and only if $\mathbf{1}_K^{\mathsf{T}} \mathbf{p}^{\min} \le P^{\max}$.
\end{proof}

Proposition~\ref{prop:feasibility} shows that increasing transmit power cannot bypass the CSI-error ceiling $\gamma_k^{\textrm{ceil}}$, and it gives an exact closed-form check to initialize Block~1.

With $(\boldsymbol{\Phi}, \mathbf{z}^L)$ fixed, $\mathcal{P}_2(\lambda^{\textrm{EE}})$ simplifies to $\mathcal{P}_{2,\textrm{pow}}: \max_{\mathbf{p}^{\textrm{tx}},\, \eta^{\textrm{epi}}} \eta^{\textrm{epi}}$ subject to linear constraints $\mathrm{C}_1$, $\mathrm{C}_2$, \eqref{eq:c3_linear_pow}, and $\mathrm{C}_6$. Although $P_k^{\textrm{user}}(p_k^{\textrm{tx}})$ in \eqref{eq:per_user_power} is affine, $\mathrm{C}_6$ is still non-convex because plugging \eqref{eq:sinr_power} into \eqref{eq:achievable_rate} produces the D.C. rate $R_k^{\textrm{user}}(\mathbf{p}^{\textrm{tx}}) = f_k^{+}(\mathbf{p}^{\textrm{tx}}) - f_k^{-}(\mathbf{p}^{\textrm{tx}})$, with concave parts $f_k^{+}(\mathbf{p}^{\textrm{tx}}) \triangleq B^{\textrm{sys}} \log_2(a_{k,k} p_k^{\textrm{tx}} + \sum_{i=1}^{K} b_{k,i} p_i^{\textrm{tx}} + \sigma_{k,\textrm{noise}}^2)$ and $f_k^{-}(\mathbf{p}^{\textrm{tx}}) \triangleq B^{\textrm{sys}} \log_2(\sum_{i=1}^{K} b_{k,i} p_i^{\textrm{tx}} + \sigma_{k,\textrm{noise}}^2)$. Linearizing $f_k^{-}(\mathbf{p}^{\textrm{tx}})$ via its first-order Taylor upper bound at inner SCA iterate $\mathbf{p}^{\textrm{tx},(r)}$, with $D_k^{\textrm{pow},(r)} \triangleq \sum_{i=1}^{K} b_{k,i} p_i^{\textrm{tx},(r)} + \sigma_{k,\textrm{noise}}^2 > 0$, gives the global concave lower bound
\begin{align}
    R_k^{\textrm{user}}\!\left(\mathbf{p}^{\textrm{tx}}\right) &\ge \tilde{R}_k^{\textrm{pow}}\!\left(\mathbf{p}^{\textrm{tx}}; \mathbf{p}^{\textrm{tx},(r)}\right) \nonumber\\
    &\triangleq f_k^{+}\!\left(\mathbf{p}^{\textrm{tx}}\right) - B^{\textrm{sys}} \log_2\!\left(D_k^{\textrm{pow},(r)}\right) \nonumber\\
    &\quad - \frac{B^{\textrm{sys}}}{\ln 2 \cdot D_k^{\textrm{pow},(r)}} \sum_{i=1}^{K} b_{k,i} \left(p_i^{\textrm{tx}} - p_i^{\textrm{tx},(r)}\right), \label{eq:rate_lb_pow}
\end{align}
which is tight and shares the same gradient at $\mathbf{p}^{\textrm{tx}} = \mathbf{p}^{\textrm{tx},(r)}$. Substituting $\tilde{R}_k^{\textrm{pow}}(\mathbf{p}^{\textrm{tx}}; \mathbf{p}^{\textrm{tx},(r)})$ for $R_k^{\textrm{user}}(\mathbf{p}^{\textrm{tx}})$ in $\mathrm{C}_6$ gives the convex subproblem
\begin{subequations}\label{eq:block1_convex}
\begin{align}
    \widetilde{\mathcal{P}}_{2,\textrm{pow}}^{(r)}: \quad & \max_{\mathbf{p}^{\textrm{tx}},\, \eta^{\textrm{epi}}} \quad \eta^{\textrm{epi}} \\
    \text{s.t.} \quad & \mathrm{C}_1,\; \mathrm{C}_2,\; \eqref{eq:c3_linear_pow}, \nonumber \\
    & \widetilde{\mathrm{C}}_6: \tilde{R}_k^{\textrm{pow}}\!\left(\mathbf{p}^{\textrm{tx}}; \mathbf{p}^{\textrm{tx},(r)}\right) - \lambda^{\textrm{EE}} P_k^{\textrm{user}}\!\left(p_k^{\textrm{tx}}\right) \ge \eta^{\textrm{epi}}, \quad \forall k \in \mathcal{K}.
\end{align}
\end{subequations}
This exponential-cone program has $K+1$ real variables and can be solved globally using interior-point solvers (such as MOSEK/CVX). Repeatedly setting $\mathbf{p}^{\textrm{tx},(r+1)}$ to the optimal solution of $\widetilde{\mathcal{P}}_{2,\textrm{pow}}^{(r)}$ maintains strict feasibility for $\mathcal{P}_{2,\textrm{pow}}$ and ensures $\eta^{\textrm{epi}}$ never decreases.

\subsection{Block 2: Multi-Layer SFIM Phase-Shift Optimization via Layer-Wise QT--MM}
\label{subsec:block2_phase}
For fixed $(\mathbf{p}^{\textrm{tx}}, \mathbf{z}^L)$, the per-user power $P_k^{\textrm{user}} \triangleq P_k^{\textrm{user}}(p_k^{\textrm{tx}})$ in \eqref{eq:per_user_power} is constant. We decouple the $L$-layer cascade \eqref{eq:sfim_cascade} through Gauss--Seidel layer-wise alternating optimization, updating $\boldsymbol{\phi}^l$ (equivalently $\boldsymbol{\theta}^l \in \mathbb{R}^M$ via $\phi_m^l = e^{j\theta_m^l}$) and $\eta^{\textrm{epi}}$ sequentially for $l = 1, \dots, L$ while keeping $\{\boldsymbol{\phi}^{l'}\}_{l' \ne l}$ fixed.

To isolate layer $l \in \mathcal{L}$ in \eqref{eq:sfim_cascade}, define the downstream matrix $\mathbf{A}^l \in \mathbb{C}^{M \times M}$ and upstream matrix $\mathbf{B}^l \in \mathbb{C}^{M \times K}$ as
\begin{align}\label{eq:cascade_AB}
    \mathbf{A}^l &\triangleq \boldsymbol{\Phi}^L \mathbf{W}^L\!\left(\mathbf{z}^L\right) \cdots \boldsymbol{\Phi}^{l+1} \mathbf{W}^{l+1} \;\; (l < L), \nonumber\\
    \mathbf{B}^l &\triangleq \mathbf{W}^l \boldsymbol{\Phi}^{l-1} \mathbf{W}^{l-1} \cdots \boldsymbol{\Phi}^1 \mathbf{W}^1 \;\; (l > 1),
\end{align}
with $\mathbf{A}^L \triangleq \mathbf{I}_M$ and $\mathbf{B}^1 \triangleq \mathbf{W}^1$. Letting $\mathbf{b}_i^l \triangleq \mathbf{B}^l \mathbf{e}_i^{\textrm{sel}} \in \mathbb{C}^{M \times 1}$ and $\mathbf{G}_i^l \triangleq \mathbf{A}^l \mathrm{diag}(\mathbf{b}_i^l) \in \mathbb{C}^{M \times M}$, the identity $\boldsymbol{\Phi}^l \mathbf{b}_i^l = \mathrm{diag}(\mathbf{b}_i^l)\boldsymbol{\phi}^l$ expresses \eqref{eq:eff_beamformer} linearly in $\boldsymbol{\phi}^l$ as $\mathbf{f}_i^{\textrm{SFIM}}(\boldsymbol{\phi}^l) = \mathbf{A}^l \boldsymbol{\Phi}^l \mathbf{b}_i^l = \mathbf{G}_i^l \boldsymbol{\phi}^l$ ($\forall i \in \mathcal{K}$). Substituting this into \eqref{eq:csi_err_power} and \eqref{eq:eff_sinr}, let $\mathbf{v}_{k,i}^l \triangleq \rho_k^{\textrm{age}} (\mathbf{G}_i^l)^H \tilde{\mathbf{h}}_k(\mathbf{z}^L)$, $\mathbf{u}_k^l \triangleq \sqrt{p_k^{\textrm{tx}}} \mathbf{v}_{k,k}^l$, and form the positive semidefinite interference-plus-CSI-error matrix
\begin{align}\label{eq:S_kl}
    \mathbf{S}_k^l &\triangleq \sum_{\substack{i=1 \\ i \ne k}}^{K} p_i^{\textrm{tx}} \mathbf{v}_{k,i}^l \left(\mathbf{v}_{k,i}^l\right)^H + \sum_{i=1}^{K} p_i^{\textrm{tx}} \left(\mathbf{G}_i^l\right)^H \tilde{\mathbf{C}}_k^{\textrm{tot}}\!\left(\mathbf{z}^L\right) \mathbf{G}_i^l \nonumber\\
    &= \sum_{\substack{i=1 \\ i \ne k}}^{K} p_i^{\textrm{tx}} \mathbf{v}_{k,i}^l \left(\mathbf{v}_{k,i}^l\right)^H + \mathbf{Q}_k^l \odot \left(\sum_{i=1}^{K} p_i^{\textrm{tx}} \left(\mathbf{b}_i^l\right)^* \left(\mathbf{b}_i^l\right)^{\mathsf{T}}\right) \succeq \mathbf{0},
\end{align}
where $\mathbf{Q}_k^l \triangleq (\mathbf{A}^l)^H \tilde{\mathbf{C}}_k^{\textrm{tot}}(\mathbf{z}^L) \mathbf{A}^l$ avoids repeating $M \times M$ matrix multiplications across the $K$ streams. User $k$'s effective SINR then becomes a Hermitian quadratic ratio:
\begin{equation}\label{eq:sinr_phi}
    \gamma_k^{\textrm{eff}}\!\left(\boldsymbol{\phi}^l\right) = \frac{\left|\left(\mathbf{u}_k^l\right)^H \boldsymbol{\phi}^l\right|^2}{\left(\boldsymbol{\phi}^l\right)^H \mathbf{S}_k^l \boldsymbol{\phi}^l + \sigma_{k,\textrm{noise}}^2}, \quad \forall k \in \mathcal{K}.
\end{equation}
Introducing slack SINR variables $\boldsymbol{\xi} \triangleq [\xi_1, \dots, \xi_K]^{\mathsf{T}} \in \mathbb{R}_+^{K \times 1}$, we write the layer-$l$ subproblem as
\begin{subequations}\label{eq:block2_layer_orig}
\begin{align}
    \mathcal{P}_{2,\textrm{ph}}^l: \quad & \max_{\boldsymbol{\phi}^l,\, \boldsymbol{\xi},\, \eta^{\textrm{epi}}} \quad \eta^{\textrm{epi}} \\
    \text{s.t.} \quad & \mathrm{C}_{6a}: B^{\textrm{sys}} \log_2\!\left(1 + \xi_k\right) - \lambda^{\textrm{EE}} P_k^{\textrm{user}} \ge \eta^{\textrm{epi}}, \quad \forall k \in \mathcal{K}, \label{eq:c6a_ph} \\
    & \mathrm{C}_{6b}: \gamma_k^{\textrm{eff}}\!\left(\boldsymbol{\phi}^l\right) \ge \xi_k, \quad \forall k \in \mathcal{K}, \label{eq:c6b_ph} \\
    & \mathrm{C}_{3}': \xi_k \ge \gamma_k^{\min}, \quad \forall k \in \mathcal{K}, \label{eq:c3_ph} \\
    & \mathrm{C}_4^l: \left|\phi_m^l\right| = 1, \quad \forall m \in \mathcal{M}, \label{eq:c4_ph}
\end{align}
\end{subequations}
where non-convexity comes from the quadratic ratio $\mathrm{C}_{6b}$ and the unit-modulus constraint $\mathrm{C}_4^l$.

To decouple $\mathrm{C}_{6b}$, we apply Shen--Yu's multidimensional quadratic transform~\cite{shen2018fp} and write \eqref{eq:sinr_phi} as $\gamma_k^{\textrm{eff}}(\boldsymbol{\phi}^l) = \max_{y_k^l \in \mathbb{C}} g_k^{\textrm{QT}}(\boldsymbol{\phi}^l; y_k^l)$, using auxiliary variables $\{y_k^l \in \mathbb{C}\}_{k \in \mathcal{K}}$ and the surrogate
\begin{align}
    g_k^{\textrm{QT}}\!\left(\boldsymbol{\phi}^l; y_k^l\right) &\triangleq 2\Re\!\left\{\left(y_k^l\right)^* \left(\mathbf{u}_k^l\right)^H \boldsymbol{\phi}^l\right\} \nonumber\\
    &\quad - \left|y_k^l\right|^2 \left(\left(\boldsymbol{\phi}^l\right)^H \mathbf{S}_k^l \boldsymbol{\phi}^l + \sigma_{k,\textrm{noise}}^2\right). \label{eq:qt_surrogate}
\end{align}
At inner iteration $r$ with $\boldsymbol{\phi}^{l,(r)}$ fixed, maximizing $g_k^{\textrm{QT}}(\boldsymbol{\phi}^{l,(r)}; y_k^l)$ gives the unique closed-form update
\begin{equation}\label{eq:qt_y_opt}
    y_k^{l,(r)} = \frac{\left(\mathbf{u}_k^l\right)^H \boldsymbol{\phi}^{l,(r)}}{\left(\boldsymbol{\phi}^{l,(r)}\right)^H \mathbf{S}_k^l \boldsymbol{\phi}^{l,(r)} + \sigma_{k,\textrm{noise}}^2}, \quad \forall k \in \mathcal{K},
\end{equation}
which guarantees $g_k^{\textrm{QT}}(\boldsymbol{\phi}^l; y_k^{l,(r)}) \le \gamma_k^{\textrm{eff}}(\boldsymbol{\phi}^l)$ everywhere, with equality at $\boldsymbol{\phi}^{l,(r)}$.

Although $g_k^{\textrm{QT}}(\boldsymbol{\phi}^l; y_k^{l,(r)})$ is concave quadratic in $\boldsymbol{\phi}^l$, constraint $\mathrm{C}_4^l$ remains non-convex. Rather than using SDR, which requires $\mathcal{O}(M^{4.5})$ matrix lifting and suffers from rank-one randomization errors that can violate $\mathrm{C}_3$, we drop $\mathrm{C}_4^l$ directly via the unconstrained real-phase mapping $\boldsymbol{\phi}^l(\boldsymbol{\theta}^l) = e^{j\boldsymbol{\theta}^l}$ ($\boldsymbol{\theta}^l \in \mathbb{R}^M$). Even though the composite function $\psi_k^l(\boldsymbol{\theta}^l) \triangleq g_k^{\textrm{QT}}(e^{j\boldsymbol{\theta}^l}; y_k^{l,(r)})$ is non-concave in $\boldsymbol{\theta}^l$, its Hessian is globally bounded and admits an exact quadratic minorizer.

\begin{lemma}[Global Quadratic Minorizer in Real Phase Space]\label{lemma:phase_mm}
For fixed $y_k^{l,(r)} \in \mathbb{C}$ and $\boldsymbol{\theta}^{l,(r)} \in \mathbb{R}^M$ ($\boldsymbol{\phi}^{l,(r)} = e^{j\boldsymbol{\theta}^{l,(r)}}$), the gradient of $\psi_k^l(\boldsymbol{\theta}^l)$ at $\boldsymbol{\theta}^{l,(r)}$ is
\begin{align}
    \nabla_{\boldsymbol{\theta}^l} \psi_k^l\!\left(\boldsymbol{\theta}^{l,(r)}\right) &= 2\Im\Big\{\mathrm{diag}\!\left(\left(\boldsymbol{\phi}^{l,(r)}\right)^*\right) \nonumber\\
    &\quad \times \left(y_k^{l,(r)} \mathbf{u}_k^l - \left|y_k^{l,(r)}\right|^2 \mathbf{S}_k^l \boldsymbol{\phi}^{l,(r)}\right)\Big\}, \label{eq:phase_grad}
\end{align}
and its Hessian satisfies $\nabla_{\boldsymbol{\theta}^l}^2 \psi_k^l(\boldsymbol{\theta}^l) \succeq - L_{\theta,k}^{l,(r)} \mathbf{I}_M$ for all $\boldsymbol{\theta}^l \in \mathbb{R}^M$, with curvature constant
\begin{align}
    L_{\theta,k}^{l,(r)} &\triangleq 2 \left|y_k^{l,(r)}\right| \left\|\mathbf{u}_k^l\right\|_\infty \nonumber\\
    &\quad + 2 \left|y_k^{l,(r)}\right|^2 \left(\left\|\mathbf{S}_k^l\right\|_\infty + \lambda_{\max}\!\left(\mathbf{S}_k^l\right)\right) > 0, \label{eq:phase_lipschitz}
\end{align}
where $\|\mathbf{S}_k^l\|_\infty \triangleq \max_{m \in \mathcal{M}} \sum_{n=1}^{M} |[\mathbf{S}_k^l]_{m,n}|$. Consequently, for all $\boldsymbol{\theta}^l \in \mathbb{R}^M$,
\begin{align}
    &\gamma_k^{\textrm{eff}}\!\left(e^{j\boldsymbol{\theta}^l}\right) \ge \psi_k^l\!\left(\boldsymbol{\theta}^l\right) \ge \tilde{\psi}_k^l\!\left(\boldsymbol{\theta}^l; \boldsymbol{\theta}^{l,(r)}\right) \nonumber\\
    &\quad \triangleq \psi_k^l\!\left(\boldsymbol{\theta}^{l,(r)}\right) + \big(\nabla_{\boldsymbol{\theta}^l} \psi_k^l(\boldsymbol{\theta}^{l,(r)})\big)^{\mathsf{T}} \big(\boldsymbol{\theta}^l - \boldsymbol{\theta}^{l,(r)}\big) \nonumber\\
    &\qquad - \frac{L_{\theta,k}^{l,(r)}}{2} \left\|\boldsymbol{\theta}^l - \boldsymbol{\theta}^{l,(r)}\right\|_2^2, \label{eq:phase_minorizer}
\end{align}
with equality and matching gradient at $\boldsymbol{\theta}^l = \boldsymbol{\theta}^{l,(r)}$.
\end{lemma}
\begin{proof}
Let $\tilde{\mathbf{u}} \triangleq y_k^{l,(r)} \mathbf{u}_k^l$ and $\tilde{\mathbf{S}} \triangleq |y_k^{l,(r)}|^2 \mathbf{S}_k^l \succeq \mathbf{0}$. Using $\partial \phi_m^l / \partial \theta_m^l = j \phi_m^l$ and $\tilde{\mathbf{S}} = \tilde{\mathbf{S}}^H$, differentiating $\psi_k^l(\boldsymbol{\theta}^l) = 2\Re\{\tilde{\mathbf{u}}^H \boldsymbol{\phi}^l\} - (\boldsymbol{\phi}^l)^H \tilde{\mathbf{S}} \boldsymbol{\phi}^l - |y_k^{l,(r)}|^2 \sigma_{k,\textrm{noise}}^2$ element by element gives $\partial \psi_k^l / \partial \theta_m^l = 2\Im\{(\phi_m^l)^* [\tilde{u}_m - (\tilde{\mathbf{S}}\boldsymbol{\phi}^l)_m]\}$, which proves \eqref{eq:phase_grad}. Differentiating once more gives the real symmetric Hessian
\begin{align}\label{eq:phase_hessian}
    \nabla_{\boldsymbol{\theta}^l}^2 \psi_k^l\!\left(\boldsymbol{\theta}^l\right) &= -2\,\mathrm{diag}\!\left(\Re\!\left\{(\boldsymbol{\phi}^l)^* \odot \left(\tilde{\mathbf{u}} - \tilde{\mathbf{S}}\boldsymbol{\phi}^l\right)\right\}\right) \nonumber\\
    &\quad - 2\,\Re\!\left\{\mathrm{diag}\!\left((\boldsymbol{\phi}^l)^*\right) \tilde{\mathbf{S}} \mathrm{diag}\!\left(\boldsymbol{\phi}^l\right)\right\}.
\end{align}
For any unit vector $\mathbf{v} \in \mathbb{R}^M$ ($\|\mathbf{v}\|_2 = 1$), since $|\phi_m^l| = 1$, the bound $|(\phi_m^l)^*(\tilde{u}_m - (\tilde{\mathbf{S}}\boldsymbol{\phi}^l)_m)| \le \|\tilde{\mathbf{u}}\|_\infty + \|\tilde{\mathbf{S}}\|_\infty$ bounds the first quadratic form below by $-2(\|\tilde{\mathbf{u}}\|_\infty + \|\tilde{\mathbf{S}}\|_\infty)$. Meanwhile, positive semidefiniteness of $\mathrm{diag}((\boldsymbol{\phi}^l)^*)\tilde{\mathbf{S}}\mathrm{diag}(\boldsymbol{\phi}^l)$ bounds the second term below by $-2\lambda_{\max}(\tilde{\mathbf{S}})$, giving $\mathbf{v}^{\mathsf{T}} \nabla_{\boldsymbol{\theta}^l}^2 \psi_k^l(\boldsymbol{\theta}^l) \mathbf{v} \ge -L_{\theta,k}^{l,(r)}$. Because $\mathrm{C}_3$ ($R_k^{\min} > 0$) is feasible, $\gamma_k^{\textrm{eff}}(\boldsymbol{\phi}^{l,(r)}) > 0$, so $y_k^{l,(r)} \ne 0$, $\mathbf{u}_k^l \ne \mathbf{0}$, and $L_{\theta,k}^{l,(r)} > 0$. Combining the second-order descent lemma with \eqref{eq:qt_surrogate} yields \eqref{eq:phase_minorizer}.
\end{proof}

Since all $K$ minorizers in \eqref{eq:phase_minorizer} share the same isotropic quadratic term $\|\boldsymbol{\theta}^l - \boldsymbol{\theta}^{l,(r)}\|_2^2$, introducing one scalar variable $t_\theta^l \ge \|\boldsymbol{\theta}^l - \boldsymbol{\theta}^{l,(r)}\|_2^2$ turns all $K$ quadratic surrogates into linear inequalities coupled with a single rotated second-order cone (SOC) constraint:
\begin{subequations}\label{eq:block2_convex}
\begin{align}
    \widetilde{\mathcal{P}}_{2,\textrm{ph}}^{l,(r)}: \quad & \max_{\boldsymbol{\theta}^l \in \mathbb{R}^M,\, \boldsymbol{\xi},\, \eta^{\textrm{epi}},\, t_\theta^l \ge 0} \quad \eta^{\textrm{epi}} \\
    \text{s.t.} \quad & \mathrm{C}_{6a},\; \mathrm{C}_3', \quad \mathrm{C}_{\textrm{SOC}}^l: \left\|\boldsymbol{\theta}^l - \boldsymbol{\theta}^{l,(r)}\right\|_2^2 \le t_\theta^l, \label{eq:soc_phase} \\
    & \widetilde{\mathrm{C}}_{6b}: \psi_k^l\!\left(\boldsymbol{\theta}^{l,(r)}\right) + \big(\nabla_{\boldsymbol{\theta}^l} \psi_k^l(\boldsymbol{\theta}^{l,(r)})\big)^{\mathsf{T}} \big(\boldsymbol{\theta}^l - \boldsymbol{\theta}^{l,(r)}\big) \nonumber\\
    &\qquad\quad - \frac{L_{\theta,k}^{l,(r)}}{2} t_\theta^l \ge \xi_k, \quad \forall k \in \mathcal{K}.
\end{align}
\end{subequations}
This compact conic program contains $K$ 3D exponential cones, $2K$ linear inequalities, and one $(M+2)$-dimensional rotated SOC \eqref{eq:soc_phase}, and can be solved globally in polynomial time without matrix lifting. At each inner step $r$, we wrap $\boldsymbol{\theta}^{l,(r+1)}$ onto $[0, 2\pi)$ and update $\boldsymbol{\phi}^{l,(r+1)} = e^{j\boldsymbol{\theta}^{l,(r+1)}}$ and $y_k^{l,(r+1)}$ via \eqref{eq:qt_y_opt}, keeping $\mathrm{C}_3$ and $\mathrm{C}_4^l$ strictly satisfied while non-decreasing $\eta^{\textrm{epi}}$.

\subsection{Block 3: Terminal-Layer Surface-Morphing Optimization via Adaptive-Curvature Proximal SCA}
\label{subsec:block3_morph}
With $(\mathbf{p}^{\textrm{tx}}, \boldsymbol{\Phi})$ fixed, Block~3 optimizes the terminal-layer ($L \ge 2$) longitudinal morphing vector $\mathbf{z}^L \in \mathbb{R}^M$ and $\eta^{\textrm{epi}}$. Recall that $\mathbf{z}^L$ enters the problem simultaneously through the diffraction matrix $\mathbf{W}^L(\mathbf{z}^L)$ in \eqref{eq:rs_diffraction}, the far-field morphing phase $\boldsymbol{\Lambda}_k^{\textrm{morph}}(\mathbf{z}^L)$ in \eqref{eq:morph_diag}, and the morphed CSI-error covariance $\tilde{\mathbf{C}}_k^{\textrm{tot}}(\mathbf{z}^L)$ in \eqref{eq:csi_err_power}.

To group these terms cleanly, define the $\mathbf{z}^L$-independent pre-terminal wave vector $\boldsymbol{\zeta}_i^{\textrm{pre}} \triangleq \boldsymbol{\Phi}^{L-1}\mathbf{W}^{L-1} \cdots \boldsymbol{\Phi}^1 \mathbf{W}^1 \mathbf{e}_i^{\textrm{sel}} = \boldsymbol{\Phi}^{L-1}\mathbf{b}_i^{L-1} \in \mathbb{C}^{M \times 1}$ ($\forall i \in \mathcal{K}$) leaving layer $L-1$, and the morphed radiating vector $\mathbf{q}_{k,i}(\mathbf{z}^L) \triangleq (\boldsymbol{\Lambda}_k^{\textrm{morph}}(\mathbf{z}^L))^H \mathbf{f}_i^{\textrm{SFIM}}(\mathbf{z}^L) = (\boldsymbol{\Lambda}_k^{\textrm{morph}}(\mathbf{z}^L))^H \boldsymbol{\Phi}^L \mathbf{W}^L(\mathbf{z}^L) \boldsymbol{\zeta}_i^{\textrm{pre}} \in \mathbb{C}^{M \times 1}$ ($\forall k, i \in \mathcal{K}$). Because layer $L-1$ lies on the fixed plane $z_{\textrm{nom}}^{L-1}$, the $m$-th row of $\mathbf{W}^L(\mathbf{z}^L)$ and the $m$-th diagonal entry of $\boldsymbol{\Lambda}_k^{\textrm{morph}}(\mathbf{z}^L)$ depend only on $z_m^L$. Hence, the $m$-th element of $\mathbf{q}_{k,i}(\mathbf{z}^L)$ is a scalar function of $z_m^L$:
\begin{align}
    q_{k,i,m}\!\left(z_m^L\right) &= e^{j \frac{2\pi}{\lambda^{\textrm{wl}}} \left(z_m^L - z_{\textrm{nom}}^L\right) \cos\vartheta_k^{\textrm{el}}}\, \phi_m^L \nonumber\\
    &\quad \times \sum_{\tilde{m}=1}^{M} w_{m,\tilde{m}}^L\!\left(z_m^L\right) \zeta_{i,\tilde{m}}^{\textrm{pre}}, \quad \forall m \in \mathcal{M}. \label{eq:q_kim_scalar}
\end{align}
Using $\tilde{\mathbf{h}}_k^H(\mathbf{z}^L) \mathbf{f}_i^{\textrm{SFIM}}(\mathbf{z}^L) = (\hat{\mathbf{h}}_k^{\textrm{nom}})^H \mathbf{q}_{k,i}(\mathbf{z}^L) \triangleq s_{k,i}(\mathbf{z}^L)$ and $(\mathbf{f}_i^{\textrm{SFIM}})^H \tilde{\mathbf{C}}_k^{\textrm{tot}}(\mathbf{z}^L) \mathbf{f}_i^{\textrm{SFIM}} = \mathbf{q}_{k,i}^H(\mathbf{z}^L) \mathbf{C}_k^{\textrm{tot}} \mathbf{q}_{k,i}(\mathbf{z}^L)$, user $k$'s effective SINR in \eqref{eq:eff_sinr} becomes $\gamma_k^{\textrm{eff}}(\mathbf{z}^L) = N_k^{\textrm{mo}}(\mathbf{z}^L) / D_k^{\textrm{mo}}(\mathbf{z}^L)$, where $N_k^{\textrm{mo}}(\mathbf{z}^L) \triangleq (\rho_k^{\textrm{age}})^2 p_k^{\textrm{tx}} |s_{k,k}(\mathbf{z}^L)|^2$ and
\begin{align}
    D_k^{\textrm{mo}}\!\left(\mathbf{z}^L\right) &\triangleq \sum_{\substack{i=1 \\ i \ne k}}^{K} \left(\rho_k^{\textrm{age}}\right)^2 p_i^{\textrm{tx}} \left|s_{k,i}\!\left(\mathbf{z}^L\right)\right|^2 \nonumber\\
    &\quad + \sum_{i=1}^{K} p_i^{\textrm{tx}} \mathbf{q}_{k,i}^H\!\left(\mathbf{z}^L\right) \mathbf{C}_k^{\textrm{tot}} \mathbf{q}_{k,i}\!\left(\mathbf{z}^L\right) + \sigma_{k,\textrm{noise}}^2. \label{eq:D_morph}
\end{align}

To derive $\nabla_{\mathbf{z}^L} \gamma_k^{\textrm{eff}}(\mathbf{z}^L)$ in closed form, let $\Delta z_m \triangleq z_m^L - z_{\textrm{nom}}^{L-1} > 0$. From $d_{m,\tilde{m}}^L = \sqrt{(x_m^L - x_{\tilde{m}}^{L-1})^2 + (y_m^L - y_{\tilde{m}}^{L-1})^2 + \Delta z_m^2}$ and $\partial d_{m,\tilde{m}}^L / \partial z_m^L = \Delta z_m / d_{m,\tilde{m}}^L$, differentiating \eqref{eq:rs_diffraction}--\eqref{eq:obliquity} gives
\begin{align}
    &\frac{\partial w_{m,\tilde{m}}^L(z_m^L)}{\partial z_m^L} = A^{\textrm{meta}} e^{j \frac{2\pi}{\lambda^{\textrm{wl}}} d_{m,\tilde{m}}^L} \nonumber\\
    &\quad \times \Bigg[ \bigg(\frac{1}{2\pi (d_{m,\tilde{m}}^L)^3} - j\frac{1}{\lambda^{\textrm{wl}} (d_{m,\tilde{m}}^L)^2}\bigg) \nonumber\\
    &\qquad + \Delta z_m^2 \bigg(-\frac{3}{2\pi (d_{m,\tilde{m}}^L)^5} + \frac{2\pi}{(\lambda^{\textrm{wl}})^2 (d_{m,\tilde{m}}^L)^3} \nonumber\\
    &\qquad\qquad\;\; + j\frac{3}{\lambda^{\textrm{wl}} (d_{m,\tilde{m}}^L)^4}\bigg) \Bigg]. \label{eq:dw_dz}
\end{align}
Applying the product rule to \eqref{eq:q_kim_scalar} yields
\begin{align}
    &\frac{\partial q_{k,i,m}\!\left(z_m^L\right)}{\partial z_m^L} = j \frac{2\pi \cos\vartheta_k^{\textrm{el}}}{\lambda^{\textrm{wl}}}\, q_{k,i,m}\!\left(z_m^L\right) \nonumber\\
    &\quad + e^{j \frac{2\pi}{\lambda^{\textrm{wl}}} \left(z_m^L - z_{\textrm{nom}}^L\right) \cos\vartheta_k^{\textrm{el}}}\, \phi_m^L \sum_{\tilde{m}=1}^{M} \frac{\partial w_{m,\tilde{m}}^L\!\left(z_m^L\right)}{\partial z_m^L} \zeta_{i,\tilde{m}}^{\textrm{pre}}. \label{eq:dq_dz}
\end{align}
Since $q_{k,i,m}$ depends only on $z_m^L$ and $\mathbf{C}_k^{\textrm{tot}} = (\mathbf{C}_k^{\textrm{tot}})^H$, it follows that
\begin{align}
    &\frac{\partial \left|s_{k,i}\!\left(\mathbf{z}^L\right)\right|^2}{\partial z_m^L} \nonumber\\
    &\quad = 2\Re\!\left\{ s_{k,i}^*\!\left(\mathbf{z}^L\right) \left(\hat{h}_{k,m}^{\textrm{nom}}\right)^* \frac{\partial q_{k,i,m}\!\left(z_m^L\right)}{\partial z_m^L} \right\}, \label{eq:ds2_dz} \\
    &\frac{\partial \left(\mathbf{q}_{k,i}^H\!\left(\mathbf{z}^L\right) \mathbf{C}_k^{\textrm{tot}} \mathbf{q}_{k,i}\!\left(\mathbf{z}^L\right)\right)}{\partial z_m^L} \nonumber\\
    &\quad = 2\Re\!\left\{ \left[\mathbf{C}_k^{\textrm{tot}} \mathbf{q}_{k,i}\!\left(\mathbf{z}^L\right)\right]_m^* \frac{\partial q_{k,i,m}\!\left(z_m^L\right)}{\partial z_m^L} \right\}. \label{eq:dqCq_dz}
\end{align}
By the quotient rule, the $m$-th component of $\nabla_{\mathbf{z}^L} \gamma_k^{\textrm{eff}}(\mathbf{z}^L) \in \mathbb{R}^{M \times 1}$ is
\begin{align}
    \left[\nabla_{\mathbf{z}^L} \gamma_k^{\textrm{eff}}\!\left(\mathbf{z}^L\right)\right]_m &= \frac{1}{D_k^{\textrm{mo}}\!\left(\mathbf{z}^L\right)} \Bigg(\frac{\partial N_k^{\textrm{mo}}\!\left(\mathbf{z}^L\right)}{\partial z_m^L} \nonumber\\
    &\quad - \gamma_k^{\textrm{eff}}\!\left(\mathbf{z}^L\right) \frac{\partial D_k^{\textrm{mo}}\!\left(\mathbf{z}^L\right)}{\partial z_m^L}\Bigg), \quad \forall m \in \mathcal{M}, \label{eq:grad_sinr_z}
\end{align}
where $\partial N_k^{\textrm{mo}}/\partial z_m^L$ and $\partial D_k^{\textrm{mo}}/\partial z_m^L$ follow directly from \eqref{eq:D_morph}, \eqref{eq:ds2_dz}, and \eqref{eq:dqCq_dz}.

With slack SINR vector $\boldsymbol{\xi} \in \mathbb{R}_+^{K \times 1}$, Block~3 solves $\mathcal{P}_{2,\textrm{mo}}: \max_{\mathbf{z}^L,\, \boldsymbol{\xi},\, \eta^{\textrm{epi}}} \eta^{\textrm{epi}}$ subject to the box bound $\mathrm{C}_5$ in \eqref{eq:opt_problem}, $\mathrm{C}_{6a}$ and $\mathrm{C}_3'$ in \eqref{eq:block2_layer_orig}, and $\mathrm{C}_{6c}: \gamma_k^{\textrm{eff}}(\mathbf{z}^L) \ge \xi_k$ ($\forall k \in \mathcal{K}$). While $\mathrm{C}_{6a}$, $\mathrm{C}_3'$, and $\mathrm{C}_5$ are convex, $\mathrm{C}_{6c}$ is multimodal because of the oscillatory near-field diffraction and far-field steering phases in \eqref{eq:q_kim_scalar}. Even so, since $0 < z^{\max} < z_{\textrm{nom}}^L - z_{\textrm{nom}}^{L-1}$ (which guarantees $d_{m,\tilde{m}}^L > 0$) and $D_k^{\textrm{mo}}(\mathbf{z}^L) \ge \sigma_{k,\textrm{noise}}^2 > 0$, $\gamma_k^{\textrm{eff}}(\mathbf{z}^L)$ is $C^\infty$-smooth on the compact box $\mathcal{Z} \triangleq [z_{\textrm{nom}}^L - z^{\max}, z_{\textrm{nom}}^L + z^{\max}]^M$, with a finite gradient Lipschitz constant $L_z^{\max} < \infty$. Around iterate $\mathbf{z}^{L,(r)}$, we build the concave proximal-linear surrogate with adaptive curvature $\kappa_z^{(r)} > 0$:
\begin{align}
    &\tilde{\gamma}_k^{\textrm{mo}}\!\left(\mathbf{z}^L; \mathbf{z}^{L,(r)}, \kappa_z^{(r)}\right) \triangleq \gamma_k^{\textrm{eff}}\!\left(\mathbf{z}^{L,(r)}\right) \nonumber\\
    &\quad + \big(\nabla_{\mathbf{z}^L} \gamma_k^{\textrm{eff}}(\mathbf{z}^{L,(r)})\big)^{\mathsf{T}} \big(\mathbf{z}^L - \mathbf{z}^{L,(r)}\big) \nonumber\\
    &\quad - \frac{\kappa_z^{(r)}}{2} \left\|\mathbf{z}^L - \mathbf{z}^{L,(r)}\right\|_2^2. \label{eq:morph_surrogate}
\end{align}
Introducing a shared scalar $t_z \ge \|\mathbf{z}^L - \mathbf{z}^{L,(r)}\|_2^2$ gives the convex conic subproblem
\begin{subequations}\label{eq:block3_convex}
\begin{align}
    \widetilde{\mathcal{P}}_{2,\textrm{mo}}^{(r)}: \quad & \max_{\mathbf{z}^L,\, \boldsymbol{\xi},\, \eta^{\textrm{epi}},\, t_z \ge 0} \quad \eta^{\textrm{epi}} \\
    \text{s.t.} \quad & \mathrm{C}_{6a},\; \mathrm{C}_3',\; \mathrm{C}_5, \quad \mathrm{C}_{\textrm{SOC}}^{z}: \left\|\mathbf{z}^L - \mathbf{z}^{L,(r)}\right\|_2^2 \le t_z, \\
    & \widetilde{\mathrm{C}}_{6c}: \gamma_k^{\textrm{eff}}\!\left(\mathbf{z}^{L,(r)}\right) + \big(\nabla_{\mathbf{z}^L} \gamma_k^{\textrm{eff}}(\mathbf{z}^{L,(r)})\big)^{\mathsf{T}} \big(\mathbf{z}^L - \mathbf{z}^{L,(r)}\big) \nonumber\\
    &\qquad\quad - \frac{\kappa_z^{(r)}}{2} t_z \ge \xi_k, \quad \forall k \in \mathcal{K}.
\end{align}
\end{subequations}
To avoid overly small steps while still ensuring a valid minorizer, we check if the candidate solution $\hat{\mathbf{z}}^L$ of $\widetilde{\mathcal{P}}_{2,\textrm{mo}}^{(r)}$ satisfies
\begin{equation}\label{eq:backtracking_check}
    \gamma_k^{\textrm{eff}}\!\left(\hat{\mathbf{z}}^L\right) \ge \tilde{\gamma}_k^{\textrm{mo}}\!\left(\hat{\mathbf{z}}^L; \mathbf{z}^{L,(r)}, \kappa_z^{(r)}\right), \quad \forall k \in \mathcal{K}.
\end{equation}
If not, we increase $\kappa_z^{(r)} \leftarrow \beta_z \kappa_z^{(r)}$ ($\beta_z > 1$) and re-solve $\widetilde{\mathcal{P}}_{2,\textrm{mo}}^{(r)}$. By the descent lemma on $\mathcal{Z}$, \eqref{eq:backtracking_check} must hold once $\kappa_z^{(r)} \ge L_z^{\max}$, so this backtracking finishes within at most $\max\{0, \lceil \log_{\beta_z}(L_z^{\max}/\kappa_z^{\min}) \rceil\}$ steps. Updating $\mathbf{z}^{L,(r+1)} = \hat{\mathbf{z}}^L$ then guarantees $\gamma_k^{\textrm{eff}}(\mathbf{z}^{L,(r+1)}) \ge \xi_k^{(r+1)} \ge \gamma_k^{\min}$ and keeps $\eta^{\textrm{epi}}$ non-decreasing.

\subsection{Overall Algorithm, Convergence, and Complexity Analysis}
\label{subsec:convergence_complexity}
Algorithm~\ref{alg:overall} outlines the full two-tier GD--BCD procedure. To find a strictly feasible starting point $\mathbf{X}^{(0)} = (\mathbf{p}^{\textrm{tx},(0)}, \boldsymbol{\Phi}^{(0)}, \mathbf{z}^{L,(0)}) \in \mathcal{F}$, we set $\mathbf{z}^{L,(0)} = z_{\textrm{nom}}^L \mathbf{1}_M$ and initialize $\boldsymbol{\Phi}^{(0)}$, then test Proposition~\ref{prop:feasibility}. If $\mathrm{C}_1$--$\mathrm{C}_3$ are not yet satisfied, a short Phase-0 step maximizes $\min_{k \in \mathcal{K}}(\gamma_k^{\textrm{eff}}/\gamma_k^{\min})$ using Block~2 and Block~3 updates (without $\mathrm{C}_3'$) until Proposition~\ref{prop:feasibility} holds, after which setting $\mathbf{p}^{\textrm{tx},(0)} = \mathbf{p}^{\min}$ guarantees strict feasibility.

\begin{algorithm}[t]
	\caption{GD--BCD Joint Optimization for SFIM-LEO MM-EE}
	\label{alg:overall}
	\begin{algorithmic}[1]
		\State \textbf{Initialize:} Set $q = 0$, tolerances $\epsilon_{\textrm{Dink}}, \epsilon_{\textrm{BCD}}, \epsilon_{\textrm{in}} > 0$, $\kappa_z^{\min} > 0$, and $\beta_z > 1$. Find strictly feasible $\mathbf{X}^{(0)} \in \mathcal{F}$ via Proposition~\ref{prop:feasibility} (with Phase-0 restoration if needed) and compute $\lambda^{\textrm{EE},(0)}$ via \eqref{eq:dinkelbach_update}.
		\Repeat \Comment{\emph{Outer Generalized Dinkelbach Loop}}
		\State $q \leftarrow q + 1$; $\lambda^{\textrm{EE}} \leftarrow \lambda^{\textrm{EE},(q-1)}$; $n \leftarrow 0$; $\tilde{\mathbf{X}}^{(0)} \triangleq (\tilde{\mathbf{p}}^{(0)}, \tilde{\boldsymbol{\Phi}}^{(0)}, \tilde{\mathbf{z}}^{L,(0)}) \leftarrow \mathbf{X}^{(q-1)}$; $\eta^{\textrm{epi},(0)} \leftarrow 0$.
		\Repeat \Comment{\emph{Inner BCD Loop for $\mathcal{P}_2(\lambda^{\textrm{EE}})$}}
		\State $n \leftarrow n + 1$.
		\State \textbf{Block 1:} Given $(\tilde{\boldsymbol{\Phi}}^{(n-1)}, \tilde{\mathbf{z}}^{L,(n-1)})$, iteratively solve $\widetilde{\mathcal{P}}_{2,\textrm{pow}}^{(r)}$ in \eqref{eq:block1_convex} from $\tilde{\mathbf{p}}^{(n-1)}$ until relative gain $\le \epsilon_{\textrm{in}}$ to obtain $\tilde{\mathbf{p}}^{(n)}$.
		\State \textbf{Block 2:} Given $(\tilde{\mathbf{p}}^{(n)}, \tilde{\mathbf{z}}^{L,(n-1)})$, set $\tilde{\boldsymbol{\Phi}}^{(n)} \leftarrow \tilde{\boldsymbol{\Phi}}^{(n-1)}$. For $l = 1, \dots, L$, form $\mathbf{A}^l, \mathbf{B}^l$ via \eqref{eq:cascade_AB}, $\mathbf{u}_k^l$, and $\mathbf{S}_k^l$ via \eqref{eq:S_kl}; iterate \eqref{eq:qt_y_opt}, \eqref{eq:phase_lipschitz}, and $\widetilde{\mathcal{P}}_{2,\textrm{ph}}^{l,(r)}$ in \eqref{eq:block2_convex} until gain $\le \epsilon_{\textrm{in}}$, and set $\tilde{\boldsymbol{\phi}}^{l,(n)} = e^{j\boldsymbol{\theta}^{l,\star}}$.
		\State \textbf{Block 3:} Given $(\tilde{\mathbf{p}}^{(n)}, \tilde{\boldsymbol{\Phi}}^{(n)})$, form $\boldsymbol{\zeta}_i^{\textrm{pre}} = \tilde{\boldsymbol{\Phi}}^{L-1,(n)}\mathbf{b}_i^{L-1}$; iteratively evaluate \eqref{eq:dw_dz}--\eqref{eq:grad_sinr_z}, reset $\kappa_z^{(r)} = \kappa_z^{\min}$, and solve $\widetilde{\mathcal{P}}_{2,\textrm{mo}}^{(r)}$ in \eqref{eq:block3_convex} with $\kappa_z^{(r)} \leftarrow \beta_z \kappa_z^{(r)}$ until \eqref{eq:backtracking_check} holds, repeating until gain $\le \epsilon_{\textrm{in}}$ to obtain $\tilde{\mathbf{z}}^{L,(n)}$.
		\State Set $\eta^{\textrm{epi},(n)} = \min_{k \in \mathcal{K}} \{ R_k^{\textrm{user}}(\tilde{\mathbf{X}}^{(n)}) - \lambda^{\textrm{EE}} P_k^{\textrm{user}}(\tilde{p}_k^{(n)}) \}$.
		\Until{$n \ge 2$ and $|\eta^{\textrm{epi},(n)} - \eta^{\textrm{epi},(n-1)}| \le \epsilon_{\textrm{BCD}} (B^{\textrm{sys}} + |\eta^{\textrm{epi},(n-1)}|)$.}
		\State Set $\mathbf{X}^{(q)} = \tilde{\mathbf{X}}^{(n)}$, $\eta^{\textrm{epi},(q,\star)} = \eta^{\textrm{epi},(n)}$, and update $\lambda^{\textrm{EE},(q)}$ via \eqref{eq:dinkelbach_update}.
		\Until{$\eta^{\textrm{epi},(q,\star)} / B^{\textrm{sys}} \le \epsilon_{\textrm{Dink}}$ or $(\lambda^{\textrm{EE},(q)} - \lambda^{\textrm{EE},(q-1)}) / \lambda^{\textrm{EE},(q-1)} \le \epsilon_{\textrm{Dink}}$.}
		\State \textbf{Output:} $(\mathbf{p}^{\textrm{tx},\star}, \boldsymbol{\Phi}^\star, \mathbf{z}^{L,\star}) = \mathbf{X}^{(q)}$ and $\lambda^{\textrm{EE},\star} = \lambda^{\textrm{EE},(q)}$.
	\end{algorithmic}
\end{algorithm}

\begin{theorem}[Monotonic Convergence of Algorithm~\ref{alg:overall}]\label{thm:convergence}
Starting from any strictly feasible $\mathbf{X}^{(0)} \in \mathcal{F}$, all iterates of Algorithm~\ref{alg:overall} stay strictly feasible for $\mathcal{P}_1$. Moreover, the inner epigraph sequence $\{\eta^{\textrm{epi},(n)}\}$ at each fixed $\lambda^{\textrm{EE},(q-1)}$ and the outer MM-EE sequence $\{\lambda^{\textrm{EE},(q)}\}$ are monotonically non-decreasing, and $\{\lambda^{\textrm{EE},(q)}\}$ converges to a finite limit $\lambda^{\textrm{EE},\star}$.
\end{theorem}
\begin{proof}
At outer iteration $q \ge 1$, let $\Psi^{(q-1)}(\mathbf{X}) \triangleq \min_{k \in \mathcal{K}} \{ R_k^{\textrm{user}}(\mathbf{X}) - \lambda^{\textrm{EE},(q-1)} P_k^{\textrm{user}}(p_k^{\textrm{tx}}) \}$. Each inner BCD pass $n$ satisfies
\begin{align}
    &\Psi^{(q-1)}\!\left(\tilde{\mathbf{p}}^{(n-1)}, \tilde{\boldsymbol{\Phi}}^{(n-1)}, \tilde{\mathbf{z}}^{L,(n-1)}\right) \nonumber\\
    &\quad \overset{(a)}{\le} \Psi^{(q-1)}\!\left(\tilde{\mathbf{p}}^{(n)}, \tilde{\boldsymbol{\Phi}}^{(n-1)}, \tilde{\mathbf{z}}^{L,(n-1)}\right) \nonumber\\
    &\quad \overset{(b)}{\le} \Psi^{(q-1)}\!\left(\tilde{\mathbf{p}}^{(n)}, \tilde{\boldsymbol{\Phi}}^{(n)}, \tilde{\mathbf{z}}^{L,(n-1)}\right) \nonumber\\
    &\quad \overset{(c)}{\le} \Psi^{(q-1)}\!\left(\tilde{\mathbf{p}}^{(n)}, \tilde{\boldsymbol{\Phi}}^{(n)}, \tilde{\mathbf{z}}^{L,(n)}\right). \label{eq:convergence_chain}
\end{align}
Here, $(a)$ holds because $\tilde{R}_k^{\textrm{pow}}(\mathbf{p}^{\textrm{tx}}; \mathbf{p}^{\textrm{tx},(r)}) \le R_k^{\textrm{user}}(\mathbf{p}^{\textrm{tx}})$ in \eqref{eq:rate_lb_pow} is tight at $\mathbf{p}^{\textrm{tx},(r)}$, keeping $\mathbf{p}^{\textrm{tx},(r)}$ feasible for \eqref{eq:block1_convex}, maintaining $\mathrm{C}_1$--$\mathrm{C}_3$, and non-decreasing $\Psi^{(q-1)}$. Inequality $(b)$ follows across layers $l = 1, \dots, L$ from Lemma~\ref{lemma:phase_mm}, which preserves $\mathrm{C}_3$ and $\mathrm{C}_4^l$. Finally, $(c)$ holds because finite-step backtracking \eqref{eq:backtracking_check} enforces $\gamma_k^{\textrm{eff}}(\mathbf{z}^{L,(r+1)}) \ge \tilde{\gamma}_k^{\textrm{mo}}(\mathbf{z}^{L,(r+1)}; \mathbf{z}^{L,(r)}, \kappa_z^{(r)}) \ge \xi_k^{(r+1)} \ge \gamma_k^{\min}$, preserving $\mathrm{C}_3$ and $\mathrm{C}_5$.

Because the inner loop starts from $\tilde{\mathbf{X}}^{(0)} = \mathbf{X}^{(q-1)}$ where $\Psi^{(q-1)}(\tilde{\mathbf{X}}^{(0)}) = 0$, induction over \eqref{eq:convergence_chain} yields $\eta^{\textrm{epi},(q,\star)} = \Psi^{(q-1)}(\mathbf{X}^{(q)}) \ge 0$, meaning $R_k^{\textrm{user}}(\mathbf{X}^{(q)}) - \lambda^{\textrm{EE},(q-1)} P_k^{\textrm{user}}(p_k^{\textrm{tx},(q)}) \ge \eta^{\textrm{epi},(q,\star)} \ge 0$ ($\forall k \in \mathcal{K}$). Dividing by $P_k^{\textrm{user}}(p_k^{\textrm{tx},(q)}) > 0$ and taking $\min_{k \in \mathcal{K}}$ gives
\begin{equation}\label{eq:dink_monotone_final}
    \lambda^{\textrm{EE},(q)} \ge \lambda^{\textrm{EE},(q-1)} + \frac{\eta^{\textrm{epi},(q,\star)}}{\max_{k \in \mathcal{K}} P_k^{\textrm{user}}\!\left(p_k^{\textrm{tx},(q)}\right)} \ge \lambda^{\textrm{EE},(q-1)}.
\end{equation}
Since $\mathcal{F}$ is compact, $P_k^{\textrm{user}}(p_k^{\textrm{tx}}) \ge P^{\textrm{RF}} + \frac{1}{K}(P^{\textrm{SFIM}} + P^{\textrm{static}}) > 0$, and $R_k^{\textrm{user}}$ is bounded above on $\mathcal{F}$, the sequence $\{\lambda^{\textrm{EE},(q)}\}$ is bounded above and therefore converges to a finite limit $\lambda^{\textrm{EE},\star}$ (with $\eta^{\textrm{epi},(q,\star)} \to 0$ by \eqref{eq:dink_monotone_final}).
\end{proof}

\begin{remark}[Stationarity Property]\label{rem:stationarity}
Because surrogates \eqref{eq:rate_lb_pow}, \eqref{eq:phase_minorizer}, and \eqref{eq:morph_surrogate} are globally tight with matching first-order gradients at every iterate, block successive upper-bound minimization and SCA theory imply that as $\epsilon_{\textrm{in}}, \epsilon_{\textrm{BCD}}, \epsilon_{\textrm{Dink}} \to 0$, every limit point of Algorithm~\ref{alg:overall} satisfies the Karush--Kuhn--Tucker conditions of $\mathcal{P}_2(\lambda^{\textrm{EE},\star})$ with $\eta^{\textrm{epi},\star} = 0$, giving a stationary point of $\mathcal{P}_1$ under standard constraint qualification.
\end{remark}

We now evaluate the worst-case arithmetic complexity in terms of $K$, $L$, $M$ ($M \ge K$), interior-point accuracy $\epsilon_{\textrm{cvx}} > 0$, outer and BCD iteration counts $I_{\textrm{Dink}}$ and $I_{\textrm{BCD}}$, and inner block iteration counts $I_{\textrm{SCA}}^{\textrm{pow}}$, $I_{\textrm{MM}}^{\textrm{ph}}$, and $I_{\textrm{SCA}}^{\textrm{mo}}$ (including backtracking). In each BCD pass, Block~1 computes $\{a_{k,i}, c_{k,i}\}$ in $\mathcal{O}(K^2 M^2)$ operations ($\mathcal{O}(K^2 M)$ under isotropic error $\mathbf{C}_k^{\textrm{tot}} = \sigma_{k,\textrm{tot}}^2 \mathbf{I}_M$) and solves \eqref{eq:block1_convex} ($K+1$ variables, $\mathcal{O}(K)$ cones and inequalities) in $\mathcal{O}(K^{3.5}\log(1/\epsilon_{\textrm{cvx}}))$ per step, for a total of $\mathcal{O}(K^2 M^2 + I_{\textrm{SCA}}^{\textrm{pow}} K^{3.5}\log(1/\epsilon_{\textrm{cvx}}))$. In Block~2, forming $\mathbf{A}^l, \mathbf{B}^l$, $\{\mathbf{S}_k^l\}$ via \eqref{eq:S_kl}, and $\lambda_{\max}(\mathbf{S}_k^l)$ takes $\mathcal{O}(K M^3)$ per layer. Solving the single-SOC conic program \eqref{eq:block2_convex} ($M+K+2$ variables, $K$ exponential cones, $2K$ linear inequalities, and one $(M+2)$-dimensional rotated SOC, with barrier parameter $\mathcal{O}(K)$) costs $\mathcal{O}(\sqrt{K}(M+K)^3 \log(1/\epsilon_{\textrm{cvx}}))$ per step, avoiding SDR's $\mathcal{O}(M^{4.5}\log(1/\epsilon_{\textrm{cvx}}))$ scaling. This gives $\mathcal{O}(L[K M^3 + I_{\textrm{MM}}^{\textrm{ph}}\sqrt{K}(M+K)^3 \log(1/\epsilon_{\textrm{cvx}})])$ for Block~2. In Block~3, each step computes gradients \eqref{eq:dw_dz}--\eqref{eq:grad_sinr_z} in $\mathcal{O}(K^2 M^2)$ ($\mathcal{O}(K M^2)$ for isotropic errors) and solves \eqref{eq:block3_convex} ($M+K+2$ variables, $K$ exponential cones, one rotated SOC, and $2M+2K$ linear constraints, with barrier parameter $\mathcal{O}(M+K)$) in $\mathcal{O}((M+K)^{3.5}\log(1/\epsilon_{\textrm{cvx}}))$, totaling $\mathcal{O}(I_{\textrm{SCA}}^{\textrm{mo}}[K^2 M^2 + (M+K)^{3.5}\log(1/\epsilon_{\textrm{cvx}})])$. Combining all blocks over the outer and inner loops yields
\begin{align}
    &\mathcal{C}_{\textrm{Total}}^{\textrm{off}} = \mathcal{O}\Bigg( I_{\textrm{Dink}} I_{\textrm{BCD}} \bigg[ L K M^3 + I_{\textrm{SCA}}^{\textrm{mo}} K^2 M^2 \nonumber\\
    &\quad + \Big( I_{\textrm{SCA}}^{\textrm{pow}} K^{3.5} + L I_{\textrm{MM}}^{\textrm{ph}} \sqrt{K} (M+K)^3 \nonumber\\
    &\qquad + I_{\textrm{SCA}}^{\textrm{mo}} (M+K)^{3.5} \Big) \log\!\left(\frac{1}{\epsilon_{\textrm{cvx}}}\right) \bigg] \Bigg). \label{eq:overall_complexity}
\end{align}
Although Algorithm~\ref{alg:overall} runs in polynomial time and avoids both exponential grid search and $\mathcal{O}(M^{4.5})$ matrix-lifted SDR, its nested $\mathcal{O}(L M^3)$ and $\mathcal{O}(M^{3.5})$ conic solves are still too heavy for millisecond-scale execution on a LEO satellite processor. We therefore run Algorithm~\ref{alg:overall} offline at ground gateways to generate training data for the lightweight online learning policy introduced next.

\section{Solution Approach: Online Phase}
\label{sec:DRL}

Although the offline GD--BCD solver in Algorithm~\ref{alg:overall} guarantees monotonic convergence and strong MM-EE performance, its nested conic solves scale as $\mathcal{O}(I_{\textrm{Dink}} I_{\textrm{BCD}} L K M^3)$ and $\mathcal{O}(I_{\textrm{Dink}} I_{\textrm{BCD}} I_{\textrm{SCA}}^{\textrm{mo}} (M+K)^{3.5}\log(1/\epsilon_{\textrm{cvx}}))$ in \eqref{eq:overall_complexity}. This makes millisecond-scale execution impractical onboard a power- and processor-limited LEO satellite over fast-changing coherence blocks. Conversely, training a model-free DRL agent from scratch through trial and error suffers from poor sample efficiency, unstable constraint violations, and weak generalization across new orbital elevation tracks, rain fades, and Doppler regimes.

To solve both problems, we design an expert-guided Meta-SD3 framework. Algorithm~\ref{alg:overall} runs offline at ground gateways across a wide range of LEO orbital and channel conditions to produce an expert supervision dataset. Compared to on-policy methods such as proximal policy optimization (which discard past trajectories after each update) or standard off-policy algorithms such as DDPG~\cite{DDPG} and twin delayed deep deterministic policy gradient (TD3)~\cite{TD3} (which suffer from overestimation and underestimation value biases, respectively, in high-dimensional continuous spaces), off-policy SD3~\cite{SD3} uses expert transitions directly together with twin actor--critic networks and a Boltzmann softmax Bellman operator. This balances bias and variance across the coupled $(K+(L+1)M)$-dimensional SFIM action space. Combined with bi-level meta-learning, the trained policy adapts rapidly to unseen LEO passes and runs onboard in real time via simple forward passes.

\subsection{MDP Reformulation Across a LEO Visibility Pass}
\label{subsec:mdp_formulation}
While $\mathcal{P}_1$ in \eqref{eq:opt_problem} optimizes short-term MM-EE within one quasi-static coherence block, a LEO satellite moves continuously across its visibility window over $T^{\textrm{win}}$ consecutive coherence blocks, indexed by $t \in \mathcal{T}^{\textrm{win}} \triangleq \{1, 2, \dots, T^{\textrm{win}}\}$. Along a pass, satellite motion produces smooth, correlated changes in slant ranges $d_k^{\textrm{SAT}}[t]$, AoDs $(\vartheta_k^{\textrm{el}}[t], \varphi_k^{\textrm{az}}[t])$, residual Doppler shifts $f_k^{\textrm{Dop}}[t]$, aging correlations $\rho_k^{\textrm{age}}[t]$, and outdated nominal channel estimates $\hat{\mathbf{h}}_k^{\textrm{nom}}[t]$. We model sequential resource allocation across a pass as a finite-horizon MDP $\langle \mathcal{S}^{\textrm{RL}}, \mathcal{A}^{\textrm{RL}}, \mathrm{Rew}^{\textrm{RL}}, \gamma^{\textrm{RL}} \rangle$, where $\mathcal{S}^{\textrm{RL}}$ is the state space, $\mathcal{A}^{\textrm{RL}}$ is the continuous action space, $\mathrm{Rew}^{\textrm{RL}}$ is the immediate reward, and $\gamma^{\textrm{RL}} \in [0, 1)$ is the discount factor.

\subsubsection{System State}
At coherence block $t \in \mathcal{T}^{\textrm{win}}$ (starting from nominal settings $(\mathbf{p}^{\textrm{tx}}[0], \boldsymbol{\Theta}[0], \mathbf{z}^L[0])$), the satellite observes the real-valued state vector $\mathbf{s}^{\textrm{RL}}[t] \in \mathcal{S}^{\textrm{RL}} \subset \mathbb{R}^{d_{\textrm{st}}}$. This vector collects the outdated nominal CSI estimates, ephemeris-predicted link geometry, composite CSI-error statistics, QoS requirements, previous-block performance and actions, and normalized pass progress:
\begin{align}
    \mathbf{s}^{\textrm{RL}}[t] &= \Big\{ \big\{\Re(\hat{\mathbf{h}}_k^{\textrm{nom}}[t]),\, \Im(\hat{\mathbf{h}}_k^{\textrm{nom}}[t]),\, \vartheta_k^{\textrm{el}}[t],\, \varphi_k^{\textrm{az}}[t], \nonumber\\
    &\quad \rho_k^{\textrm{age}}[t],\, \bar{\sigma}_{k,\textrm{tot}}^2[t],\, R_k^{\min},\, \gamma_k^{\textrm{eff}}[t-1],\, \mathrm{EE}_k^{\textrm{user}}[t-1]\big\}_{k \in \mathcal{K}}, \nonumber\\
    &\quad \mathbf{p}^{\textrm{tx}}[t-1],\, \boldsymbol{\Theta}[t-1],\, \mathbf{z}^L[t-1],\, \frac{t}{T^{\textrm{win}}} \Big\}, \label{eq:mdp_state}
\end{align}
where $\bar{\sigma}_{k,\textrm{tot}}^2[t] \triangleq \frac{1}{M}\mathrm{tr}(\mathbf{C}_k^{\textrm{tot}}[t])$ gives the average per-element composite CSI error power (matching $\sigma_{k,\textrm{tot}}^2[t]$ in \eqref{eq:iso_error_var} under isotropic errors). The total state dimension is $d_{\textrm{st}} = (2K + L + 1)M + 8K + 1$. Before feeding \eqref{eq:mdp_state} into the neural networks, we normalize the channel vectors and power-related features against the noise floor $\sigma_{k,\textrm{noise}}$ and reference scales $(P^{\max}, B^{\textrm{sys}})$ to avoid numerical scaling issues from large satellite path losses.

\subsubsection{System Action}
The continuous action at coherence block $t$ directly specifies the transmit power vector, multi-layer SFIM phases, and terminal-layer morphing profile of $\mathcal{P}_1$:
\begin{equation}\label{eq:mdp_action}
    \mathbf{a}^{\textrm{RL}}[t] = \left\{ \mathbf{p}^{\textrm{tx}}[t],\, \boldsymbol{\Theta}[t],\, \mathbf{z}^L[t] \right\} \in \mathcal{A}^{\textrm{RL}} \subset \mathbb{R}^{d_{\textrm{act}}},
\end{equation}
which has compact dimension $d_{\textrm{act}} = K + (L+1)M$ and avoids the large complex precoding matrices needed by fully-digital arrays. To guarantee hardware bounds directly without relaxation loss, raw actor outputs $\mathbf{o}[t] = [\mathbf{o}^{\textrm{pow}}[t];\, \mathbf{o}^{\textrm{ph}}[t];\, \mathbf{o}^{\textrm{mo}}[t]] \in (-1, 1)^{d_{\textrm{act}}}$ from $\tanh$ activations are mapped affinely as
\begin{align}
    p_k^{\textrm{tx}}[t] &= \frac{P^{\max}}{2}\left(o_k^{\textrm{pow}}[t] + 1\right), \quad \forall k \in \mathcal{K}, \label{eq:action_mapping} \\
    \theta_m^l[t] &= \pi \left(o_{l,m}^{\textrm{ph}}[t] + 1\right),\quad \phi_m^l[t] = e^{j\theta_m^l[t]}, \quad \forall l \in \mathcal{L},\; m \in \mathcal{M}, \\
    z_m^L[t] &= z_{\textrm{nom}}^L + z^{\max} o_m^{\textrm{mo}}[t], \quad \forall m \in \mathcal{M}.
\end{align}
This mapping enforces $\mathrm{C}_2$ ($p_k^{\textrm{tx}}[t] \ge 0$), $\mathrm{C}_4$ ($|\phi_m^l[t]| = 1$), and $\mathrm{C}_5$ ($z_m^L[t] \in [z_{\textrm{nom}}^L - z^{\max}, z_{\textrm{nom}}^L + z^{\max}]$) automatically at every step. Mapping each $p_k^{\textrm{tx}}[t]$ independently on $[0, P^{\max}]$, instead of using a simplex softmax layer, is important for MM-EE optimization because the best operating point under imperfect and aged CSI often uses strictly less than the full power budget ($\sum_{k=1}^{K} p_k^{\textrm{tx}}[t] < P^{\max}$) to avoid interference-limited energy waste.

\subsubsection{Reward Function and Offline Expert Dataset}
Since \eqref{eq:action_mapping} already enforces $\mathrm{C}_2$, $\mathrm{C}_4$, and $\mathrm{C}_5$, the immediate reward maximizes the MM-EE objective in \eqref{eq:obj_p1} while penalizing any violations of the remaining coupled constraints $\mathcal{J}_{\textrm{pen}} \triangleq \{\mathrm{C}_1, \mathrm{C}_3\}$:
\begin{align}
    &\mathrm{Rew}^{\textrm{RL}}\!\left(\mathbf{s}^{\textrm{RL}}[t], \mathbf{a}^{\textrm{RL}}[t]\right) \nonumber\\
    &\quad = \eta^{\textrm{scale}} \min_{k \in \mathcal{K}} \mathrm{EE}_k^{\textrm{user}}\!\left(\mathbf{p}^{\textrm{tx}}[t], \boldsymbol{\Phi}[t], \mathbf{z}^L[t]\right) \nonumber\\
    &\qquad - \kappa_{\textrm{C}_1}^{\textrm{RL}} \left[\sum_{k=1}^{K} p_k^{\textrm{tx}}[t] - P^{\max}\right]^+ \nonumber\\
    &\qquad - \sum_{k=1}^{K} \kappa_{\textrm{C}_3,k}^{\textrm{RL}} \left[R_k^{\min} - R_k^{\textrm{user}}\!\left(\mathbf{p}^{\textrm{tx}}[t], \boldsymbol{\Phi}[t], \mathbf{z}^L[t]\right)\right]^+, \label{eq:mdp_reward}
\end{align}
where $[x]^+ \triangleq \max\{0, x\}$, $\eta^{\textrm{scale}} > 0$ scales energy efficiency into a convenient range (e.g., $\text{Mbits/J}$), and $\kappa_{\textrm{C}_1}^{\textrm{RL}}, \kappa_{\textrm{C}_3,k}^{\textrm{RL}} > 0$ weight the power-budget and QoS penalties. During online deployment, if a raw output briefly exceeds $\mathrm{C}_1$, an exact proportional projection $\mathbf{p}^{\textrm{tx}}[t] \gets P^{\max}\mathbf{p}^{\textrm{tx}}[t]/\sum_{k=1}^{K} p_k^{\textrm{tx}}[t]$ acts as a hard hardware safeguard.

To build supervision data for meta-training, we solve $\mathcal{P}_1$ offline with Algorithm~\ref{alg:overall} over a diverse set of LEO tasks $u \in \mathcal{U}^{\textrm{task}}$ covering different orbital elevation tracks, Shadowed-Rician fading parameters, atmospheric attenuation levels $\zeta_k^{\textrm{atm}}$, Doppler/aging profiles $\rho_k^{\textrm{age}}$, and estimation error variances $\delta_k^{\textrm{est}}$. This yields the expert dataset
\begin{equation}\label{eq:expert_dataset}
    \mathcal{D}^{\textrm{exp}} = \bigcup_{u \in \mathcal{U}^{\textrm{task}}} \mathcal{D}^{(u)},
\end{equation}
where each task trajectory $\mathcal{D}^{(u)} \triangleq \big\{\big(\mathbf{s}^{\textrm{RL},(u)}[t], \mathbf{a}^{\textrm{RL},(u),\star}[t], r^{(u),\star}[t], \mathbf{s}^{\textrm{RL},(u)}[t+1]\big)\big\}_{t \in \mathcal{T}^{\textrm{win}}}$ stores the GD--BCD expert actions $\mathbf{a}^{\textrm{RL},(u),\star}[t]$ and rewards $r^{(u),\star}[t] \triangleq \mathrm{Rew}^{\textrm{RL}}(\mathbf{s}^{\textrm{RL},(u)}[t], \mathbf{a}^{\textrm{RL},(u),\star}[t])$.

\subsection{Softmax Deep Double Deterministic Policy Gradients (SD3)}
\label{subsec:sd3_algo}
To solve this high-dimensional continuous-control MDP efficiently, we adopt SD3~\cite{SD3}, an off-policy actor--critic method with \emph{two} deterministic actor networks $\boldsymbol{\mu}_b^{\textrm{SD3}}(\mathbf{s}^{\textrm{RL}}; \boldsymbol{\omega}_b^{\textrm{act}})$ and \emph{two} twin critic networks $Q_b^{\textrm{SD3}}(\mathbf{s}^{\textrm{RL}}, \mathbf{a}^{\textrm{RL}}; \boldsymbol{\nu}_b^{\textrm{crt}})$ ($b \in \{1, 2\}$), paired with target networks parameterized by $\tilde{\boldsymbol{\omega}}_b^{\textrm{act}}$ and $\tilde{\boldsymbol{\nu}}_b^{\textrm{crt}}$. Let $\boldsymbol{\Upsilon}^{\textrm{SD3}} \triangleq \{\boldsymbol{\omega}_1^{\textrm{act}}, \boldsymbol{\omega}_2^{\textrm{act}}, \boldsymbol{\nu}_1^{\textrm{crt}}, \boldsymbol{\nu}_2^{\textrm{crt}}\}$ collect all online trainable parameters.

Unlike TD3, whose single clipped minimum target can cause strong underestimation bias and slow down learning over multimodal SFIM phase and morphing spaces, SD3 applies a \emph{Boltzmann softmax operator} over perturbed target actions evaluated by the clipped twin target critics. Given a transition $(\mathbf{s}, \mathbf{a}, r, \mathbf{s}')$ from a replay buffer $\mathcal{B}$, for each branch $b \in \{1, 2\}$, we draw $N^{\textrm{sm}}$ clipped Gaussian perturbations $\boldsymbol{\epsilon}_m^{\textrm{sm}} \sim \mathrm{clip}(\mathcal{N}(\mathbf{0}, \sigma_{\textrm{sm}}^2 \mathbf{I}_{d_{\textrm{act}}}), -c^{\textrm{sm}}, c^{\textrm{sm}})$ ($m = 1, \dots, N^{\textrm{sm}}$) with density $p^{\textrm{sm}}(\boldsymbol{\epsilon}_m^{\textrm{sm}})$ in the normalized action space $[-1, 1]^{d_{\textrm{act}}}$ (rescaled to $\mathcal{A}^{\textrm{RL}}$ via \eqref{eq:action_mapping}), and form the candidate next-state actions around target actor $b$:
\begin{align}
    \mathbf{a}'_{b,m} &= \mathrm{proj}_{\mathcal{A}^{\textrm{RL}}}\!\left(\boldsymbol{\mu}_b^{\textrm{SD3}}\!\left(\mathbf{s}'; \tilde{\boldsymbol{\omega}}_b^{\textrm{act}}\right) + \boldsymbol{\epsilon}_m^{\textrm{sm}}\right), \nonumber\\
    &\qquad\qquad\qquad\qquad\qquad m = 1, \dots, N^{\textrm{sm}}, \label{eq:sd3_perturbed_act}
\end{align}
where $\mathrm{proj}_{\mathcal{A}^{\textrm{RL}}}(\cdot)$ wraps phases onto $[0, 2\pi)$ and clips power and morphing entries to their box limits. Evaluating each candidate with the clipped double target critic $\hat{Q}(\mathbf{s}', \mathbf{a}') \triangleq \min_{b' \in \{1, 2\}} Q_{b'}^{\textrm{SD3}}(\mathbf{s}', \mathbf{a}'; \tilde{\boldsymbol{\nu}}_{b'}^{\textrm{crt}})$ and applying importance-weighted Boltzmann softmax smoothing with inverse temperature $\beta^{\textrm{sm}} > 0$ yields the normalized weights
\begin{equation}\label{eq:sd3_softmax_weights}
    \bar{w}_{b,m}^{\textrm{sm}} = \frac{\exp(\beta^{\textrm{sm}} \hat{Q}(\mathbf{s}', \mathbf{a}'_{b,m})) / p^{\textrm{sm}}(\boldsymbol{\epsilon}_m^{\textrm{sm}})}{\displaystyle\sum_{m'=1}^{N^{\textrm{sm}}} \exp(\beta^{\textrm{sm}} \hat{Q}(\mathbf{s}', \mathbf{a}'_{b,m'})) / p^{\textrm{sm}}(\boldsymbol{\epsilon}_{m'}^{\textrm{sm}})},
\end{equation}
and the SD3 Bellman target for critic $b \in \{1, 2\}$:
\begin{equation}\label{eq:sd3_target}
    y_b^{\textrm{tar}}\!\left(r, \mathbf{s}'\right) = r + \gamma^{\textrm{RL}} \left(1 - \mathbb{I}_{\textrm{term}}\right) \sum_{m=1}^{N^{\textrm{sm}}} \bar{w}_{b,m}^{\textrm{sm}}\, \hat{Q}\!\left(\mathbf{s}', \mathbf{a}'_{b,m}\right),
\end{equation}
where $\mathbb{I}_{\textrm{term}} \in \{0, 1\}$ marks the final block ($t = T^{\textrm{win}}$) of the pass. Adjusting $\beta^{\textrm{sm}} > 0$ moves \eqref{eq:sd3_target} smoothly between conservative averaging ($\beta^{\textrm{sm}} \to 0$) and optimistic maximization ($\beta^{\textrm{sm}} \to \infty$), offsetting TD3's underestimation bias while keeping double Q-learning's protection against overestimation.

Over a mini-batch $\mathcal{B}$, critic $b \in \{1, 2\}$ minimizes the mean-squared Bellman error
\begin{align}
    &\mathcal{L}_{\textrm{crt},b}^{\textrm{SD3}}\!\left(\boldsymbol{\nu}_b^{\textrm{crt}}; \mathcal{B}\right) \nonumber\\
    &\quad = \frac{1}{|\mathcal{B}|} \sum_{(\mathbf{s}, \mathbf{a}, r, \mathbf{s}') \in \mathcal{B}} \left( Q_b^{\textrm{SD3}}\!\left(\mathbf{s}, \mathbf{a}; \boldsymbol{\nu}_b^{\textrm{crt}}\right) - y_b^{\textrm{tar}}\!\left(r, \mathbf{s}'\right) \right)^2, \label{eq:sd3_critic_loss}
\end{align}
while actor $b \in \{1, 2\}$ minimizes the deterministic policy gradient loss under its paired critic $Q_b^{\textrm{SD3}}$:
\begin{align}
    &\mathcal{L}_{\textrm{act},b}^{\textrm{SD3}}\!\left(\boldsymbol{\omega}_b^{\textrm{act}}, \boldsymbol{\nu}_b^{\textrm{crt}}; \mathcal{B}\right) \nonumber\\
    &\quad = -\frac{1}{|\mathcal{B}|} \sum_{\mathbf{s} \in \mathcal{B}} Q_b^{\textrm{SD3}}\!\left(\mathbf{s}, \boldsymbol{\mu}_b^{\textrm{SD3}}\!\left(\mathbf{s}; \boldsymbol{\omega}_b^{\textrm{act}}\right); \boldsymbol{\nu}_b^{\textrm{crt}}\right). \label{eq:sd3_actor_loss}
\end{align}
Target weights are updated via Polyak averaging with rate $\tau^{\textrm{soft}} \in (0, 1)$:
\begin{align}\label{eq:sd3_soft_update}
    \tilde{\boldsymbol{\omega}}_b^{\textrm{act}} &\gets \tau^{\textrm{soft}} \boldsymbol{\omega}_b^{\textrm{act}} + \left(1 - \tau^{\textrm{soft}}\right) \tilde{\boldsymbol{\omega}}_b^{\textrm{act}}, \nonumber\\
    \tilde{\boldsymbol{\nu}}_b^{\textrm{crt}} &\gets \tau^{\textrm{soft}} \boldsymbol{\nu}_b^{\textrm{crt}} + \left(1 - \tau^{\textrm{soft}}\right) \tilde{\boldsymbol{\nu}}_b^{\textrm{crt}}, \quad b \in \{1, 2\}.
\end{align}

\subsection{Expert-Guided Meta-Learning: Meta-Training and Onboard Meta-Adaptation}
\label{subsec:meta_learning}
Because LEO channel conditions vary continually from pass to pass in elevation geometry, rain fade, Doppler aging, and user placement, we place SD3 inside a model-agnostic meta-learning (MAML) bi-level training structure with offline \emph{meta-training} at ground gateways and fast online \emph{meta-adaptation} onboard the satellite.

\subsubsection{Offline Meta-Training with Behavioral Cloning Guidance}
During meta-training, we learn initial meta-parameters $\boldsymbol{\Upsilon}^{\textrm{SD3}}$ that can adapt to any new LEO task $u \in \mathcal{U}^{\textrm{task}}$ in a few gradient updates. Each task $u \in \mathcal{U}^{\textrm{task}}$ maintains an off-policy replay buffer $\mathcal{B}^{\textrm{trn},(u)}$ (initialized with expert transitions from $\mathcal{D}^{(u)}$ and expanded through exploration rollouts) along with an expert mini-batch $\mathcal{D}^{\textrm{trn},(u)} \subset \mathcal{D}^{(u)}$. To speed up actor training and retain the structure of GD--BCD solutions, we define the phase-wrapped, scale-normalized behavioral cloning (BC) loss for actor $b \in \{1, 2\}$:
\begin{align}
    &\mathcal{L}_{\textrm{BC},b}^{(u)}\!\left(\boldsymbol{\omega}_b^{\textrm{act}}; \mathcal{D}^{\textrm{trn},(u)}\right) = \frac{1}{\left|\mathcal{D}^{\textrm{trn},(u)}\right|} \sum_{(\mathbf{s}, \mathbf{a}^\star) \in \mathcal{D}^{\textrm{trn},(u)}} \Big( \nonumber\\
    &\quad \big(\boldsymbol{\mu}_b^{\textrm{SD3}}(\mathbf{s}; \boldsymbol{\omega}_b^{\textrm{act}}) \ominus \mathbf{a}^\star\big)^{\mathsf{T}} \boldsymbol{\Xi} \big(\boldsymbol{\mu}_b^{\textrm{SD3}}(\mathbf{s}; \boldsymbol{\omega}_b^{\textrm{act}}) \ominus \mathbf{a}^\star\big) \Big), \label{eq:bc_loss}
\end{align}
where $\boldsymbol{\Xi} \succ \mathbf{0}$ is a diagonal scaling matrix balancing power, phase, and morphing ranges, and $\ominus$ denotes Euclidean subtraction for $(\mathbf{p}^{\textrm{tx}}, \mathbf{z}^L)$ and circular angular difference wrapped onto $[-\pi, \pi]$ for the periodic SFIM phases $\boldsymbol{\Theta}$.

In the \emph{inner loop}, task-specific parameters $(\bar{\boldsymbol{\nu}}_b^{\textrm{crt},(u)}, \bar{\boldsymbol{\omega}}_b^{\textrm{act},(u)})$ for each $b \in \{1, 2\}$ and $u \in \mathcal{U}^{\textrm{task}}$ are updated with inner learning rate $\alpha^{\textrm{ILR}} > 0$ as
\begin{align}
    \bar{\boldsymbol{\nu}}_b^{\textrm{crt},(u)} &= \boldsymbol{\nu}_b^{\textrm{crt}} - \alpha^{\textrm{ILR}} \nabla_{\boldsymbol{\nu}_b^{\textrm{crt}}} \mathcal{L}_{\textrm{crt},b}^{\textrm{SD3}}\!\left(\boldsymbol{\nu}_b^{\textrm{crt}}; \mathcal{B}^{\textrm{trn},(u)}\right), \label{eq:meta_inner_crt} \\
    \bar{\boldsymbol{\omega}}_b^{\textrm{act},(u)} &= \boldsymbol{\omega}_b^{\textrm{act}} - \alpha^{\textrm{ILR}} \nabla_{\boldsymbol{\omega}_b^{\textrm{act}}} \Big( \mathcal{L}_{\textrm{act},b}^{\textrm{SD3}}\!\left(\boldsymbol{\omega}_b^{\textrm{act}}, \bar{\boldsymbol{\nu}}_b^{\textrm{crt},(u)}; \mathcal{B}^{\textrm{trn},(u)}\right) \nonumber\\
    &\qquad\quad + \omega^{\textrm{BC}} \mathcal{L}_{\textrm{BC},b}^{(u)}\!\left(\boldsymbol{\omega}_b^{\textrm{act}}; \mathcal{D}^{\textrm{trn},(u)}\right) \Big), \label{eq:meta_inner_act}
\end{align}
where $\omega^{\textrm{BC}} > 0$ controls the weight of the BC term relative to the Q-value gradient. In the \emph{outer loop}, the shared meta-parameters are updated with outer learning rate $\alpha^{\textrm{OLR}} > 0$ by minimizing post-adaptation losses on disjoint validation batches $\mathcal{B}^{\textrm{val},(u)}$ and $\mathcal{D}^{\textrm{val},(u)}$ across all tasks $u \in \mathcal{U}^{\textrm{task}}$ (using a first-order MAML update to avoid Hessian-vector products):
\begin{align}
    \boldsymbol{\nu}_b^{\textrm{crt}} &\gets \boldsymbol{\nu}_b^{\textrm{crt}} - \alpha^{\textrm{OLR}} \nabla_{\boldsymbol{\nu}_b^{\textrm{crt}}} \sum_{u \in \mathcal{U}^{\textrm{task}}} \mathcal{L}_{\textrm{crt},b}^{\textrm{SD3}}\!\left(\bar{\boldsymbol{\nu}}_b^{\textrm{crt},(u)}; \mathcal{B}^{\textrm{val},(u)}\right), \label{eq:meta_outer_crt} \\
    \boldsymbol{\omega}_b^{\textrm{act}} &\gets \boldsymbol{\omega}_b^{\textrm{act}} - \alpha^{\textrm{OLR}} \nabla_{\boldsymbol{\omega}_b^{\textrm{act}}} \sum_{u \in \mathcal{U}^{\textrm{task}}} \Big( \nonumber\\
    &\quad \mathcal{L}_{\textrm{act},b}^{\textrm{SD3}}\!\left(\bar{\boldsymbol{\omega}}_b^{\textrm{act},(u)}, \bar{\boldsymbol{\nu}}_b^{\textrm{crt},(u)}; \mathcal{B}^{\textrm{val},(u)}\right) \nonumber\\
    &\quad + \omega^{\textrm{BC}} \mathcal{L}_{\textrm{BC},b}^{(u)}\!\left(\bar{\boldsymbol{\omega}}_b^{\textrm{act},(u)}; \mathcal{D}^{\textrm{val},(u)}\right) \Big), \label{eq:meta_outer_act}
\end{align}
followed by the soft target update \eqref{eq:sd3_soft_update} for $b \in \{1, 2\}$.

\subsubsection{Online Meta-Adaptation and Real-Time Execution}
When deployed onboard on an unseen orbital pass or propagation regime $u' \in \mathcal{U}^{\textrm{ada}}$, where offline GD--BCD labels are unavailable, the satellite loads the ground-trained meta-parameters as $\boldsymbol{\Lambda}_b^{\textrm{act}} \gets \boldsymbol{\omega}_b^{\textrm{act}}$ and $\boldsymbol{\Pi}_b^{\textrm{crt}} \gets \boldsymbol{\nu}_b^{\textrm{crt}}$ (with target copies $\tilde{\boldsymbol{\Lambda}}_b^{\textrm{act}} \gets \tilde{\boldsymbol{\omega}}_b^{\textrm{act}}$ and $\tilde{\boldsymbol{\Pi}}_b^{\textrm{crt}} \gets \tilde{\boldsymbol{\nu}}_b^{\textrm{crt}}$). Using a small buffer $\mathcal{B}^{\textrm{ada}}$ of live interactions, the agent performs $E^{\textrm{ada}}$ pure-DRL fine-tuning steps with step sizes $\alpha_1^{\textrm{ada}}, \alpha_2^{\textrm{ada}} > 0$ ($b \in \{1, 2\}$):
\begin{align}
    \boldsymbol{\Pi}_b^{\textrm{crt}} &\gets \boldsymbol{\Pi}_b^{\textrm{crt}} - \alpha_2^{\textrm{ada}} \nabla_{\boldsymbol{\Pi}_b^{\textrm{crt}}} \mathcal{L}_{\textrm{crt},b}^{\textrm{SD3}}\!\left(\boldsymbol{\Pi}_b^{\textrm{crt}}; \mathcal{B}^{\textrm{ada}}\right), \label{eq:meta_adapt_crt} \\
    \boldsymbol{\Lambda}_b^{\textrm{act}} &\gets \boldsymbol{\Lambda}_b^{\textrm{act}} - \alpha_1^{\textrm{ada}} \nabla_{\boldsymbol{\Lambda}_b^{\textrm{act}}} \mathcal{L}_{\textrm{act},b}^{\textrm{SD3}}\!\left(\boldsymbol{\Lambda}_b^{\textrm{act}}, \boldsymbol{\Pi}_b^{\textrm{crt}}; \mathcal{B}^{\textrm{ada}}\right), \label{eq:meta_adapt_act}
\end{align}
along with Polyak updates of $(\tilde{\boldsymbol{\Lambda}}_b^{\textrm{act}}, \tilde{\boldsymbol{\Pi}}_b^{\textrm{crt}})$ via \eqref{eq:sd3_soft_update}.

During online execution at coherence block $t$, the satellite queries both adapted actors and picks the action with the higher conservative Q-value estimate:
\begin{align}
    &\hat{\mathbf{a}}^{\textrm{RL}}[t] = \arg\max_{\substack{\mathbf{a} \in \{\boldsymbol{\mu}_1^{\textrm{SD3}}(\mathbf{s}^{\textrm{RL}}[t];\, \boldsymbol{\Lambda}_1^{\textrm{act}}), \\ \boldsymbol{\mu}_2^{\textrm{SD3}}(\mathbf{s}^{\textrm{RL}}[t];\, \boldsymbol{\Lambda}_2^{\textrm{act}})\}}} \nonumber\\
    &\qquad\qquad\quad \min_{b' \in \{1, 2\}} Q_{b'}^{\textrm{SD3}}\!\left(\mathbf{s}^{\textrm{RL}}[t], \mathbf{a}; \boldsymbol{\Pi}_{b'}^{\textrm{crt}}\right). \label{eq:sd3_exec}
\end{align}
This dual-actor selection helps avoid poor local optima in the multimodal SFIM action space with almost no extra runtime.

\subsection{Policy Validation}
\label{subsec:policy_validation}
To check approximation accuracy and constraint compliance over unseen LEO test passes ($f = 1, \dots, F^{\max}$), we compare the adapted Meta-SD3 action $\hat{\mathbf{a}}^{\textrm{RL}}[f] = \{\hat{\mathbf{p}}^{\textrm{tx}}[f], \hat{\boldsymbol{\Theta}}[f], \hat{\mathbf{z}}^L[f]\}$ from \eqref{eq:sd3_exec} with the offline GD--BCD reference $\mathbf{a}^{\textrm{RL},\star}[f]$ via the weighted mean squared error (WMSE):
\begin{align}
    \mathrm{WMSE}[f] &= \big(\hat{\mathbf{a}}^{\textrm{RL}}[f] \ominus \mathbf{a}^{\textrm{RL},\star}[f]\big)^{\mathsf{T}} \boldsymbol{\Xi} \nonumber\\
    &\quad \times \big(\hat{\mathbf{a}}^{\textrm{RL}}[f] \ominus \mathbf{a}^{\textrm{RL},\star}[f]\big). \label{eq:wmse_leo}
\end{align}
To verify all constraints $\mathrm{C}_1$--$\mathrm{C}_5$ of $\mathcal{P}_1$ in \eqref{eq:opt_problem} (where the $\mathrm{C}_2$, $\mathrm{C}_4$, and $\mathrm{C}_5$ terms are identically zero under \eqref{eq:action_mapping}), we compute the penalized episodic validation loss:
\begin{small}
\begin{align}
    \mathcal{L}_{\textrm{val}} &= \sum_{f=1}^{F^{\max}} \Bigg( \mathrm{WMSE}[f] + \lambda_{\textrm{C}_1}^{\textrm{DRL}} \left[\sum_{k=1}^{K} \hat{p}_k^{\textrm{tx}}[f] - P^{\max}\right]^+_{\raisebox{2pt}{$\scriptscriptstyle 2$}} \nonumber\\
    &\quad + \sum_{k=1}^{K} \lambda_{\textrm{C}_2,k}^{\textrm{DRL}} \left[-\hat{p}_k^{\textrm{tx}}[f]\right]^+_{\raisebox{2pt}{$\scriptscriptstyle 2$}} \nonumber\\
    &\quad + \sum_{k=1}^{K} \lambda_{\textrm{C}_3,k}^{\textrm{DRL}} \left[R_k^{\min} - \hat{R}_k^{\textrm{user}}[f]\right]^+_{\raisebox{2pt}{$\scriptscriptstyle 2$}} \nonumber\\
    &\quad + \sum_{l=1}^{L} \sum_{m=1}^{M} \lambda_{\textrm{C}_4,l,m}^{\textrm{DRL}} \left(\left|\hat{\phi}_m^l[f]\right| - 1\right)^2 \nonumber\\
    &\quad + \sum_{m=1}^{M} \Bigg( \lambda_{\textrm{C}_5,m}^{\textrm{DRL}} \left[\hat{z}_m^L[f] - \left(z_{\textrm{nom}}^L + z^{\max}\right)\right]^+_{\raisebox{2pt}{$\scriptscriptstyle 2$}} \nonumber\\
    &\qquad + {\lambda_{\textrm{C}_5,m}^{\textrm{DRL}}}' \left[\left(z_{\textrm{nom}}^L - z^{\max}\right) - \hat{z}_m^L[f]\right]^+_{\raisebox{2pt}{$\scriptscriptstyle 2$}} \Bigg) \Bigg), \label{eq:val_loss_leo}
\end{align}
\end{small}%
where $[x]^+_{\raisebox{1.5pt}{$\scriptscriptstyle 2$}} \triangleq (\max\{0, x\})^2$, $\hat{R}_k^{\textrm{user}}[f]$ is the rate achieved by $\hat{\mathbf{a}}^{\textrm{RL}}[f]$, $\hat{\phi}_m^l[f] = e^{j\hat{\theta}_m^l[f]}$, and $\lambda_{\textrm{C}_j}^{\textrm{DRL}} > 0$ are penalty weights. We also measure the relative MM-EE gap to the offline GD--BCD solver by
\begin{equation}\label{eq:delta_perf_leo}
    \Delta\mathrm{Perf} = \frac{\bar{\lambda}^{\textrm{EE}}_{\textrm{off}} - \bar{\lambda}^{\textrm{EE}}_{\textrm{Meta-SD3}}}{\bar{\lambda}^{\textrm{EE}}_{\textrm{off}}} \times 100\%,
\end{equation}
where $\bar{\lambda}^{\textrm{EE}}_{\textrm{off}}$ and $\bar{\lambda}^{\textrm{EE}}_{\textrm{Meta-SD3}}$ are the average minimum per-user energy efficiencies of Algorithm~\ref{alg:overall} and the adapted Meta-SD3 policy over the test horizon.

\subsection{Computational Complexity and Hybrid Workflow}
\label{subsec:online_complexity}
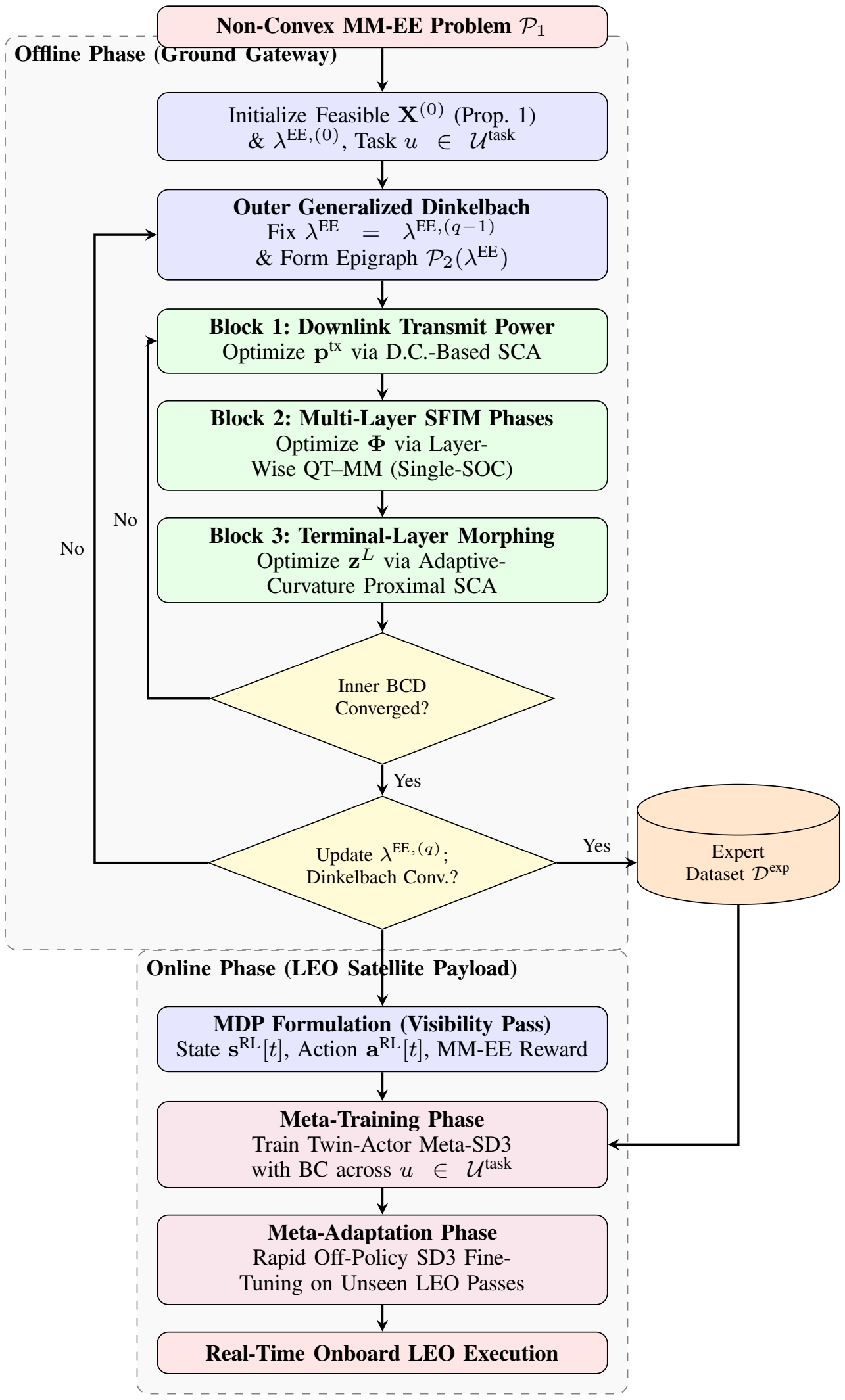
\begin{figure}[!t]
\centering
\resizebox{0.96\linewidth}{!}{%
\begin{tikzpicture}[
    node distance=0.42cm and 0.8cm,
    startstop/.style = {rectangle, rounded corners, minimum height=0.52cm, text centered, draw=black, fill=red!10, font=\footnotesize\bfseries, text width=5.4cm},
    process/.style = {rectangle, minimum height=0.52cm, text centered, draw=black, fill=blue!10, text width=5.4cm, rounded corners, font=\footnotesize},
    offlinebox/.style = {rectangle, minimum height=0.52cm, text centered, draw=black, fill=green!10, text width=5.4cm, rounded corners, font=\footnotesize},
    onlinebox/.style = {rectangle, minimum height=0.52cm, text centered, draw=black, fill=purple!10, text width=5.4cm, rounded corners, font=\footnotesize},
    database/.style = {cylinder, shape border rotate=90, aspect=0.25, draw, minimum height=0.95cm, text centered, fill=orange!20, text width=2.3cm, font=\scriptsize},
    decision/.style = {diamond, aspect=2.6, minimum height=0.5cm, text centered, draw=black, fill=yellow!20, text width=2.15cm, font=\scriptsize},
    arrow/.style = {thick,->,>=stealth},
    phasebg/.style = {rectangle, draw=gray, dashed, inner sep=7pt, rounded corners, fill=gray!5}
]

\node (prob) [startstop] {Non-Convex MM-EE Problem $\mathcal{P}_{1}$};

\node (init) [process, below=0.55cm of prob] {Initialize Feasible $\mathbf{X}^{(0)}$ (Prop.~\ref{prop:feasibility}) \& $\lambda^{\textrm{EE},(0)}$, Task $u \in \mathcal{U}^{\textrm{task}}$};
\node (dink) [process, below=0.35cm of init] {\textbf{Outer Generalized Dinkelbach}\\ Fix $\lambda^{\textrm{EE}} = \lambda^{\textrm{EE},(q-1)}$ \& Form Epigraph $\mathcal{P}_2(\lambda^{\textrm{EE}})$};
\node (block1) [offlinebox, below=0.35cm of dink] {\textbf{Block 1: Downlink Transmit Power}\\ Optimize $\mathbf{p}^{\textrm{tx}}$ via D.C.-Based SCA};
\node (block2) [offlinebox, below=0.33cm of block1] {\textbf{Block 2: Multi-Layer SFIM Phases}\\ Optimize $\boldsymbol{\Phi}$ via Layer-Wise QT--MM (Single-SOC)};
\node (block3) [offlinebox, below=0.33cm of block2] {\textbf{Block 3: Terminal-Layer Morphing}\\ Optimize $\mathbf{z}^L$ via Adaptive-Curvature Proximal SCA};
\node (conv_bcd) [decision, below=0.36cm of block3] {Inner BCD\\ Converged?};
\node (conv_dink) [decision, below=0.38cm of conv_bcd] {Update $\lambda^{\textrm{EE},(q)}$;\\ Dinkelbach Conv.?};
\node (dataset) [database, right=1.0cm of conv_dink] {Expert\\ Dataset $\mathcal{D}^{\textrm{exp}}$};

\coordinate (off_top) at ([yshift=0.45cm]init.north);
\coordinate (off_left) at ([xshift=-1.65cm]block1.west);
\begin{scope}[on background layer]
    \node (offline_bg) [phasebg, fit=(off_top) (off_left) (init) (dink) (block1) (block2) (block3) (conv_bcd) (conv_dink), label={[anchor=north west, font=\footnotesize\bfseries]north west:Offline Phase (Ground Gateway)}] {};
\end{scope}

\node (mdp) [process, below=0.95cm of conv_dink] {\textbf{MDP Formulation (Visibility Pass)}\\ State $\mathbf{s}^{\textrm{RL}}[t]$, Action $\mathbf{a}^{\textrm{RL}}[t]$, MM-EE Reward};
\node (metatrain) [onlinebox, below=0.36cm of mdp] {\textbf{Meta-Training Phase}\\ Train Twin-Actor Meta-SD3 with BC across $u \in \mathcal{U}^{\textrm{task}}$};
\node (metaadapt) [onlinebox, below=0.33cm of metatrain] {\textbf{Meta-Adaptation Phase}\\ Rapid Off-Policy SD3 Fine-Tuning on Unseen LEO Passes};
\node (onlineexec) [startstop, below=0.33cm of metaadapt] {\textbf{Real-Time Onboard LEO Execution}};

\coordinate (on_top) at ([yshift=0.45cm]mdp.north);
\begin{scope}[on background layer]
    \node (online_bg) [phasebg, fit=(on_top) (mdp) (metatrain) (metaadapt) (onlineexec), label={[anchor=north west, font=\footnotesize\bfseries]north west:Online Phase (LEO Satellite Payload)}] {};
\end{scope}

\draw [arrow] (prob) -- (init);
\draw [arrow] (init) -- (dink);
\draw [arrow] (dink) -- (block1);
\draw [arrow] (block1) -- (block2);
\draw [arrow] (block2) -- (block3);
\draw [arrow] (block3) -- (conv_bcd);
\draw [arrow] (conv_bcd) -- node[anchor=west, font=\scriptsize] {Yes} (conv_dink);

\draw [arrow] (conv_bcd.west) -- ++(-0.78,0) |- node[anchor=east, pos=0.25, font=\scriptsize] {No} (block1.west);

\draw [arrow] (conv_dink.west) -- ++(-1.42,0) |- node[anchor=east, pos=0.25, font=\scriptsize] {No} (dink.west);

\draw [arrow] (conv_dink.east) -- node[anchor=south, font=\scriptsize] {Yes} (dataset.west);
\draw [arrow] (dataset.south) |- (metatrain.east);
\draw [arrow] (conv_dink.south) -- (mdp.north);
\draw [arrow] (mdp) -- (metatrain);
\draw [arrow] (metatrain) -- (metaadapt);
\draw [arrow] (metaadapt) -- (onlineexec);

\end{tikzpicture}
}
\caption{Flowchart of the hybrid offline--online GD--BCD and Meta-SD3 framework for SFIM-enabled LEO satellite communications.}
\label{fig:flowchart_leo_sfim}
\end{figure}

Suppose each SD3 actor network has $L^{\textrm{act}}$ hidden layers with $n_\ell^{\textrm{act}}$ neurons in layer $\ell \in \{1, \dots, L^{\textrm{act}}\}$ ($n_0^{\textrm{act}} = d_{\textrm{st}}$ and $n_{L^{\textrm{act}}+1}^{\textrm{act}} = d_{\textrm{act}}$), giving $N_{\textrm{act}} = \sum_{\ell=0}^{L^{\textrm{act}}} n_\ell^{\textrm{act}} n_{\ell+1}^{\textrm{act}}$ trainable parameters, and each critic network has $L^{\textrm{crt}}$ hidden layers with $N_{\textrm{crt}} = \sum_{\ell=0}^{L^{\textrm{crt}}} n_\ell^{\textrm{crt}} n_{\ell+1}^{\textrm{crt}}$ parameters (input dimension $d_{\textrm{st}} + d_{\textrm{act}}$ and scalar output). During training, computing the Boltzmann softmax target \eqref{eq:sd3_target} over $N^{\textrm{sm}}$ action samples per transition takes $\mathcal{O}(N^{\textrm{sm}} N_{\textrm{crt}})$ operations, while twin actor--critic backpropagation adds $\mathcal{O}(N_{\textrm{act}} + N_{\textrm{crt}})$. Offline gateway \emph{meta-training} therefore scales as
\begin{align}
    \mathcal{C}_{\textrm{trn}}^{\textrm{Meta-SD3}} &= \mathcal{O}\Big( \left(N_{\textrm{act}} + N^{\textrm{sm}} N_{\textrm{crt}}\right) \nonumber\\
    &\qquad\quad \times B^{\textrm{trn}} E^{\textrm{trn}} T^{\textrm{win}} \left|\mathcal{U}^{\textrm{task}}\right| \Big), \label{eq:meta_train_comp}
\end{align}
where $B^{\textrm{trn}}$ is the mini-batch size and $E^{\textrm{trn}}$ is the number of training epochs. Similarly, fast \emph{meta-adaptation} over $|\mathcal{U}^{\textrm{ada}}|$ unseen passes with mini-batch size $B^{\textrm{ada}}$ and $E^{\textrm{ada}} \ll E^{\textrm{trn}}$ steps costs $\mathcal{O}\!\left((N_{\textrm{act}} + N^{\textrm{sm}} N_{\textrm{crt}}) B^{\textrm{ada}} E^{\textrm{ada}} T^{\textrm{win}} |\mathcal{U}^{\textrm{ada}}|\right)$ operations. During onboard deployment, evaluating \eqref{eq:sd3_exec} requires only two actor forward passes and four critic evaluations per coherence block, so the online inference complexity is simply
\begin{equation}\label{eq:online_inf_comp}
    \mathcal{C}_{\textrm{inf}}^{\textrm{Meta-SD3}} = \mathcal{O}\!\left(N_{\textrm{act}} + N_{\textrm{crt}}\right).
\end{equation}
Removing the nested $\mathcal{O}(L K M^3)$ and $\mathcal{O}((M+K)^{3.5}\log(1/\epsilon_{\textrm{cvx}}))$ conic solves in \eqref{eq:overall_complexity} cuts runtime by several orders of magnitude and enables sub-millisecond control onboard the satellite. Fig.~\ref{fig:flowchart_leo_sfim} summarizes the full offline--online workflow.

\section{Numerical Analysis}
\label{sec:Validation}

\subsection{System Specification}
\label{subsec:sys_spec}
We now evaluate the downlink energy efficiency, fairness, constraint reliability, and runtime of the proposed SFIM-enabled LEO satellite framework. In our two-tier setup, the iterative GD--BCD solver (Algorithm~\ref{alg:overall}) runs offline at ground gateways to generate expert trajectories, while only the lightweight Meta-SD3 inference step \eqref{eq:sd3_exec} executes onboard the satellite. All results are averaged over $1000$ independent Monte Carlo realizations of Shadowed-Rician fading, imperfect CSI errors, and user positions.

Unless stated otherwise, the baseline Ka-band LEO satellite operates at carrier frequency $f^{\textrm{car}} = 20~\mathrm{GHz}$ ($\lambda^{\textrm{wl}} = 0.015~\mathrm{m}$ with $c^{\textrm{light}} = 3\times 10^8~\mathrm{m/s}$) and orbital altitude $H^{\textrm{SAT}} = 600~\mathrm{km}$ (using $G^{\textrm{grav}} = 6.674\times 10^{-11}~\mathrm{m^3kg^{-1}s^{-2}}$, $M^{\textrm{Earth}} = 5.972\times 10^{24}~\mathrm{kg}$, and $R^{\textrm{Earth}} = 6371~\mathrm{km}$, which give $\omega^{\textrm{SAT}} \approx 1.085\times 10^{-3}~\mathrm{rad/s}$ and $v^{\textrm{SAT}} \approx 7.56~\mathrm{km/s}$). It serves $K = 4$ ground users with off-nadir angles $\theta_k^{\textrm{off}} = \vartheta_k^{\textrm{el}} \in [0^\circ, 40^\circ]$, azimuths $\varphi_k^{\textrm{az}} \in [0, 2\pi)$, and slant ranges $d_k^{\textrm{SAT}} \in [600, 811]~\mathrm{km}$. The onboard SFIM has $L = 3$ parallel transmissive layers, each forming an $8 \times 8$ UPA ($M_x^{\textrm{SFIM}} = M_y^{\textrm{SFIM}} = 8$, $M = 64$) with half-wavelength spacing $\hat{d}_x^{\textrm{SFIM}} = \hat{d}_y^{\textrm{SFIM}} = \lambda^{\textrm{wl}}/2$, meta-atom area $A^{\textrm{meta}} = (\lambda^{\textrm{wl}}/2)^2$, nominal layer positions $z_{\textrm{nom}}^l = 1.3 l\lambda^{\textrm{wl}}$ (inter-layer spacing $1.3\lambda^{\textrm{wl}} = 1.95~\mathrm{cm}$ with feed plane $z_{\textrm{nom}}^0 = 0$, keeping Rayleigh--Sommerfeld diffraction physically passive with at least $0.5\lambda^{\textrm{wl}}$ separation even at $z^{\max} = 0.8\lambda^{\textrm{wl}}$), and baseline maximum morphing amplitude $z^{\max} = 0.5\lambda^{\textrm{wl}}$ ($7.5~\mathrm{mm}$). For the satellite-to-ground channel, we set the peak satellite gain $G^{\max} = 22~\mathrm{dBi}$, one-sided $3\text{-dB}$ beamwidth $\theta^{\textrm{3dB}} = 25^\circ$, ground very small aperture terminal receive gain $G_k^{\textrm{rx}} = 32~\mathrm{dBi}$, baseline clear-sky atmospheric factor $\zeta_k^{\textrm{atm}} = 0.8$ ($-1~\mathrm{dB}$, varied over $[0.25, 1.0]$ for rain-fade tests), average-shadowing Shadowed-Rician parameters $(b_k^{\textrm{SR}}, m_k^{\textrm{SR}}, \Omega_k^{\textrm{SR}}) = (0.126, 10.1, 0.835)$, and isotropic covariance $\mathbf{R}_k^{\textrm{ch}} = \sigma_{k,\textrm{ch}}^2 \mathbf{I}_M$. Imperfect CSI is modeled with aging delay $\tau_k^{\textrm{age}} = 15~\mathrm{ms}$, baseline post-compensation residual Doppler shift $f_k^{\textrm{Dop}} = 10~\mathrm{Hz}$ ($\rho_k^{\textrm{age}} \approx 0.79$), and normalized MMSE estimation error variance $\delta_k^{\textrm{est}} = 0.05$ (varied across $[0, 0.2]$). Downlink transmission uses bandwidth $B^{\textrm{sys}} = 50~\mathrm{MHz}$, receiver noise temperature $T_k^{\textrm{sys}} = 290~\mathrm{K}$ ($k^{\textrm{Boltz}} = 1.38\times 10^{-23}~\mathrm{J/K}$, giving $\sigma_{k,\textrm{noise}}^2 \approx -97~\mathrm{dBm}$), total RF power budget $P^{\max} = 30~\mathrm{W}$ ($44.8~\mathrm{dBm}$), and per-user QoS rate threshold $R_k^{\min} = 50~\mathrm{Mbps}$ ($1~\mathrm{bps/Hz}$, so $\gamma_k^{\min} = 1.0$). For satellite power consumption, we set PA efficiency $\eta^{\textrm{PA}} = 0.35$, per-chain RF power $P^{\textrm{RF}} = 0.5~\mathrm{W}$, static bus/baseband power $P^{\textrm{static}} = 5.0~\mathrm{W}$, $B^{\textrm{bit}} = 4$-bit meta-atom phase power $P^{\textrm{meta}}(B^{\textrm{bit}}) = 1.5~\mathrm{mW}$, and terminal-layer actuation power $P^{\textrm{act}} = 0.5~\mathrm{mW}$ (giving $P^{\textrm{SFIM}} = 0.32~\mathrm{W}$ at $M = 64$).

For the offline GD--BCD solver (Algorithm~\ref{alg:overall}), we set convergence tolerances $\epsilon_{\textrm{Dink}} = \epsilon_{\textrm{BCD}} = \epsilon_{\textrm{in}} = 10^{-4}$ and interior-point solver precision $\epsilon_{\textrm{cvx}} = 10^{-6}$. Maximum iteration limits are $I_{\textrm{Dink}} \le 15$, $I_{\textrm{BCD}} \le 20$, $I_{\textrm{SCA}}^{\textrm{pow}} \le 20$, $I_{\textrm{MM}}^{\textrm{ph}} \le 30$, and $I_{\textrm{SCA}}^{\textrm{mo}} \le 25$. In Block~3, adaptive-curvature backtracking starts at $\kappa_z^{\min} = 10^4~\mathrm{m^{-2}}$ with inflation factor $\beta_z = 2$.

For the online Meta-SD3 agent, both twin actors and twin critics use three-hidden-layer multilayer perceptrons ($L^{\textrm{act}} = L^{\textrm{crt}} = 3$) with $n_\ell^{\textrm{act}} = n_\ell^{\textrm{crt}} = 256$ neurons per hidden layer (at the baseline, $d_{\textrm{st}} = 801$ and $d_{\textrm{act}} = 260$), trained with Adam using a replay buffer of size $10^5$. The MDP reward in \eqref{eq:mdp_reward} uses discount factor $\gamma^{\textrm{RL}} = 0.95$, scaling factor $\eta^{\textrm{scale}} = 10^{-6}~\mathrm{J/bit}$ (expressing MM-EE in $\mathrm{Mbits/J}$), and penalty weights $\kappa_{\textrm{C}_1}^{\textrm{RL}} = 10^2~\mathrm{W^{-1}}$ and $\kappa_{\textrm{C}_3,k}^{\textrm{RL}} = 10^{-4}~\mathrm{s/bit}$ ($10^2~\mathrm{Mbps^{-1}}$). Policy validation over $F^{\max} = 100$ test blocks in \eqref{eq:wmse_leo}--\eqref{eq:val_loss_leo} uses a diagonal matrix $\boldsymbol{\Xi}$ normalizing power, phase, and morphing scales, QoS weight $\lambda_{\textrm{C}_3,k}^{\textrm{DRL}} = 10^{-10}~\mathrm{s^2/bit^2}$ ($10^2~\mathrm{Mbps^{-2}}$), and $\lambda_{\textrm{C}_j}^{\textrm{DRL}} = {\lambda_{\textrm{C}_5,m}^{\textrm{DRL}}}' = 10^2$ for the other constraints. In the SD3 Boltzmann target \eqref{eq:sd3_perturbed_act}--\eqref{eq:sd3_target}, we sample $N^{\textrm{sm}} = 50$ normalized perturbations on $[-1, 1]^{d_{\textrm{act}}}$ with $\sigma_{\textrm{sm}} = 0.2$, clip limit $c^{\textrm{sm}} = 0.5$, inverse temperature $\beta^{\textrm{sm}} = 0.05$, and Polyak rate $\tau^{\textrm{soft}} = 5\times 10^{-3}$. Each orbital visibility pass spans $T^{\textrm{win}} = 100$ sampled coherence blocks separated by $\Delta t^{\textrm{pass}} = 1~\mathrm{s}$. Offline meta-training runs across $|\mathcal{U}^{\textrm{task}}| = 200$ diverse LEO pass tasks for $E^{\textrm{trn}} = 500$ epochs with mini-batch size $B^{\textrm{trn}} = 128$, inner and outer learning rates $\alpha^{\textrm{ILR}} = 10^{-3}$ and $\alpha^{\textrm{OLR}} = 5\times 10^{-4}$, and BC weight $\omega^{\textrm{BC}} = 0.5$. Online meta-adaptation then fine-tunes the meta-policy over $|\mathcal{U}^{\textrm{ada}}| = 20$ unseen passes for $E^{\textrm{ada}} = 10$ steps with $B^{\textrm{ada}} = 128$ and step sizes $\alpha_1^{\textrm{ada}} = \alpha_2^{\textrm{ada}} = 10^{-4}$.

\subsection{User Mobility and Pass-Level Dynamics}
\label{subsec:user_mobility}
To represent land-mobile and vehicular Ka-band terminals moving within the satellite footprint during a pass, each ground user $k \in \mathcal{K}$ follows a correlated Gauss--Markov mobility model~\cite{LEO}. Over consecutive pass steps $t \in \mathcal{T}^{\textrm{win}}$, user $k$'s speed $v_k^{\textrm{usr}}[t]$ and heading angle $\psi_k^{\textrm{hdg}}[t]$ evolve as
\begin{align}
    v_k^{\textrm{usr}}[t] &= \max\Big\{0,\; \alpha^{\textrm{GM}} v_k^{\textrm{usr}}[t-1] + \left(1 - \alpha^{\textrm{GM}}\right)\bar{v}^{\textrm{usr}} \nonumber\\
    &\quad + f_v^{\textrm{env}}\!\left(v^{\textrm{wind}}, \alpha^{\textrm{drag}}\right)\sqrt{1 - \left(\alpha^{\textrm{GM}}\right)^2}\, w_k^{\textrm{GM}}[t-1]\Big\}, \label{eq:gm_speed}
\end{align}
and
\begin{align}\label{eq:gm_heading}
    \psi_k^{\textrm{hdg}}[t] &= \alpha^{\textrm{GM}} \psi_k^{\textrm{hdg}}[t-1] + \left(1 - \alpha^{\textrm{GM}}\right)\bar{\psi}_k^{\textrm{hdg}} \nonumber\\
    &\quad + f_\psi^{\textrm{env}}\!\left(\psi^{\textrm{wind}}\right)\sqrt{1 - \left(\alpha^{\textrm{GM}}\right)^2}\, \tilde{w}_k^{\textrm{GM}}[t-1],
\end{align}
where $\alpha^{\textrm{GM}} = 0.75$ sets the temporal velocity correlation, $\bar{v}^{\textrm{usr}} = 3~\mathrm{m/s}$ is the baseline mean speed (increased up to $[10, 50]~\mathrm{m/s}$ in vehicular stress tests~\cite{Mohammadzadeh}), $\bar{\psi}_k^{\textrm{hdg}}$ is drawn uniformly from $[0, 2\pi)$, and $w_k^{\textrm{GM}}[t-1], \tilde{w}_k^{\textrm{GM}}[t-1] \sim \mathcal{N}(0, 1)$ are independent standard Gaussian innovations. Clamping at zero in \eqref{eq:gm_speed} ensures non-negative speeds. Wind and drag effects on speed and heading are modeled by
\begin{align}\label{eq:env_perturb}
    f_v^{\textrm{env}}\!\left(v^{\textrm{wind}}, \alpha^{\textrm{drag}}\right) &= v^{\textrm{wind}}\cos\!\left(\psi^{\textrm{wind}} - \psi_k^{\textrm{hdg}}[t-1]\right) e^{-\alpha^{\textrm{drag}}}, \\
    f_\psi^{\textrm{env}}\!\left(\psi^{\textrm{wind}}\right) &= \kappa^{\textrm{hdg}} \frac{v^{\textrm{wind}}\sin\!\left(\psi^{\textrm{wind}} - \psi_k^{\textrm{hdg}}[t-1]\right)}{\bar{v}^{\textrm{usr}} + \epsilon^{\textrm{num}}},
\end{align}
with wind speed $v^{\textrm{wind}} = 5~\mathrm{m/s}$, wind direction $\psi^{\textrm{wind}} = \pi/4$, along-track drag factor $\alpha^{\textrm{drag}} = 0.1$, cross-track heading sensitivity $\kappa^{\textrm{hdg}} = 0.5$, and $\epsilon^{\textrm{num}} = 10^{-6}$ to avoid division by zero. From \eqref{eq:gm_speed}--\eqref{eq:gm_heading}, user $k$'s horizontal coordinates update over $\Delta t^{\textrm{pass}} = 1~\mathrm{s}$ as
\begin{align}\label{eq:user_coords}
    x_k^{\textrm{usr}}[t] &= x_k^{\textrm{usr}}[t-1] + v_k^{\textrm{usr}}[t-1]\cos\!\left(\psi_k^{\textrm{hdg}}[t-1]\right)\Delta t^{\textrm{pass}}, \\
    y_k^{\textrm{usr}}[t] &= y_k^{\textrm{usr}}[t-1] + v_k^{\textrm{usr}}[t-1]\sin\!\left(\psi_k^{\textrm{hdg}}[t-1]\right)\Delta t^{\textrm{pass}}.
\end{align}

Ground terminals start uniformly distributed across the satellite's circular footprint of radius $R^{\textrm{cov}} = 520~\mathrm{km}$ centered at the sub-satellite point (giving off-nadir angles $\vartheta_k^{\textrm{el}} \in [0^\circ, 40^\circ]$ and slant ranges $d_k^{\textrm{SAT}} \in [600, 811]~\mathrm{km}$ at $H^{\textrm{SAT}} = 600~\mathrm{km}$), with a minimum inter-user angular separation of $\Delta\vartheta_{\textrm{sep}} = 10^\circ$ from standard spatial user scheduling to avoid co-linear channels, and boundary reflection at the footprint edge. While meter-scale user motion over $\Delta t^{\textrm{pass}}$ barely changes the large-scale geometry $(\vartheta_k^{\textrm{el}}[t], \varphi_k^{\textrm{az}}[t], d_k^{\textrm{SAT}}[t])$, it directly increases the residual Doppler shift remaining after ephemeris-based pre-compensation. We link terminal speed to channel aging in \eqref{eq:jakes_corr} through
\begin{equation}\label{eq:mob_doppler}
    f_k^{\textrm{Dop}}[t] = f_{\textrm{orb}}^{\textrm{res}} + \varepsilon^{\textrm{Dop}} \frac{v_k^{\textrm{usr}}[t]}{\lambda^{\textrm{wl}}} \sin\!\left(\vartheta_k^{\textrm{el}}[t]\right),
\end{equation}
where $f_{\textrm{orb}}^{\textrm{res}} = 9.5~\mathrm{Hz}$ reflects baseline orbital perturbations and oscillator drift, and $\varepsilon^{\textrm{Dop}} = 4\times 10^{-3}$ is the residual Doppler tracking error fraction after terminal automatic frequency control. With this model, $f_k^{\textrm{Dop}}$ stays near the $10~\mathrm{Hz}$ baseline ($\rho_k^{\textrm{age}} \approx 0.79$) at $\bar{v}^{\textrm{usr}} = 3~\mathrm{m/s}$ and climbs smoothly to roughly $16.2~\mathrm{Hz}$ ($\rho_k^{\textrm{age}} \approx 0.50$) at $50~\mathrm{m/s}$, capturing mobility-driven channel aging in Ka-band LEO links.

\subsection{Comparative Baselines}
\label{subsec:baselines}
To evaluate both the SFIM payload and our hybrid GD--BCD / Meta-SD3 method, we compare the following schemes under identical orbital tracks, channel realizations, and QoS constraints:
\begin{itemize}
    \item \enquote{Proposed}: Runs the full two-stage framework, pairing offline GD--BCD supervision (Algorithm~\ref{alg:overall}) with the online adapted Meta-SD3 agent (Section~\ref{sec:DRL}), on the SFIM-enabled LEO satellite.
    \item \enquote{Convex solver}: Applies the offline GD--BCD solver (Algorithm~\ref{alg:overall}) directly to the SFIM payload, serving as a provably convergent, near-optimal upper bound for MM-EE.
    \item \enquote{DDPG}: Trains a model-free DDPG agent~\cite{DDPG} from random initialization on the LEO pass MDP, without GD--BCD behavioral cloning, meta-learning, or SD3 Boltzmann softmax smoothing.
    \item \enquote{TD3}: Trains a model-free TD3 agent~\cite{TD3} from random initialization on the LEO pass MDP, using clipped double critics and delayed actor updates, but without SD3 Boltzmann softmax smoothing, GD--BCD behavioral cloning, or meta-learning.
    \item \enquote{SIM}: Replaces the SFIM with a rigid $L$-layer SIM~\cite{multireceiver1} by fixing the terminal layer at its nominal plane ($z_m^L = z_{\textrm{nom}}^L$, $\forall m \in \mathcal{M}$, so $z^{\max} = 0$, $P^{\textrm{act}} = 0$, and $P^{\textrm{SIM}} = L M P^{\textrm{meta}}(B^{\textrm{bit}})$), while jointly optimizing $(\mathbf{p}^{\textrm{tx}}, \boldsymbol{\Phi})$ via Blocks~1 and~2 of Algorithm~\ref{alg:overall}. This isolates the benefit of terminal-layer mechanical morphing.
    \item \enquote{FIM}: Replaces the stacked SFIM with a single-layer FIM ($L = 1$)~\cite{multireceiver2} having $M$ morphable meta-atoms ($P^{\textrm{FIM}} = M(P^{\textrm{meta}}(B^{\textrm{bit}}) + P^{\textrm{act}})$) in front of the $K$ feed antennas, jointly optimizing $(\mathbf{p}^{\textrm{tx}}, \boldsymbol{\Phi}^1, \mathbf{z}^1)$. This isolates the interference-suppression gain of multi-layer stacking ($L > 1$).
    \item \enquote{Beamspace}: Replaces the SFIM with a lens-based beamspace transmitter~\cite{leo_beamspace} using $K$ RF chains, a digital baseband precoder ($P^{\textrm{BB}} = 2.0~\mathrm{W}$), and an $M$-element Ka-band RF switching network ($P^{\textrm{SW}} = 50~\mathrm{mW}$ per element, totaling $M P^{\textrm{SW}}$), substituting $P^{\textrm{BB}} + M P^{\textrm{SW}}$ for $P^{\textrm{SFIM}}$ in \eqref{eq:sat_power} to benchmark against low-RF-chain lens payloads.
\end{itemize}

\begin{figure}[t]
    \centering
    \begin{subfigure}[t]{0.48\columnwidth}
        \centering
        \includegraphics[width=\linewidth]{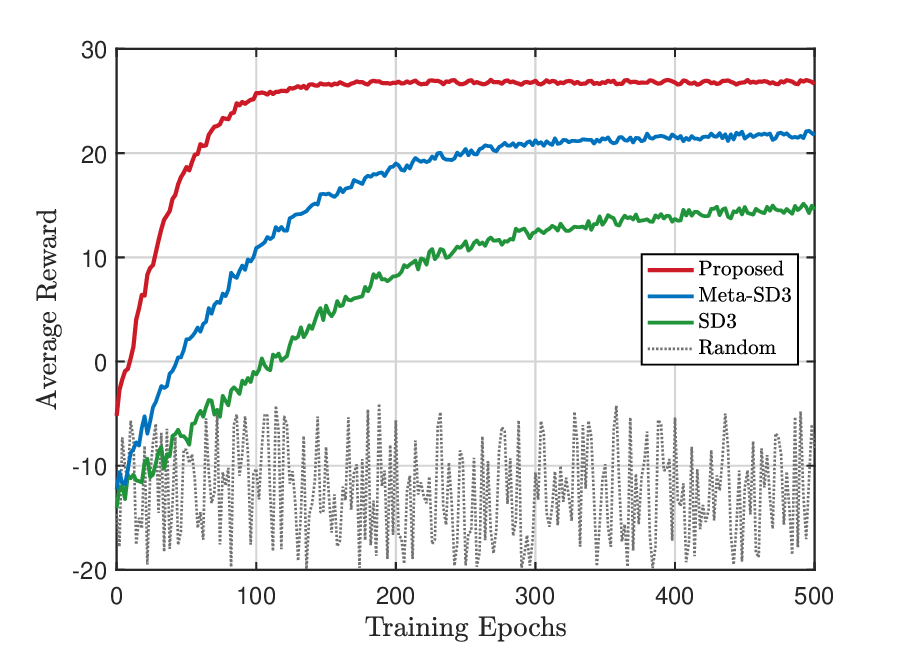}
        \caption{Convergence analysis.}
        \label{fig:convergence}
    \end{subfigure}
    \hfill
    \begin{subfigure}[t]{0.48\columnwidth}
        \centering
        \includegraphics[width=\linewidth]{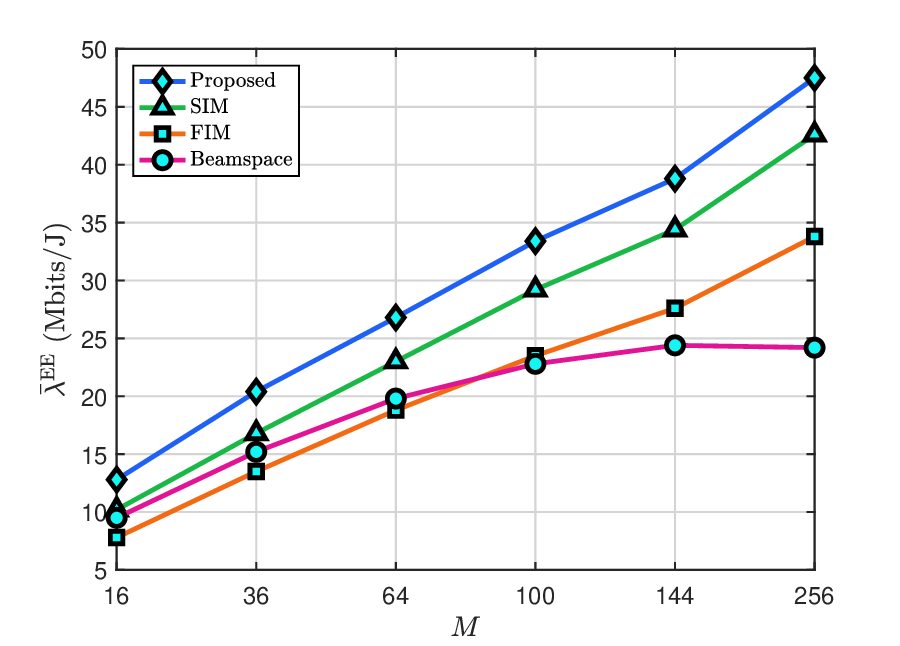}
        \caption{$\bar{\lambda}^{\textrm{EE}}$ vs. $M$.}
        \label{fig:M_arch}
    \end{subfigure}
    
    \vspace{0.18cm}
    
    \begin{subfigure}[t]{0.48\columnwidth}
        \centering
        \includegraphics[width=\linewidth]{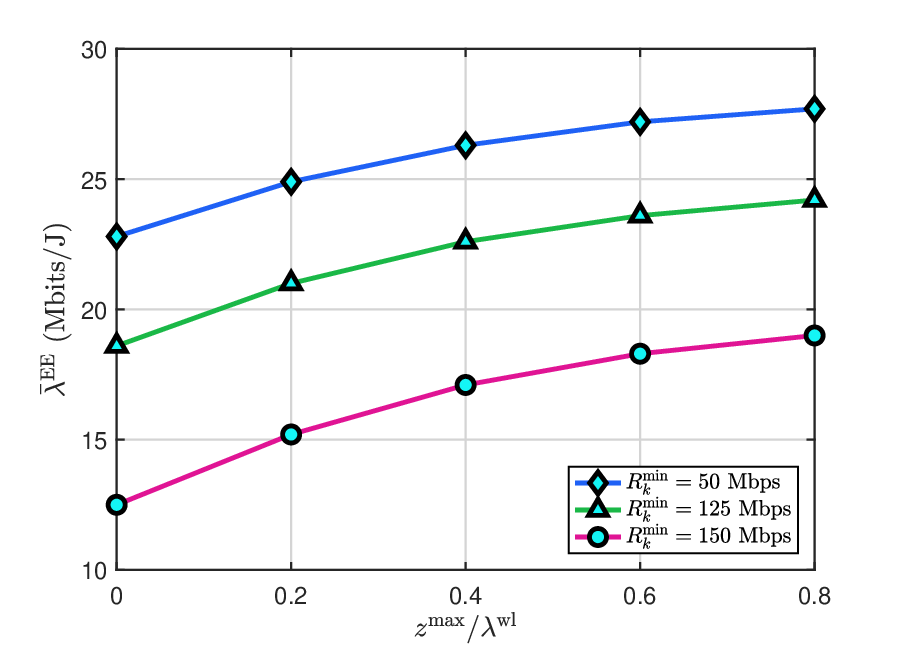}
        \caption{$\bar{\lambda}^{\textrm{EE}}$ vs. $z^{\max}$.}
        \label{fig:zmax_rmin}
    \end{subfigure}
    \hfill
    \begin{subfigure}[t]{0.48\columnwidth}
        \centering
        \includegraphics[width=\linewidth]{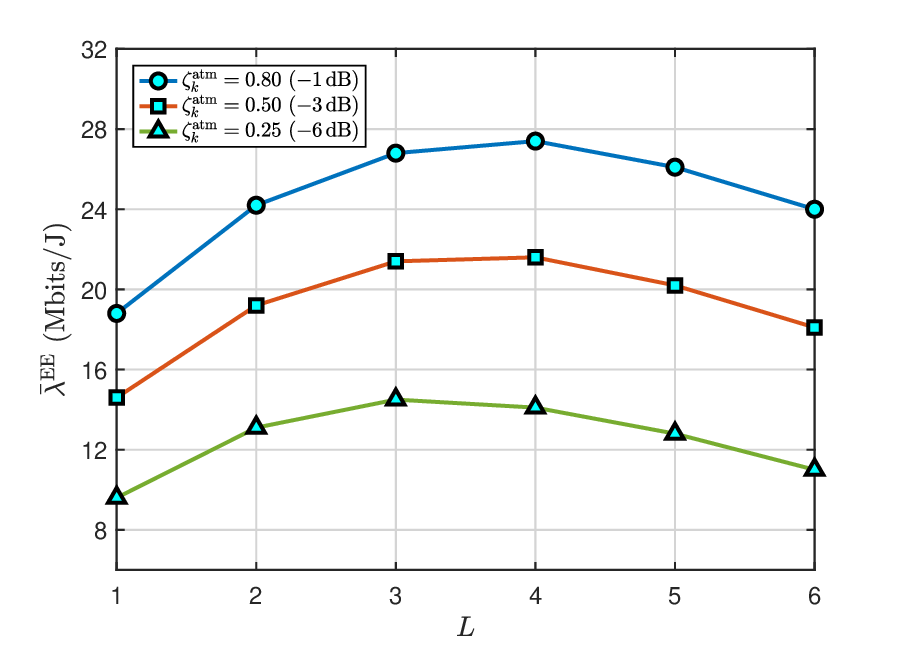}
        \caption{$\bar{\lambda}^{\textrm{EE}}$ vs. $L$.}
        \label{fig:L_atm}
    \end{subfigure}
    \vspace{0.18cm}
    
    \begin{subfigure}[t]{0.48\columnwidth}
        \centering
        \includegraphics[width=\linewidth]{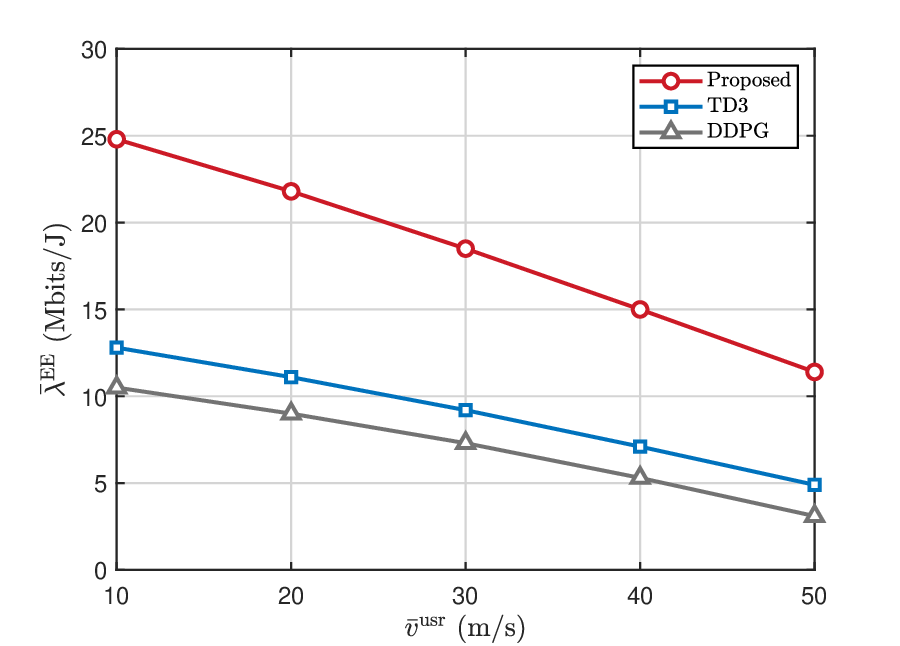}
        \caption{$\bar{\lambda}^{\textrm{EE}}$ vs. $\bar{v}^{\textrm{usr}}$.}
        \label{fig:speed}
    \end{subfigure}
    \hfill
    \begin{subfigure}[t]{0.48\columnwidth}
        \centering
        \includegraphics[width=\linewidth]{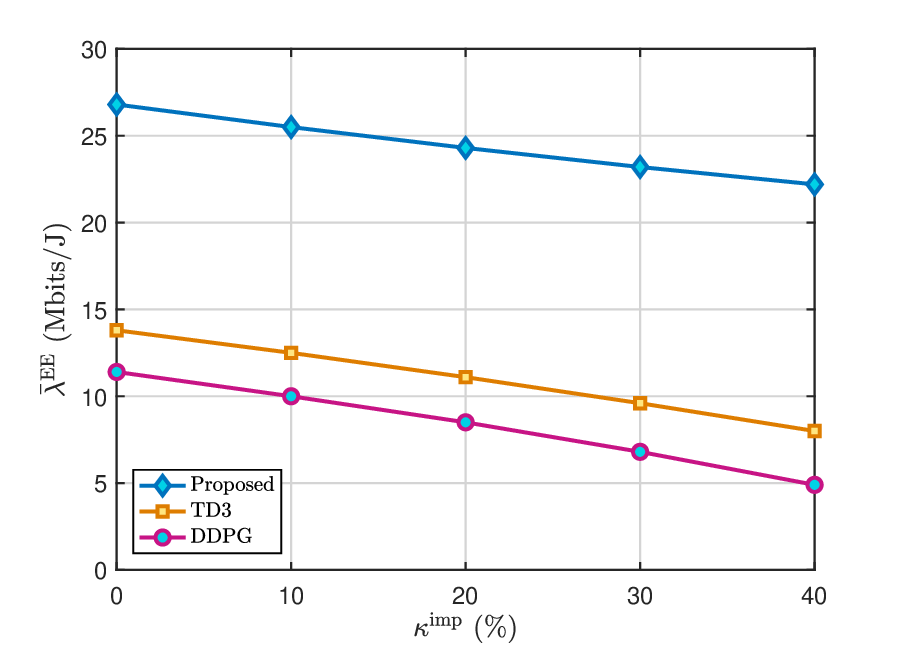}
        \caption{$\bar{\lambda}^{\textrm{EE}}$ vs. $\kappa^{\textrm{imp}}$.}
        \label{fig:impairment}
    \end{subfigure}
    
    \vspace{0.18cm}
    
    \begin{subfigure}[t]{0.48\columnwidth}
        \centering
        \includegraphics[width=\linewidth]{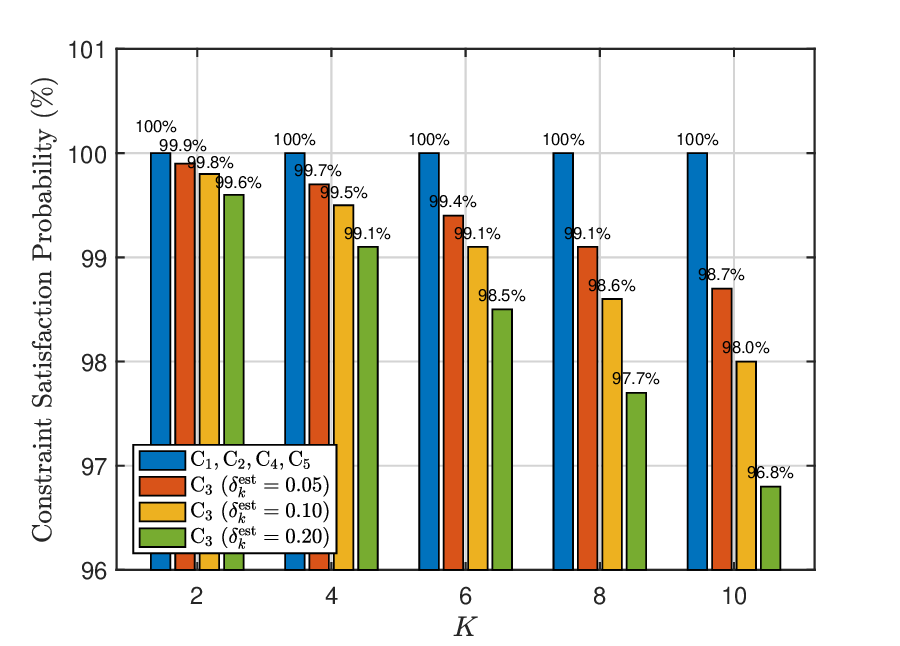}
        \caption{Constraint satisfaction rate.}
        \label{fig:constraint}
    \end{subfigure}
    \hfill
    \begin{subfigure}[t]{0.48\columnwidth}
        \centering
        \includegraphics[width=\linewidth]{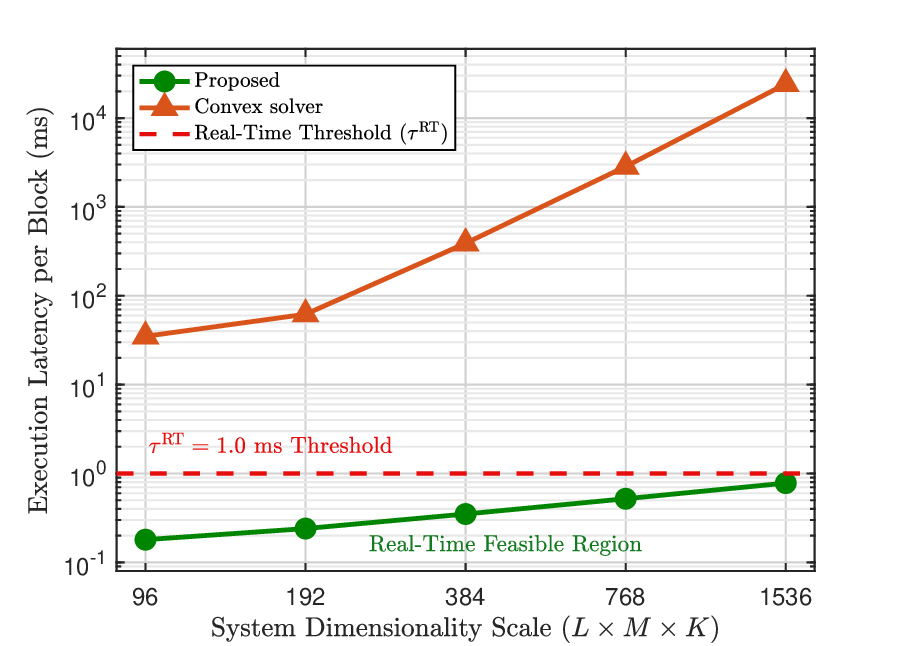}
        \caption{Execution run-time.}
        \label{fig:execution}
    \end{subfigure}

    \caption{Evaluation of the SFIM-enabled LEO satellite system performance.}
    \label{fig:all_plots}
\end{figure}

\subsection{Network Evaluation}
\label{subsec:network_eval}

\par Fig.~\ref{fig:convergence} shows the online training convergence of \enquote{Proposed} over $E^{\textrm{trn}} = 500$ training epochs under the baseline configuration ($M = 64$, $L = 3$, $K = 4$, with per-block rewards clipped at $-20$ for stable off-policy critic updates). We compare it against three ablation baselines: \enquote{Meta-SD3} (online bi-level meta-learning without offline GD--BCD supervision or BC), \enquote{SD3} (standard off-policy SD3 solving $\mathcal{P}_1$ without meta-learning or expert data), and \enquote{Random} (unoptimized feasible actions). As seen in the plot, \enquote{Proposed} reaches the highest steady-state reward ($\approx 26.8$, closely matching the offline GD--BCD MM-EE reference with minimal constraint violations) and converges fastest, settling within about $120$--$150$ epochs with very small fluctuations. This fast convergence comes from the offline GD--BCD expert dataset $\mathcal{D}^{\textrm{exp}}$ in \eqref{eq:expert_dataset} and the phase-wrapped BC loss in \eqref{eq:bc_loss}, which warm-start both actors near high-reward regions of the $260$-dimensional SFIM control space. Without offline expert guidance, \enquote{Meta-SD3} has to explore the multimodal phase and morphing space from scratch, taking around $350$ epochs to settle at a lower reward ($\approx 21.7$). Removing meta-learning as well leaves \enquote{SD3} struggling to generalize across the $|\mathcal{U}^{\textrm{task}}| = 200$ orbital passes; it crosses into positive rewards only after about $110$ epochs and levels off late near $14.6$ with larger variance. The persistent negative swings of \enquote{Random} confirm that joint power, phase, and 3D morphing control in aged Ka-band LEO links cannot meet QoS targets or reach high energy efficiency without structured optimization.

\par Fig.~\ref{fig:M_arch} compares the average MM-EE $\bar{\lambda}^{\textrm{EE}}$ against the number of meta-atoms (or radiating elements) per layer $M \in \{16, 36, 64, 100, 144, 256\}$ (square arrays from $4\times 4$ to $16\times 16$) across \enquote{Proposed}, rigid \enquote{SIM}, single-layer \enquote{FIM}, and \enquote{Beamspace}. As $M$ grows, all three metasurface payloads follow smooth, increasing concave curves: a larger aperture improves coherent beamforming gain and spatial interference suppression, allowing higher bottleneck rates at lower transmit power $p_k^{\textrm{tx}}$, while adding very little reconfiguration power ($P^{\textrm{SFIM}} = 0.32~\mathrm{W}$ at $M=64$ and $1.28~\mathrm{W}$ at $M=256$)~\cite{Jian}. Across all array sizes, \enquote{Proposed} achieves the highest $\bar{\lambda}^{\textrm{EE}}$, staying clearly above rigid \enquote{SIM} (reflecting the gain from terminal-layer morphing $\mathbf{z}^L$) and well ahead of single-layer \enquote{FIM} (showing the value of $L=3$ stacking for wave-domain interference suppression). By contrast, \enquote{Beamspace} saturates and then drops: while its digital baseband precoder helps it edge past single-layer \enquote{FIM} for $M \le 64$, its RF switching power $M P^{\textrm{SW}}$ and baseband overhead $P^{\textrm{BB}}$ grow linearly from $2.8~\mathrm{W}$ at $M=16$ to $14.8~\mathrm{W}$ at $M=256$. Beyond $M = 100$--$144$, this hardware power draw outweighs the logarithmic rate increase, pushing \enquote{Beamspace} below single-layer \enquote{FIM}, whereas \enquote{Proposed} reaches nearly twice its MM-EE at $M=256$ with a lighter payload~\cite{MDPI}.

\par Fig.~\ref{fig:zmax_rmin} examines how the two main constraint boundaries, namely the maximum terminal-layer morphing range $z^{\max} \in \{0, 0.2\lambda^{\textrm{wl}}, 0.4\lambda^{\textrm{wl}}, 0.6\lambda^{\textrm{wl}}, 0.8\lambda^{\textrm{wl}}\}$ in $\mathrm{C}_5$ and the per-user minimum QoS rate $R_k^{\min} \in \{50, 125, 150\}~\mathrm{Mbps}$ ($1$, $2.5$, and $3~\mathrm{bps/Hz}$) in $\mathrm{C}_3$, affect the average MM-EE $\bar{\lambda}^{\textrm{EE}}$ of \enquote{Proposed}. Across all three QoS levels, increasing $z^{\max}$ steadily improves $\bar{\lambda}^{\textrm{EE}}$ before tapering off. Physically, relaxing $\mathrm{C}_5$ beyond the rigid planar limit ($z^{\max} = 0$, equivalent to a SIM) enlarges the feasible region of $\mathbf{z}^L$, letting the SFIM jointly adjust the terminal diffraction matrix $\mathbf{W}^L(\mathbf{z}^L)$ in \eqref{eq:rs_diffraction}--\eqref{eq:sfim_cascade} and the directional aperture phase profile $\boldsymbol{\Lambda}_k^{\textrm{morph}}(\mathbf{z}^L)$ in \eqref{eq:morph_diag}. The improved spatial interference suppression supports higher bottleneck rates at lower transmit power $p_k^{\textrm{tx}}$, producing clear gains for $z^{\max} \le 0.4\lambda^{\textrm{wl}}$ and diminishing returns once the peak-to-peak travel $2z^{\max}$ exceeds one wavelength ($\approx 0.5\lambda^{\textrm{wl}}$--$0.6\lambda^{\textrm{wl}}$). Conversely, raising $R_k^{\min}$ from $50~\mathrm{Mbps}$ to $150~\mathrm{Mbps}$ shrinks the feasible power region and pulls the curves downward at an increasing rate. Because the required SINR threshold $\gamma_k^{\min} = 2^{R_k^{\min}/B^{\textrm{sys}}} - 1$ grows exponentially from $1$ ($0~\mathrm{dB}$) to $7$ ($8.45~\mathrm{dB}$), meeting $R_k^{\min} = 150~\mathrm{Mbps}$ pushes beam-edge and aged users past their energy-optimal operating point and sharply raises PA power $p_k^{\textrm{tx}}/\eta^{\textrm{PA}}$ under CSI-error interference $I_k^{\textrm{CSI}}$. Interestingly, the relative MM-EE improvement from surface morphing is largest at the strictest rate target ($R_k^{\min} = 150~\mathrm{Mbps}$), showing that 3D aperture morphing is most helpful when QoS demands are tight.

\par Fig.~\ref{fig:L_atm} plots the average MM-EE $\bar{\lambda}^{\textrm{EE}}$ of \enquote{Proposed} versus the number of SFIM layers $L \in \{1, 2, 3, 4, 5, 6\}$ (where $L = 1$ reduces to a single-layer FIM) under three Ka-band atmospheric attenuation conditions: clear sky ($\zeta_k^{\textrm{atm}} = 0.80$, $-1~\mathrm{dB}$), moderate rain ($\zeta_k^{\textrm{atm}} = 0.50$, $-3~\mathrm{dB}$), and heavy rain ($\zeta_k^{\textrm{atm}} = 0.25$, $-6~\mathrm{dB}$). In all three cases, $\bar{\lambda}^{\textrm{EE}}$ follows a unimodal curve, rising sharply over $L \in \{1, 2, 3\}$, peaking at $L^\star \in \{3, 4\}$, and falling for deeper stacks ($L \ge 5$). This reflects a clear physical trade-off inside the SFIM. For small depths ($L = 1$--$2$), adding layers significantly improves wave-domain spatial multiplexing and multi-user interference cancellation across the $K = 4$ streams, giving higher bottleneck rates with less transmit power. Once inter-user interference is mostly suppressed around $L = 3$--$4$, additional layers bring little extra beamforming gain while introducing two drawbacks: (i) multi-hop Rayleigh--Sommerfeld diffraction spillover loss across finite $8\times 8$ apertures in \eqref{eq:rs_diffraction}--\eqref{eq:sfim_cascade}, which weakens the radiated wave and forces higher PA power $p_k^{\textrm{tx}}/\eta^{\textrm{PA}}$, and (ii) linearly growing phase-shifter power $L M P^{\textrm{meta}}(B^{\textrm{bit}})$ in \eqref{eq:sfim_power}. Raising rain attenuation from $-1~\mathrm{dB}$ to $-6~\mathrm{dB}$ lowers the large-scale channel gain $\beta_k^{\textrm{LS}}$ in \eqref{eq:large_scale}, shifting the curves downward and moving the peak slightly from $L^\star = 4$ in clear sky to $L^\star = 3$ in heavy rain, since inter-layer diffraction loss hurts more in a noise-limited link. Because $L = 3$ captures over $97\%$ of the clear-sky peak while matching the exact heavy-rain optimum, it serves as a compact and reliable design choice for LEO payloads.

\par Real Ka-band LEO payloads also face transceiver and orbital impairments, including PA non-linearities, attitude micro-vibrations, beam-pointing jitter, residual phase noise, and channel mismatches, alongside faster fading from terminal movement. To model these combined hardware and link effects simply without complex coupled physics, we introduce a lumped impairment factor $\kappa^{\textrm{imp}}$ that scales the effective noise variance as $\tilde{\sigma}_{k,\textrm{noise}}^2 = (1 + \kappa^{\textrm{imp}})\sigma_{k,\textrm{noise}}^2$. Meanwhile, higher terminal speeds under the Gauss--Markov model \eqref{eq:gm_speed}--\eqref{eq:gm_heading} raise the residual Doppler shift $f_k^{\textrm{Dop}}[t]$ in \eqref{eq:mob_doppler}, accelerating channel decorrelation ($\rho_k^{\textrm{age}}$) and increasing CSI-error interference $I_k^{\textrm{CSI}}$. Figs.~\ref{fig:speed} and~\ref{fig:impairment} show the average MM-EE $\bar{\lambda}^{\textrm{EE}}$ across vehicular speeds ($\bar{v}^{\textrm{usr}} \in \{10, 20, 30, 40, 50\}~\mathrm{m/s}$) and impairment levels ($\kappa^{\textrm{imp}} \in \{0\%, 10\%, 20\%, 30\%, 40\%\}$), respectively. As expected, every method loses efficiency as aging or effective noise grows. However, \enquote{Proposed} degrades smoothly in both tests, keeping high per-user energy efficiency by adapting its SFIM phases, terminal-layer morphing, and transmit powers quickly to avoid interference-limited waste. Although \enquote{TD3} stays ahead of \enquote{DDPG} by reducing Q-value overestimation via clipped double critics and delayed actor updates, both model-free baselines start well below the standalone \enquote{SD3} result in Fig.~\ref{fig:convergence} and drop faster in relative terms at high speeds and large impairments. This gap stems from value bias (underestimation in \enquote{TD3} and overestimation in \enquote{DDPG}), the absence of offline GD--BCD guidance, and slow adaptation to changing LEO channels.

\par Fig.~\ref{fig:constraint} evaluates the constraint satisfaction rates of \enquote{Proposed} for user loads $K \in \{2, 4, 6, 8, 10\}$ with $M = 64$, $L = 3$, and $R_k^{\min} = 50~\mathrm{Mbps}$. We check both the hard-enforced power and SFIM hardware constraints ($\mathrm{C}_1$, $\mathrm{C}_2$, $\mathrm{C}_4$, and $\mathrm{C}_5$) and the per-user QoS constraint ($\mathrm{C}_3$) under three MMSE estimation error levels ($\delta_k^{\textrm{est}} \in \{0.05, 0.10, 0.20\}$). Constraints $\mathrm{C}_1$, $\mathrm{C}_2$, $\mathrm{C}_4$, and $\mathrm{C}_5$ achieve $100\%$ compliance across every user count and CSI error level. This follows directly from the bounded affine $\tanh$ mapping in \eqref{eq:action_mapping}, which keeps transmit powers, unit-modulus phases, and elastic layer-$L$ positions strictly inside their feasible ranges, paired with the proportional power-projection safeguard against RF budget overflow. Meanwhile, the soft-penalized QoS satisfaction rate ($\mathrm{C}_3$) decreases mildly as either $K$ or $\delta_k^{\textrm{est}}$ increases: adding users raises inter-user interference and splits $P^{\max}$ across more streams, while larger $\delta_k^{\textrm{est}}$ increases $\sigma_{k,\textrm{tot}}^2$ in \eqref{eq:iso_error_var} and CSI-error interference $I_k^{\textrm{CSI}}$ in \eqref{eq:csi_err_power}. Even in the toughest case ($K = 10$ and $\delta_k^{\textrm{est}} = 0.20$), \enquote{Proposed} keeps QoS satisfaction above $96.5\%$, showing reliable constraint handling under imperfect CSI.

\par Finally, Fig.~\ref{fig:execution} checks real-time feasibility by comparing the per-block execution latency (on a log scale) of \enquote{Proposed} and the offline \enquote{Convex solver} (Algorithm~\ref{alg:overall}) as the problem size $L \times M \times K$ grows from $96$ ($L=3, M=16, K=2$) to $1536$ ($L=3, M=128, K=4$, with the baseline $L=3, M=64, K=4$ at $768$). While the offline GD--BCD solver provides accurate stationary solutions, its nested generalized Dinkelbach, BCD, and interior-point conic solves scale sharply with array size as $\mathcal{O}(L K M^3)$ and $\mathcal{O}((M+K)^{3.5}\log(1/\epsilon_{\textrm{cvx}}))$ in \eqref{eq:overall_complexity}. Its runtime therefore climbs from tens of milliseconds at $L \times M \times K = 96$ to $2.85~\mathrm{s}$ at the baseline ($768$) and over $24~\mathrm{s}$ at $1536$, remaining well above the real-time limit ($\tau^{\textrm{RT}} = 1.0~\mathrm{ms}$) in every case. By contrast, \enquote{Proposed} moves all heavy conic optimization and meta-training offline to ground gateways. Onboard, the satellite runs only the lightweight twin-actor and twin-critic forward selection in \eqref{eq:sd3_exec} with $\mathcal{O}(N_{\textrm{act}} + N_{\textrm{crt}})$ complexity \eqref{eq:online_inf_comp}. As a result, online latency rises slowly from $0.18~\mathrm{ms}$ to $0.78~\mathrm{ms}$ ($0.52~\mathrm{ms}$ at baseline, over three orders of magnitude faster than GD--BCD), staying comfortably inside the sub-millisecond real-time region across all tested sizes.

\section{Conclusions}
\label{sec:Conclusion}

\par This paper studied a downlink multi-user Ka-band LEO satellite equipped with an SFIM for low-power 3D wave-domain beamforming under directional roll-off, Shadowed-Rician fading, rain attenuation, joint channel estimation errors and aging, user mobility, and hardware impairments. To ensure fair and energy-efficient operation, we formulated a non-convex MM-EE problem that jointly optimizes transmit power allocation, multi-layer SFIM phase shifts, and terminal-layer surface morphing, and solved it using a hybrid offline--online framework. A provably convergent offline GD--BCD solver builds near-optimal trajectories at ground gateways to train an online Meta-SD3 agent, achieving sub-millisecond onboard latency ($0.52~\mathrm{ms}$ at baseline) with $100\%$ hardware-constraint compliance and over $96.5\%$ QoS reliability. Simulation results showed that the SFIM payload attains a compact, weather-tolerant optimum around $L = 3$ and clearly outperforms rigid SIM, single-layer FIM, beamspace, and model-free TD3 and DDPG baselines across array sizes, vehicular speeds, and payload impairments. Future work can extend this design to cooperative multi-satellite LEO constellations, integrated sensing and communication, and wireless energy harvesting for remote Internet of Things networks.

\balance

\end{document}